\documentclass[
  reprint,
  twocolumn,
  amsmath,
  amssymb,
  aps,
  superscriptaddress,
  nofootinbib,
]{revtex4-2}
\usepackage[a4paper,top=1cm, bottom=1cm, left=1cm, right=1cm]{geometry}

\usepackage{amsmath}
\usepackage{amsfonts}
\usepackage{amssymb}
\usepackage{amsthm}
\usepackage{needspace}
\usepackage{mathrsfs}
\usepackage{thmtools}
\usepackage{thm-restate}
\usepackage{braket}
\usepackage{algorithm}
\usepackage{algorithmicx}
\usepackage{algpseudocode}
\usepackage{enumitem}
\usepackage{tcolorbox}
\usepackage[T1]{fontenc}
\makeatletter
\providecommand{\toclevel@algorithm}{0}
\makeatother
\usepackage{fullpage}
\usepackage[]{nicefrac}
\usepackage{bbm}
\usepackage{color}
\usepackage[normalem]{ulem}
\usepackage{commath,mathtools}
\usepackage{tikz}
\usepackage{caption}
\usepackage{subcaption}
\DeclareCaptionJustification{revtexjustified}{\flushing}
\usepackage{svg}
\usepackage[final]{hyperref}
\hypersetup{
}
\usepackage{cancel}
\usepackage{graphicx}
\newcommand{\linsicbib}{refs}
\makeatletter
\IfFileExists{todo.tex}{}{%
  \def\input@path{{../}}%
  \graphicspath{{../}}%
  \renewcommand{\linsicbib}{refs}%
}
\makeatother
\usepackage{varwidth}
\usepackage[capitalize,nameinlink]{cleveref}

\makeatletter
\newenvironment{breakablealgorithm}
  {
   \begin{center}
     \refstepcounter{algorithm}
     \hrule height1pt depth0pt \kern3pt%
     \renewcommand{\caption}[2][\relax]{%
       {\raggedright\textbf{\ALG@name~\thealgorithm} ##2\par}%
       \ifx\relax##1\relax
         \addcontentsline{loa}{algorithm}{\protect\numberline{\thealgorithm}##2}%
       \else
         \addcontentsline{loa}{algorithm}{\protect\numberline{\thealgorithm}##1}%
       \fi
       \kern3pt\hrule\kern3pt
     }
  }{%
     \kern3pt\hrule\relax%
   \end{center}
  }
\makeatother

\providecommand{\bigO}{\mathcal{O}}
\providecommand{\tbigO}[1]{\widetilde{\mathcal{O}}\!\left(#1\right)}

\providecommand{\Tr}{\mathrm{Tr}}

\providecommand{\RR}{\mathbb{R}}
\providecommand{\CC}{\mathbb{C}}
\providecommand{\NN}{\mathbb{N}}

\providecommand{\norm}[1]{\left\lVert #1 \right\rVert}
\providecommand{\abs}[1]{\left\lvert #1 \right\rvert}

\providecommand{\eps}{\varepsilon}

\providecommand{\cD}{\mathcal{D}}
\providecommand{\cH}{\mathcal{H}}
\providecommand{\cL}{\mathcal{L}}
\providecommand{\cK}{\mathcal{K}}
\providecommand{\cM}{\mathcal{M}}
\providecommand{\cE}{\mathcal{E}}

\providecommand{\cT}{\mathcal{T}}

\providecommand{\cC}{\mathcal{C}}
\providecommand{\cF}{\mathcal{F}}
\providecommand{\cA}{\mathcal{A}}
\providecommand{\cB}{\mathcal{B}}

\providecommand{\dd}{\,\mathrm{d}}
\providecommand{\ii}{\mathrm{i}}

\providecommand{\acomm}[2]{\left\{#1, #2\right\}}
\providecommand{\ad}{\operatorname{ad}}

\providecommand{\Id}{\mathcal{I}}

\newtheorem{theorem}{Theorem}
\newtheorem{lemma}[theorem]{Lemma}
\newtheorem{proposition}[theorem]{Proposition}
\newtheorem{corollary}[theorem]{Corollary}

\makeatletter
\newenvironment{immediatethebibliography}[1]
  {\phantomsection
   \section*{\refname}
   \setcounter{NAT@ctr}{0}
   \list{\@biblabel{\@arabic\c@enumiv}}
     {\settowidth\labelwidth{\@biblabel{#1}}
      \leftmargin\labelwidth
      \advance\leftmargin\labelsep
      \usecounter{enumiv}
      \let\p@enumiv\@empty
      \renewcommand\theenumiv{\@arabic\c@enumiv}}
   \sloppy
   \clubpenalty4000
   \@clubpenalty\clubpenalty
   \widowpenalty4000
   \sfcode`\.\@m}
  {\def\@noitemerr{\@latex@warning{Empty bibliography}}
   \endlist}
\makeatother

\newif\ifreviseshow
\reviseshowtrue
\definecolor{darkred}{rgb}{0.55,0,0}

\begin{document}

\preprint{APS/123-QED}

\title{Practical Lindbladian simulation via interpolated collision models}

\author{Kushagra Garg}
\email{kushargsg@gmail.com}

\author{Ruchira V Bhat}
\email{ruchira.bhat@fujitsu.com}

\author{Aryan Prakash}

\author{\\Aritra Sarkar}
\email{aritra.sarkar@fujitsu.com}

\affiliation{Quantum Lab, Fujitsu Research of India,
Bangalore, India}

\author{Gumaro Rend\'{o}n}
\affiliation{Fujitsu Research of America, Inc.,
Santa Clara, CA 95054, USA}

\author{Krishna Kumar Sabapathy}

\affiliation{Quantum Lab, Fujitsu Research of India,
Bangalore, India}

\date{\today}

\begin{abstract}
Markovian open quantum dynamics govern processes across quantum optics, condensed-matter physics, chemistry, and biology, from radiative decay and spin transport to energy transfer in photosynthetic complexes. Accurate simulation of these dynamics remains a central computational challenge in quantum science. We develop \textsf{LINSIC}, a quantum algorithm for estimating observable expectation values in states evolved under time-independent Lindblad dynamics. The algorithm uses a collision-model construction that needs only a single reusable ancilla qubit. At a fixed evolution time, observable expectation values obtained from collision circuits converge to those of the target Lindblad dynamics as the step size tends to zero, but at the cost of progressively longer circuits. We use polynomial interpolation to estimate these limiting expectation values from observable estimates obtained at several finite step sizes. For fixed problem parameters and confidence, \textsf{LINSIC}'s maximum Pauli-rotation count per circuit scales polylogarithmically with the inverse of target precision $\eps$, providing an exponential improvement in precision dependence over the standard collision model based simulations. We benchmark the method on a dissipative transverse-field Ising model (TFIM) and a collective-emitter array, with additional tests of spin and excitation transport. The TFIM benchmark shows that interpolation can reduce both maximum circuit size and total Pauli-rotation count across all circuit executions. The collective-emitter study validates \textsf{LINSIC} for many-body subradiant dynamics and provides conditional circuit-cost projections for larger arrays, where accurate classical simulation remains challenging. These results provide a basis for assessing practical quantum advantage in radiative models relevant to photon storage and optical clocks.
\end{abstract}

\maketitle

\tableofcontents

\section{Introduction}
\label{sec:introduction}

Recent experiments have demonstrated a neutral-atom logical processor~\cite{intro1}, a logical quantum memory that outlasts its best physical component~\cite{intro2}, and decreasing logical error rates with increasing surface-code distance~\cite{acharya2025belowthreshold}. These advances sharpen the need for quantum algorithms grounded in concrete application domains, and for resource estimates that reflect the constraints of emerging early fault-tolerant devices \cite{star_fujitsu,katabarwa2024early,grandchallenge_paper}. Open quantum systems provide a natural setting for this effort, as their dissipative and nonequilibrium dynamics present physically motivated simulation problems~\cite{weimer2021simulation} whose solution on quantum devices offers a potential route to quantum advantage~\cite{kashyap2025accuracy}.

\begin{figure*}[t]
\centering
\includegraphics[width=\textwidth]{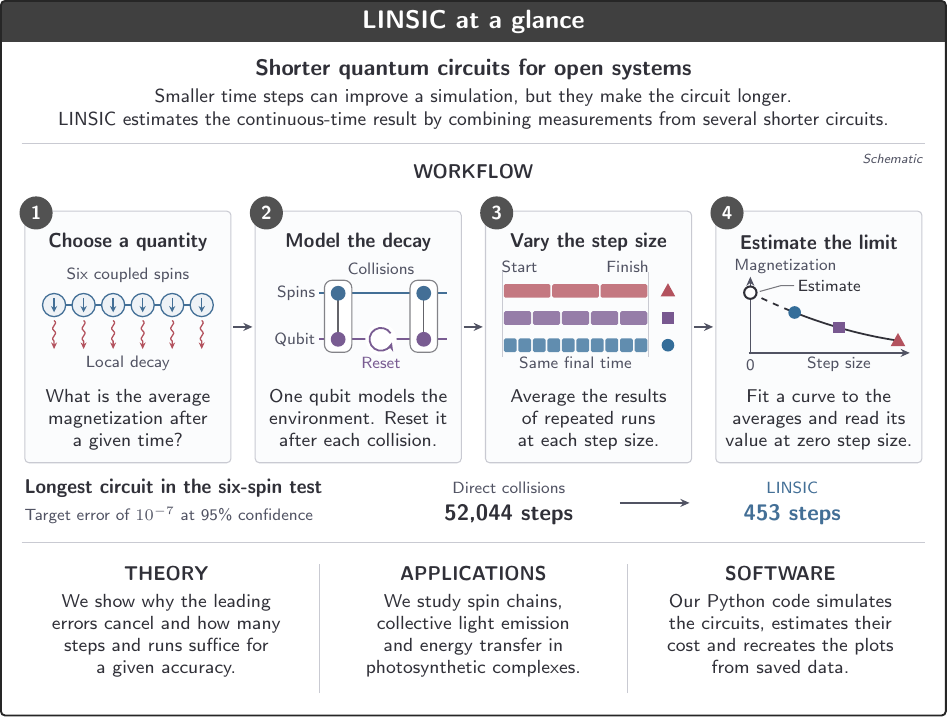}
\captionsetup{justification=revtexjustified,singlelinecheck=false}
\caption{\textbf{LINSIC at a glance.} Workflow, theoretical guarantees, application benchmarks and software components of the \textsf{LINSIC} algorithm.}
\label{fig:linsic-at-a-glance}
\end{figure*}

\begin{figure*}[t]
\centering
\includegraphics[width=\textwidth]{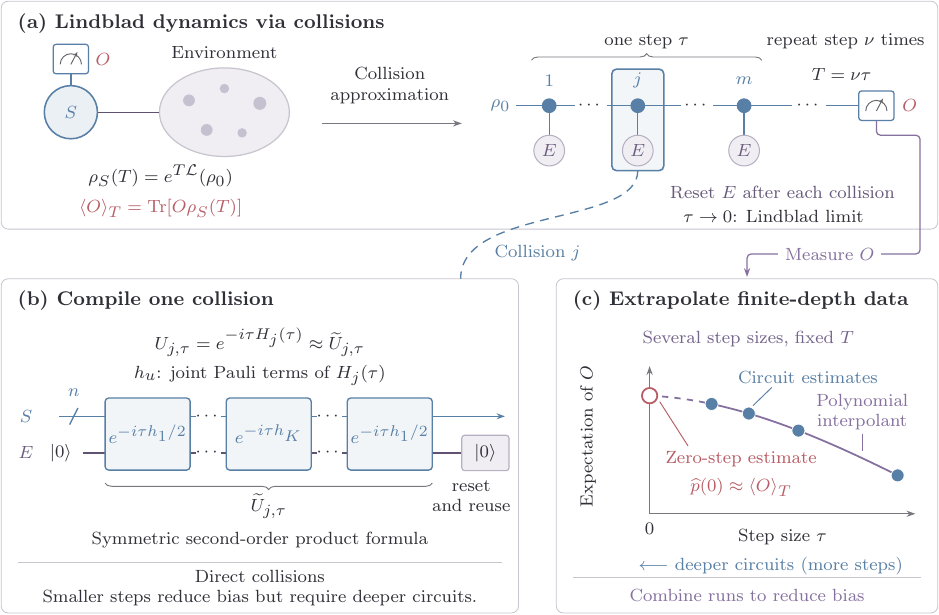}
\captionsetup{justification=revtexjustified,singlelinecheck=false}
\caption{\textbf{Overview of LINSIC.}
(a) We seek the expectation value of a system observable $O$ after Lindblad evolution for time $T$. Repeated collisions with an auxiliary qubit (ancilla) approximate this evolution without explicitly simulating the bath. Each step of duration $\tau$ contains $m$ ordered collisions. After $\nu$ steps, the simulated time is $T=\nu\tau$ and the circuit has used $m\nu$ collisions.
(b) The highlighted collision is approximated by Pauli rotations arranged in a product formula of order $p\ge2$. The circuit shown uses the symmetric second-order formula. Here $h_u=H_{j,u}(\tau)$ denotes one of the $K$ joint Pauli terms of
$H_j(\tau)$, including its coefficient. The ancilla is reset to $|0\rangle$ after each complete collision and reused.
(c) Approaching the Lindblad limit by decreasing $\tau$ requires deeper circuits. LINSIC uses measurements at several finite step sizes $\tau=T/\nu$.
Each filled point comes from repeated simulations starting at $\rho_0$,
evolving to the same $T$, and measuring $O$ on the system.
Evaluating a polynomial through these estimates at $\tau=0$ gives
$\widehat p(0)\approx\langle O\rangle_T$ (open red circle).
This reduces systematic errors from the collision steps and their
product-formula implementation.
The four points and the curve are schematic. The solid segment spans
the sampled interval, and the dashed segment extends to zero.}
\label{cm_icm}
\end{figure*}

Open quantum systems interact with their surroundings and can exchange energy and information with them. A common approximation assumes weak coupling to a nearly stationary environment whose correlations decay much faster than the system relaxes. Under these conditions, the reduced dynamics can be described approximately by a Markovian master equation \cite{davies1974markovian,book_theoryOQS}. Such equations provide effective descriptions of spontaneous and collective emission \cite{lehmberg1970radiation}, dephasing and thermal relaxation \cite{book_theoryOQS}, and boundary-driven transport \cite{landi2022nonequilibrium}.

We consider Markovian dynamics with a time-independent generator $\mathcal{L}$. An initial state $\rho_0$ evolves according to
\begin{equation}
\rho(t)=e^{t\mathcal{L}}(\rho_0).
\end{equation}
Here $e^{t\mathcal{L}}$ is the completely positive and trace-preserving (CPTP) evolution channel generated by $\mathcal{L}$ \cite{quantum_channels}. This generator has the Lindblad form \cite{Gorini1976,lindblad}
\begin{equation}
\label{eq:lindblad}
\mathcal{L}(\rho)=-i[H_S,\rho]+\sum_{j=1}^{m}\left(L_j\rho L_j^\dagger-\tfrac{1}{2}\{L_j^\dagger L_j,\rho\}\right),
\end{equation}
where $H_S=H_S^\dagger$ is the system Hamiltonian and $\{L_j\}_{j=1}^{m}$ are the Lindblad jump operators. The Hamiltonian term describes coherent evolution, while the jump operators describe dissipative processes.

In this work, we estimate the expectation value of an observable $O$ after evolving an initial state $\rho_0$ for a time $T$ under $\mathcal{L}$:
\begin{equation}
\label{eq:target_observable}
\langle O\rangle_T=\operatorname{Tr}\!\left[O\,e^{T\mathcal{L}}(\rho_0)\right].
\end{equation}

Classically, estimating this expectation value can be costly for large $n$-qubit systems. The Hilbert-space dimension is $D=2^n$, so storing a dense density matrix requires $D^2=4^n$ entries. Quantum-trajectory methods estimate expectation values by averaging over stochastic pure-state evolutions \cite{dalibard1992wave,molmer1993monte,MCWF2}. When stored explicitly, each trajectory state requires $D$ amplitudes, so the memory per trajectory remains exponential in $n$. Tensor-network methods can compress the density operator or individual trajectory states \cite{verstraete2004density,zwolak2004mixed,TN_challenge3}. These methods are often effective for one-dimensional dynamics when a modest bond dimension suffices. However, the bond dimension required to maintain accuracy can grow rapidly during evolution, increasing computational cost \cite{TN_challenge3}. Therefore, the practical performance of classical methods depends on the model and the dynamical regime.

Quantum algorithms offer a complementary approach to estimating these expectation values by directly representing the system with $n$ qubits. Existing methods differ in their assumptions about access to the Hamiltonian and jump operators, as well as in their error guarantees. They offer different trade-offs between circuit depth, ancilla count, and the number of circuit repetitions \cite{cleve2017efficient,li2023simulatingmarkovianopenquantum,yu2024exponentiallyreducedcircuitdepths,kato2025exponentiallyaccurateopenquantum}. These trade-offs are especially important for early fault-tolerant devices, where logical qubits and circuit depth are limited \cite{katabarwa2024early}. We review some of these approaches in Sec.~\ref{sec:related-work}.

These resource considerations motivate our use of collision models, also called repeated-interaction models. They provide explicit circuit constructions for Lindbladian dynamics with rigorous error bounds \cite{pocrnic2023repeated,garg2025simulatingquantumcollisionmodels}. In this construction, we approximate the continuous evolution by dividing it into discrete time steps. Each step consists of a sequence of collisions between the system and {\it a single ancilla qubit}. We implement each collision through Hamiltonian simulation and reset the ancilla before reusing it for the next collision. At fixed evolution time $T$, the resulting collision sequence converges to $e^{T\cL}$ as the step size tends to zero [Fig.~\ref{cm_icm}(a)]. Smaller steps, however, require more collisions and ancilla resets, increasing the circuit size.

To reduce the circuit size needed for accurate observable estimation, we introduce \textsf{LINSIC} (Lindbladian Simulation with Interpolated Collision models), summarized in Fig.~\ref{fig:linsic-at-a-glance}. It estimates the zero-step-size limit from observable measurements on finite collision circuits. We construct these circuits from Pauli decompositions of the system Hamiltonian and jump operators, using Pauli rotations and a single reusable ancilla qubit. Within each collision, the Pauli rotations are arranged in a product formula, as shown in Fig.~\ref{cm_icm}(b). Each chosen step size $\tau$ defines a different collision circuit, while the initial state $\rho_0$ and total evolution time $T$ remain fixed. We run these circuits to obtain observable estimates, which we interpolate with a polynomial in $\tau$. Evaluating this polynomial at $\tau=0$ gives an estimate of $\langle O\rangle_T$, as illustrated in Fig.~\ref{cm_icm}(c).

The interpolation data contain both {\it collision-model discretization errors} and {\it errors from the product-formula implementation of each collision}. We therefore analyze the quantum channel that the implemented circuit applies to the system over one full time step.

For fixed product formulas of order at least two, we prove that this channel has an expansion in integer powers of $\tau$ with linear coefficient $\mathcal{L}$. Bounds on the higher-order coefficients control the derivatives of the expectation-value function. Even if the circuit expectation values were known exactly, extrapolating to zero step size could still introduce an error. We call the magnitude of this error the \emph{interpolation bias}. Using these derivatives, we obtain a bound on the bias that decreases geometrically with the polynomial degree. The analysis also accounts for rounding the interpolation nodes to feasible step sizes and for statistical sampling error. Together, these results give an end-to-end algorithmic guarantee for estimating $\langle O\rangle_T$ to additive accuracy $\eps$ with a prescribed success probability (Theorem~\ref{thm:main}). 

For a fixed model and product formula, the maximum Pauli-rotation count per circuit grows at most quadratically with the evolution time $T$ and polylogarithmically with $1/\eps$. The prefactor depends on the coefficients in the Pauli decompositions of the Hamiltonian and jump operators. For fixed success probability, the total shot count scales as $\eps^{-2}$ up to polylogarithmic factors.

We benchmark \textsf{LINSIC} on a dissipative transverse-field Ising chain and a collective-emitter array. Additional tests cover spin and excitation transport, as summarized in Table~\ref{tab:benchmarks}. In the TFIM study, we examine how the interpolation degree and choice of step sizes affect observable accuracy. We compare the maximum Pauli-rotation count per circuit with and without extrapolation. We also estimate the number of measurements sufficient to achieve the target accuracy and confidence, allowing us to compare the total Pauli-rotation count across all executions. To test the method beyond local dissipation, we study a collective-emitter array and track the remaining excitation and its fluctuations during subradiant decay. These collective radiative effects are relevant to photon storage and optical clocks~\cite{asenjogarcia2017storage,henriet2019clock}. Using calculations on small arrays, we also project the maximum circuit cost for larger arrays under stated scaling assumptions.

\Needspace{13\baselineskip}
Our main contributions are as follows.
\begin{itemize}[leftmargin=*,nosep]
    \item We show that a single extrapolation suppresses both collision-model discretization errors and product-formula errors.
    \item We give explicit bounds on circuit size and sampling cost for a prescribed accuracy and confidence.
    \item We benchmark \textsf{LINSIC} and demonstrate its potential for simulating collective emission, spin transport, and energy transfer in light-harvesting complexes.
\end{itemize}

Assessing practical quantum advantage will also require comparisons with classical simulations at larger system sizes and hardware resource estimates that include error correction and measurement overheads.


\subsection{Related work}
\label{sec:related-work}
We first review quantum algorithms for simulating Lindblad channels and estimating observable expectation values. We then discuss collision models and the use of extrapolation in Hamiltonian and Lindbladian simulation.

\paragraph{Simulation of the Lindblad evolution channel.}
Kliesch et al.~\cite{kliesch2011dissipative} established a dissipative quantum Church--Turing theorem by showing that unitary circuits can efficiently simulate local Lindblad dynamics, even when the generator varies in time. For Lindbladians with polynomial-size Pauli descriptions of the Hamiltonian and jump operators, Cleve and Wang~\cite{cleve2017efficient} developed a channel simulation algorithm based on a linear combination of unitaries (LCU), with gate complexity $O(\tau_{\mathrm{P}}\,\mathrm{polylog}(\tau_{\mathrm{P}}/\eps)\mathrm{poly}(n))$, where $\tau_{\mathrm{P}}=t\|\mathcal{L}\|_{\mathrm{pauli}}$ incorporates the coefficient normalization of the chosen Pauli decompositions. Li and Wang~\cite{li2023simulatingmarkovianopenquantum} obtained analogous time and precision dependence in the block-encoding query model using a Duhamel expansion with scaled Gaussian quadrature.

\paragraph{Estimating expectation values with randomized circuits.}
For estimating observables in states evolved under Lindbladian dynamics, Yu et al.~\cite{yu2024exponentiallyreducedcircuitdepths} and Kato et al.~\cite{kato2025exponentiallyaccurateopenquantum} developed methods based on incoherent combinations of superoperators and randomized dissipation, respectively. These methods achieve polylogarithmic dependence of the per-circuit gate count on inverse precision while retaining the standard $\eps^{-2}$ sampling dependence for observables of bounded norm, up to polylogarithmic factors. In particular, Yu et al. use single-qubit dilations for individual jump operators together with compensation of splitting, dilation, and Hamiltonian product-formula errors.

\paragraph{Collision models.}
Collision models provide another route to explicit circuits by generating dissipative dynamics through repeated interactions between the system and ancillary subsystems. Pocrnic et al.~\cite{pocrnic2023repeated} derived rigorous bounds relating repeated-interaction maps to Lindbladian evolution and analyzed implementations based on qubitization and product formulas. Garg et al.~\cite{garg2025simulatingquantumcollisionmodels} analyzed the cost of implementing repeated-interaction models using Hamiltonian-simulation primitives, covering both memoryless and memory-retaining dynamics. Our algorithm builds on this framework in the memoryless setting to simulate Lindbladian dynamics.

\paragraph{Step-size extrapolation and interpolation.}
For standard direct collision schemes, worst-case bounds on the number of collisions per circuit grow polynomially with inverse precision at fixed evolution time. Step-size interpolation reduces this dependence in observable estimation by combining expectation values from finite discretizations. Endo et al.~\cite{endo2019} applied Richardson extrapolation to algorithmic errors in Trotterized Hamiltonian simulation. Rendon et al.~\cite{Rendon_2024} established Chebyshev-interpolation bounds with exponentially decreasing bias and near-Heisenberg query complexity for eigenvalue and time-evolved expectation-value estimation, using coherent amplitude estimation for the latter. Subsequent work combined Chebyshev and cardinal-sine interpolation to reconstruct amplitudes involving fractional powers of product-formula circuits from integer-query data~\cite{rendon2025needtrotter}. Watson and Watkins~\cite{Watson2024ExponentiallyReduced} compared the resource requirements of Richardson extrapolation and polynomial interpolation under direct sampling and coherent amplitude estimation. They also showed that replacing Chebyshev nodes with nearby reciprocal-integer nodes incurs a controlled overhead.

\paragraph{Extrapolated Lindbladian simulation.}
Mohammadipour and Li~\cite{mohammadipour2025reducingcircuitdepthlindblad} applied step-size extrapolation to Lindbladian simulation using two first-order constructions based on Kraus maps and Hamiltonian dilation. Under their stated parameter conditions, they obtain a maximum circuit depth that is polylogarithmic in $1/\eps$, measured in finite-step primitives, and an $\eps^{-2}$ sampling cost, up to polylogarithmic factors. Their analysis treats the dilation unitary as an exact primitive and discusses Trotter extrapolation as a possible extension. In \textsf{LINSIC}, both the collision-model discretization and the product-formula implementation contribute to the same error expansion. The dilation in Ref.~\cite{mohammadipour2025reducingcircuitdepthlindblad} uses an ancilla space of dimension $m+1$ for $m$ jump operators, requiring $\lceil\log_2(m+1)\rceil$ qubits in a compact encoding. \textsf{LINSIC} processes the jumps sequentially using one reusable ancilla qubit.

Wang et al.~\cite{wang2026lindbladiansimulationcommutatorbounds} apply Richardson extrapolation to a symmetric second-order product of component channels associated with the decomposition $\mathcal{L}=\sum_j\mathcal{L}_j$. For local, $g$-extensive Lindbladians on $N$ sites, their commutator-dependent analysis gives $\tbigO{\sqrt{N}}$\footnote{The notation $\tbigO{\cdot}$ suppresses polylogarithmic factors.} Trotter steps per circuit at fixed locality, interaction strength and evolution time, with polylogarithmic dependence on inverse precision. Our bounds use global Pauli-coefficient norms and therefore do not capture this locality-dependent scaling.

The two approaches also differ in their circuit constructions. Wang et al. separately quantified the errors incurred during the implementation of the component channels. \textsf{LINSIC} applies a product formula within each system--ancilla interaction and incorporates the resulting error into the extrapolation analysis. For component channels acting on at most $k$ qubits, their Stinespring construction uses at most $2k$ resettable ancilla qubits. \textsf{LINSIC} uses one reusable ancilla qubit. Both requirements are constant for fixed $k$.

\subsection{Outline of the paper}
\Cref{sec:preliminaries} develops the collision-model construction, specifies the Pauli input model and product-formula implementation, and introduces the interpolation tools used by the algorithm. \Cref{sec:results} presents \textsf{LINSIC} and establishes its accuracy and resource guarantees. \Cref{sec:numerics} examines numerical accuracy and resource costs for the TFIM and collective emitters. \Cref{sec:discussion} discusses the findings, limitations, and future directions.

Appendices~\ref{app:aux-lemmas}--\ref{app:main-proof} contain the technical proofs of our accuracy and resource guarantees. Appendix~\ref{app:additional-numerics} provides additional details of the Ising-chain and collective-emitter benchmarks and presents numerical studies of a quantum diode, an XXZ chain, and two light-harvesting complexes.

\subsection{Roadmap of the theory}
\label{sec:theory-roadmap}

To justify the extrapolation in the final step of the \textsf{LINSIC} workflow (Fig.~\ref{fig:linsic-at-a-glance}), we study how the circuit expectation values depend on the step size at fixed evolution time.
We show that they extend smoothly to zero step size, where they recover the target Lindblad expectation value.

We then bound the interpolation bias and the amplification of measurement errors when the Chebyshev--Gauss nodes are adjusted to realizable step sizes.
Together with a concentration bound, these estimates give the maximum circuit size and number of shots sufficient for the desired accuracy and confidence.

The diagram below traces the proof from a single collision-model step to the accuracy and resource guarantees of Theorem~\ref{thm:main}.

\begin{center}
\begin{tikzpicture}[
	node distance=0pt,
	roadmap/.style={
		draw,
		rounded corners=2pt,
		align=left,
		text width=0.8\columnwidth,
		inner xsep=6pt,
		inner ysep=5pt,
		font=\footnotesize
	},
	arrow/.style={->, line width=0.7pt, line cap=round, line join=round}
]
	\node[roadmap, fill=blue!5] (model) at (0,0) {
		\textbf{1. One collision-model step.} Within one time step, the circuit implements each collision using a product formula and resets the ancilla after each collision.
		Together these operations define the step channel $\widetilde\Phi_\tau$ [Eq.~\eqref{eq:approx-step-map}].
	};

	\node[roadmap, fill=green!5] (series) at (0,-2.8) {
		\textbf{2A. Smoothness of the expectation value.} The step channel has a power series in $\tau$ whose linear term is $\tau\cL$.
		Bounds on the higher-order terms let us control how the expectation value varies with step size at fixed evolution time (\cref{lem:implemented-step-series,prop:observable-derivative-bound}).
	};

	\node[roadmap, fill=yellow!5] (nodes) at (0,-5.75) {
		\textbf{2B. Feasible interpolation nodes.} We adjust the Chebyshev nodes so that each circuit uses an integer number of time steps.
		For the chosen radius, the nodes remain distinct, and we can bound both the interpolation weights and the largest required step count (\mbox{\cref{cor:snapped-cheb-grid}}).
	};

	\node[roadmap, fill=orange!5] (combine) at (0,-8.7) {
		\textbf{3. Interpolation bias and sampling \mbox{error.}} The derivative bound and the node positions control the interpolation bias.
		The interpolation weights determine how errors in the measured expectation values affect the final estimate [Eq.~\eqref{eq:main-estimator-error}].
	};

	\node[roadmap, fill=red!5] (result) at (0,-11.65) {
		\textbf{4. Accuracy and circuit costs.} We choose the interpolation degree, radius, and shots per node to achieve error at most $\eps$ with probability at least $1-\delta$.
		These choices bound the maximum Pauli rotations per circuit and the total number of circuit executions (\mbox{Theorems~\ref{thm:explicit-parameter-guarantee} and~\ref{thm:main}}).
	};

	\draw[arrow] (model.south) -- (series.north);
	\draw[arrow, rounded corners=4pt] (model.east) -- ++(0.3,0) |- (nodes.east);
	\draw[arrow, rounded corners=4pt] (series.west) -- ++(-0.3,0) |- (combine.west);
	\draw[arrow] (nodes.south) -- (combine.north);
	\draw[arrow] (combine.south) -- (result.north);
\end{tikzpicture}
\end{center}

\section{Problem Setup}
\label{sec:preliminaries}

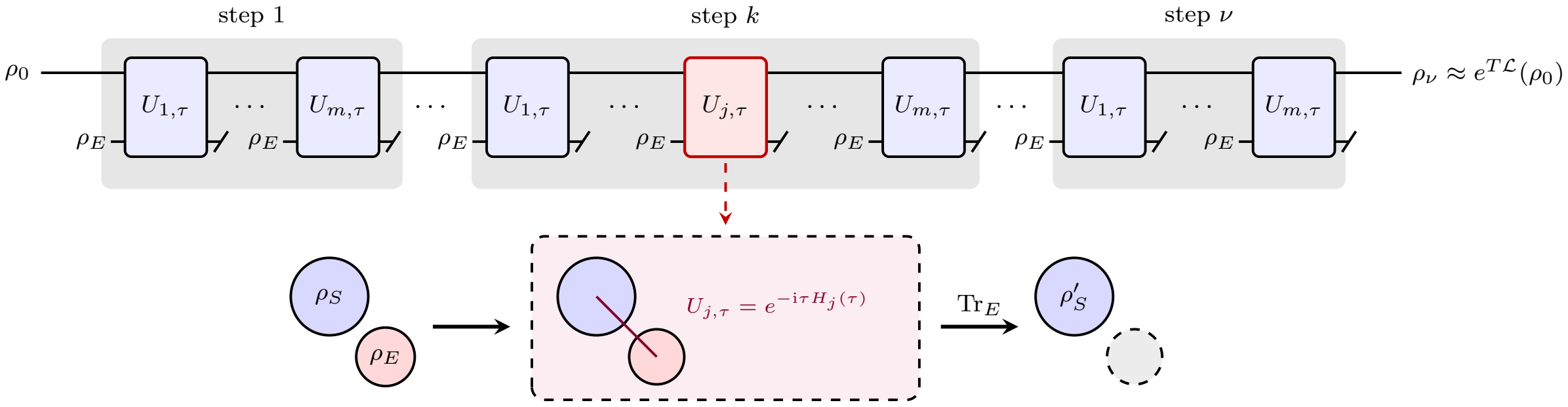
\begin{figure*}[t]
    \centering

    \resizebox{\textwidth}{!}{%
    \begin{tikzpicture}[
        >=stealth,
        thick,
        scale=0.95,
        every node/.style={transform shape},
        gate/.style={
            draw,
            fill=blue!8,
            rounded corners=2pt,
            minimum width=0.95cm,
            minimum height=1.15cm,
            font=\footnotesize,
            inner sep=2pt
        },
        gateH/.style={
            draw=red!75!black,
            line width=0.9pt,
            fill=red!10,
            rounded corners=2pt,
            minimum width=0.95cm,
            minimum height=1.15cm,
            font=\footnotesize,
            inner sep=2pt
        }
    ]

        \def\yS{4.05}
        \def\yE{3.25}
        \def\ymid{3.65}

        \fill[gray!20, rounded corners=3pt]
            (0.25,2.70) rectangle (3.75,4.45);
        \fill[gray!20, rounded corners=3pt]
            (4.55,2.70) rectangle (10.45,4.45);
        \fill[gray!20, rounded corners=3pt]
            (11.30,2.70) rectangle (14.70,4.45);

        \node[font=\footnotesize] at (2.00,4.70) {step $1$};
        \node[font=\footnotesize] at (7.50,4.70) {step $k$};
        \node[font=\footnotesize] at (13.00,4.70) {step $\nu$};

        \draw (-0.45,\yS) -- (15.35,\yS);
        \node[left, font=\footnotesize] at (-0.45,\yS)
            {$\rho_0$};
        \node[right, font=\footnotesize] at (15.35,\yS)
            {$\rho_\nu \approx e^{T\cL}(\rho_0)$};

        \foreach \x in {1.00,3.00,5.20,7.50,9.80,11.90,14.10} {
            \node[font=\footnotesize] at ({\x-0.86},\yE)
                {$\rho_E$};

            \draw ({\x-0.64},\yE) -- ({\x+0.64},\yE);

            \draw ({\x+0.56},{\yE-0.12})
                -- ({\x+0.72},{\yE+0.12});
        }

        \node[gate] at (1.00,\ymid) {$U_{1,\tau}$};
        \node at (2.00,\ymid) {$\cdots$};
        \node[gate] at (3.00,\ymid) {$U_{m,\tau}$};

        \node at (4.10,\ymid) {$\cdots$};

        \node[gate] at (5.20,\ymid) {$U_{1,\tau}$};
        \node at (6.35,\ymid) {$\cdots$};
        \node[gateH] at (7.50,\ymid) {$U_{j,\tau}$};
        \node at (8.65,\ymid) {$\cdots$};
        \node[gate] at (9.80,\ymid) {$U_{m,\tau}$};

        \node at (10.85,\ymid) {$\cdots$};

        \node[gate] at (11.90,\ymid) {$U_{1,\tau}$};
        \node at (13.00,\ymid) {$\cdots$};
        \node[gate] at (14.10,\ymid) {$U_{m,\tau}$};

        \draw[red!75!black, dashed, ->]
            (7.50,3.00) -- (7.50,2.28);

        \begin{scope}[yshift=1.10cm]

            \draw[fill=blue!15] (2.90,0.35) circle (0.45);
            \node[font=\footnotesize] at (2.90,0.35)
                {$\rho_S$};

            \draw[fill=red!15] (3.55,-0.35) circle (0.34);
            \node[font=\footnotesize] at (3.55,-0.35)
                {$\rho_E$};

            \draw[->, very thick]
                (4.10,0.00) -- (5.00,0.00);

            \draw[
                rounded corners=4pt,
                dashed,
                fill=purple!7,
                draw=black
            ] (5.25,-0.85) rectangle (9.75,1.05);

            \draw[fill=blue!15] (6.00,0.35) circle (0.45);
            \draw[fill=red!15] (6.70,-0.35) circle (0.32);
            \draw[purple!70!black, thick]
                (6.00,0.35) -- (6.70,-0.35);

            \node[
                purple!70!black,
                font=\scriptsize,
                align=center
            ] at (8.10,0.25)
                {$U_{j,\tau}=e^{-\ii\tau H_j(\tau)}$};

            \draw[->, very thick]
                (10.00,0.00)
                -- node[above, font=\footnotesize] {$\Tr_E$}
                (10.90,0.00);

            \draw[fill=blue!15] (11.55,0.35) circle (0.45);
            \node[font=\footnotesize] at (11.55,0.35)
                {$\rho'_S$};

            \draw[fill=gray!15, dashed]
                (12.25,-0.35) circle (0.32);

        \end{scope}

    \end{tikzpicture}%
    }

    \caption{Collision-model circuit for Lindbladian evolution over a simulated time $T=\nu\tau$. Each gray shaded block contains the ordered sequence $U_{1,\tau},\ldots,U_{m,\tau}$ and implements one step $\Phi_\tau$ defined in Eq.~\eqref{eq:step-map}. Before each interaction, the ancilla is prepared in $\rho_E=\ket{0}\!\bra{0}$. Slashes denote tracing out the ancilla, and the same qubit can be reset and reused throughout the circuit. After $\nu$ steps, the system state is $\rho_\nu=\Phi_\tau^{\circ\nu}(\rho_0)\approx e^{T\cL}(\rho_0)$. The lower panel illustrates the highlighted interaction. Evolving $\rho_S\otimes\rho_E$ under $U_{j,\tau}$ and tracing out the ancilla gives $\rho'_S=\Phi_{j,\tau}(\rho_S)$, as defined in Eq.~\eqref{eq:single-collision}.}
    \label{fig:collision-overview}
\end{figure*}

We work in units where $\hbar=1$. The $n$-qubit system and reusable ancilla have Hilbert spaces $\cH_S\simeq(\CC^2)^{\otimes n}$ and $\cH_E\simeq\CC^2$, respectively. We write $\norm{A}$ for the spectral norm of $A$ and $\norm{A}_1$ for its trace norm. The induced trace norm of a superoperator is $\norm{\cM}_{1\to1}:=\sup_{\norm{A}_1\le1}\norm{\cM(A)}_1$.

We first show how repeated collisions with a reusable ancilla approximate the target Lindblad evolution. We then specify the Pauli input model and the product-formula implementation of each collision. Finally, we review the polynomial-interpolation tools used to estimate the zero-step-size limit.

\subsection{Collision model construction}
\label{sec:collision-model}

Collision models describe open-system dynamics through successive interactions between the system and ancillary subsystems~\cite{Cusumano2022,Ciccarello2022,qcm_exact}. Each elementary interaction applies a joint unitary, after which the ancilla is traced out to obtain the reduced system update. We consider the memoryless setting, in which the ancilla is reinitialized before every interaction and carries no information from one interaction to the next.

Consider the target Lindbladian $\cL$ in Eq.~\eqref{eq:lindblad}, with system Hamiltonian $H_S$ and $m\geq1$ jump operators $\{L_j\}_{j=1}^{m}$. For each jump operator $L_j$, we define the dissipator
\[
\cD_{L_j}(\rho):=L_j\rho L_j^\dagger-\frac12\acomm{L_j^\dagger L_j}{\rho}.
\]
To simulate one time step of size $\tau>0$, we apply $m$ system--ancilla collisions in sequence, one for each jump operator. We choose the $j$-th collision to contribute the dissipator $\cD_{L_j}$ and an equal share of the coherent evolution. The $m$ contributions then add to $\tau\cL(\rho)$ to first order in $\tau$.

For the $j$-th collision, we prepare the ancilla $E$ in $\ket{0}$ and couple its transition to $\ket{1}$ to the system operator $L_j$. The Hermitian interaction Hamiltonian is
\begin{equation}
H_{\mathrm{int},j}:=L_j\otimes\sigma^++L_j^\dagger\otimes\sigma^-,
\label{eq:collision-interaction}
\end{equation}
where $\sigma^+=\ket{1}\!\bra{0}$ and $\sigma^-=\ket{0}\!\bra{1}$.\footnote{With the standard computational-basis Pauli matrices, these conventions give $\sigma^+=(X-\ii Y)/2$ and $\sigma^-=(X+\ii Y)/2$.}

To obtain the jump contribution $\tau L_j\rho L_j^\dagger$, the transition amplitude must scale as $\sqrt{\tau}$. We therefore use the joint Hamiltonian
\begin{equation}
H_j(\tau)=\frac{1}{m}H_S\otimes I_E+\frac{1}{\sqrt{\tau}}H_{\mathrm{int},j},
\label{eq:collision-hamiltonian}
\end{equation}
where $I_E$ is the identity on the ancilla. The corresponding collision unitary is
\begin{equation}
U_{j,\tau}:=e^{-\ii\tau H_j(\tau)}.
\label{eq:CSU}
\end{equation}
The leading amplitude for the ancilla transition is $-\ii\sqrt{\tau}\,L_j$, which contributes $\tau L_j\rho L_j^\dagger$ to the reduced state.

Tracing out the ancilla gives the reduced system channel for the $j$-th collision,
\begin{equation}
\Phi_{j,\tau}(\rho):=\Tr_E\!\left[U_{j,\tau}\bigl(\rho\otimes\ket{0}\!\bra{0}\bigr)U_{j,\tau}^\dagger\right].
\label{eq:single-collision}
\end{equation}

Expanding the collision unitary through second order in $\sqrt{\tau}$, we find that the ancilla transition $\ket{0}\to\ket{1}\to\ket{0}$ contributes $-\tfrac{\tau}{2}L_j^\dagger L_j$ to the amplitude for returning to $\ket{0}$. This correction enters on both sides of $\rho$, giving the anticommutator term whose trace cancels that of the jump term.

The interaction Hamiltonian is off-diagonal in the ancilla computational basis, whereas the system Hamiltonian preserves the ancilla state. Starting from $\ket{0}\!\bra{0}$, any term with an odd total number of interaction factors is off-diagonal in this basis and vanishes under the partial trace. Each interaction factor contributes $\sqrt{\tau}$, so only integer powers of $\tau$ survive. The leading dissipative contribution is
\[
\begin{aligned}
&-\frac{\tau}{2}\Tr_E\!\left[
H_{\mathrm{int},j},
\left[H_{\mathrm{int},j},\rho\otimes\ket{0}\!\bra{0}\right]
\right]\\
&\qquad=\tau L_j\rho L_j^\dagger-\frac{\tau}{2}\acomm{L_j^\dagger L_j}{\rho}\\
&\qquad=\tau\cD_{L_j}(\rho).
\end{aligned}
\]
Including the coherent contribution from $H_S/m$ gives
\begin{equation}
\Phi_{j,\tau}(\rho)=\rho+\tau\left(-\frac{\ii}{m}[H_S,\rho]+\cD_{L_j}(\rho)\right)+\bigO(\tau^2).
\label{eq:single-collision-expansion}
\end{equation}

We define one step by composing the elementary channels in a fixed order,
\begin{equation}
\Phi_\tau:=\Phi_{m,\tau}\circ\Phi_{m-1,\tau}\circ\cdots\circ\Phi_{1,\tau}.
\label{eq:step-map}
\end{equation}
The linear terms sum to $\tau\cL$ in any sequence. Reordering the collisions can change the quadratic and higher-order terms. Hence
\begin{equation}
\Phi_\tau(\rho)=\rho+\tau\cL(\rho)+\bigO(\tau^2).
\label{eq:step-map-expansion}
\end{equation}

For a target evolution time $T>0$, we divide the evolution into $\nu$ steps of size $\tau=T/\nu$ and approximate $e^{T\cL}$ by $\Phi_{T/\nu}^{\circ\nu}$.\footnote{For a channel $\Phi$, $\Phi^{\circ\nu}$ denotes its $\nu$-fold composition.} The resulting circuit contains $m\nu$ elementary interactions, as illustrated in Fig.~\ref{fig:collision-overview}. For fixed $T$ and model parameters, the repeated-interaction analysis of Theorem 2 in Ref.~\cite{pocrnic2023repeated} gives
\begin{equation}
\norm{\Phi_{T/\nu}^{\circ\nu}-e^{T\cL}}_{1\to1}=\bigO\!\left(\frac{1}{\nu}\right).
\label{eq:collision-error}
\end{equation}
To achieve a channel error of at most $\eps$, it therefore suffices to use $\bigO(1/\eps)$ steps. This bound assumes the exact collision unitaries of Eq.~\eqref{eq:CSU}. The next subsection describes how we implement them using product formulas.

\subsection{Pauli input model and product-formula implementation}
\label{sec:product-formula}

The algorithm takes as input the Pauli decompositions of $H_S$ and the jump operators $L_j$,
\begin{equation}
    H_S=\sum_{a=1}^{q_S}h_a P_{S,a},
    \qquad
    L_j=\sum_{a=1}^{q_j}z_{j,a}P_{j,a}.
    \label{eq:pauli-decomp}
\end{equation}
Here $P_{S,a},P_{j,a}\in\{I,X,Y,Z\}^{\otimes n}$ are Pauli strings with coefficients $h_a\in\RR$ and $z_{j,a}\in\CC$, respectively. The sums contain terms of the form $q_S$ and $q_j$. We assume that the total number of input terms, $q_S+\sum_{j=1}^{m}q_j$, grows at most polynomially in $n$.

Since $z\sigma^+ + z^*\sigma^-=\operatorname{Re}(z)X+\operatorname{Im}(z)Y$, each Pauli term in $L_j$ contributes at most two terms to the collision Hamiltonian. Substituting Eq.~\eqref{eq:pauli-decomp} into Eq.~\eqref{eq:collision-hamiltonian} gives
\begin{equation}
    \begin{aligned}
        H_j(\tau)
        &=\frac{1}{m}\sum_{a=1}^{q_S}
            h_a\,(P_{S,a}\otimes I_E)
        \\
        &\quad+\frac{1}{\sqrt{\tau}}\sum_{a=1}^{q_j}
            \operatorname{Re}(z_{j,a})\,(P_{j,a}\otimes X)
        \\
        &\quad+\frac{1}{\sqrt{\tau}}\sum_{a=1}^{q_j}
            \operatorname{Im}(z_{j,a})\,(P_{j,a}\otimes Y).
    \end{aligned}
    \label{eq:Hj-pauli-decomp}
\end{equation}
Let $H_{j,u}(\tau)$ denote an individual Pauli term in Eq.~\eqref{eq:Hj-pauli-decomp}, including its coefficient. We write
\begin{equation}
    H_j(\tau)=\sum_{u\in\cK_j}H_{j,u}(\tau),
    \label{eq:H-unified}
\end{equation}
where $\cK_j$ indexes the terms on $n+1$ qubits and $\abs{\cK_j}\le q_S+2q_j$.

We approximate $U_{j,\tau}$ by a product formula of order $p\ge2$ with $C_{\mathrm{PF},j}$ Pauli rotations.\footnote{To implement $e^{-\ii\theta P}$ for a non-identity Pauli string $P$, rotate each active qubit to the $Z$ basis and compute the parity onto one qubit using CNOTs. Apply $R_Z(2\theta)$, then undo the parity computation and basis changes. We count this operation as one Pauli rotation.}
Rotation $l$ uses term $u_{j,l}\in\cK_j$ from Eq.~\eqref{eq:H-unified} with splitting weight $a_{j,l}\in\RR$. The ordered list of terms and weights is fixed as $\tau$ varies. With $l=1$ acting first, the implemented unitary is
\begin{equation}
    \widetilde U_{j,\tau}
    :=\mathop{\overleftarrow{\prod}}\limits_{l=1}^{C_{\mathrm{PF},j}}
    \exp\!\left(
        -\ii\tau a_{j,l}H_{j,u_{j,l}}(\tau)
    \right).
    \label{eq:tilde-Uj-explicit}
\end{equation}
The symmetric second-order formula used in Sec.~\ref{sec:numerics} applies the terms of Eq.~\eqref{eq:H-unified} in forward order and then in reverse order, with weight $1/2$ on each pass. This gives $2\abs{\cK_j}$ rotations for collision $j$. The two middle rotations are generated by the same term, so they can be combined into one, leaving $2\abs{\cK_j}-1$ rotations.

Replacing $U_{j,\tau}$ in Eq.~\eqref{eq:single-collision} by $\widetilde U_{j,\tau}$ gives the implemented elementary channel
\begin{equation}
    \widetilde\Phi_{j,\tau}(\rho)
    :=\Tr_E\!\left[
        \widetilde U_{j,\tau}
        \bigl(\rho\otimes\ket{0}\!\bra{0}\bigr)
        \widetilde U_{j,\tau}^{\dagger}
    \right].
    \label{eq:implemented-single-collision}
\end{equation}
Composing the $m$ collisions in the order of Eq.~\eqref{eq:step-map} gives one implemented step
\begin{equation}
    \widetilde\Phi_\tau
    :=\widetilde\Phi_{m,\tau}\circ\cdots\circ
    \widetilde\Phi_{1,\tau}.
    \label{eq:approx-step-map}
\end{equation}

The interaction terms enter the exponent at order $\sqrt{\tau}$, so a first-order formula can introduce commutators of order $\tau$ that change the limiting generator. For $p\ge2$, the implemented and exact collision unitaries agree through order $\tau$. As in Sec.~\ref{sec:collision-model}, tracing out the ancilla removes odd powers of $\sqrt{\tau}$, so the elementary channels differ by $\bigO(\tau^2)$ and the full step retains the target Lindblad generator.

The number of Pauli rotations per step is
\begin{equation}
    C_{\mathrm{PF}}:=\sum_{j=1}^{m}C_{\mathrm{PF},j}.
    \label{eq:step-rotation-cost}
\end{equation}
A circuit with $\nu$ steps uses $\nu C_{\mathrm{PF}}$ rotations. These counts exclude rotation synthesis, connectivity and reset overheads, state preparation, and measurement.

Before adjacent rotations are combined, the standard recursive Suzuki formula of even order $p\ge2$ uses $2\cdot5^{p/2-1}$ rotations per Hamiltonian term~\cite{childs2021theory}. Collision $j$ has at most $q_S+2q_j$ terms by Eq.~\eqref{eq:H-unified}, so summing over the $m$ collisions gives the following bound
\[
    C_{\mathrm{PF}}
    \le
    2\cdot5^{p/2-1}
    \left(mq_S+2\sum_{j=1}^{m}q_j\right).
\]
Omitting zero terms or combining adjacent rotations generated by the same Pauli term can reduce this count.

The error bounds also depend on the magnitudes of the Hamiltonian coefficients and the product-formula weights. We define the Pauli coefficient norms by summing the absolute coefficients in the Pauli decompositions of $H_S$ and $H_{\mathrm{int},j}$,
\begin{equation}
    \begin{aligned}
        \lambda_S
        &:=\sum_{a=1}^{q_S}\abs{h_a},
        \\
        \lambda_{I,j}
        &:=\sum_{a=1}^{q_j}
        \left(
            \abs{\operatorname{Re}(z_{j,a})}
            +\abs{\operatorname{Im}(z_{j,a})}
        \right).
    \end{aligned}
    \label{eq:coefficient-norms}
\end{equation}
Since each Pauli string has spectral norm one, these sums bound $\norm{H_S}$ and $\norm{H_{\mathrm{int},j}}$, respectively.

First-order consistency requires that the splitting weights assigned to each Hamiltonian term sum to 1. Their absolute values can sum to more than one when negative weights occur. We therefore define the product-formula weight
\begin{equation}
    \chi_{\mathrm{PF}}
    :=\max_{\substack{1\le j\le m\\u\in\cK_j}}
    \sum_{\substack{1\le l\le C_{\mathrm{PF},j}\\u_{j,l}=u}}
    \abs{a_{j,l}}.
    \label{eq:product-formula-weight}
\end{equation}

Before adjacent factors are combined, the standard Suzuki recursion assigns the same sequence of splitting weights to every Hamiltonian term. The sum in Eq.~\eqref{eq:product-formula-weight} is therefore determined by the formula order $p$. For the second-order formula used in Sec.~\ref{sec:numerics}, all weights are positive and $\chi_{\mathrm{PF}}=1$.\footnote{For $p=4$, $6$, and $8$, the corresponding values of $\chi_{\mathrm{PF}}$ are approximately $2.3159$, $4.5960$, and $8.6252$, respectively~\cite[Eqs.~(3.14)--(3.16)]{suzuki1991general}.}

The coherent contribution to the Lindblad generator is linear in $H_S$, whereas each dissipative contribution is quadratic in $L_j$. We combine the corresponding Pauli coefficient norms and product-formula weights into the parameter
\begin{equation}
    \Gamma
    :=2\chi_{\mathrm{PF}}\lambda_S
    +2\chi_{\mathrm{PF}}^2
    \sum_{j=1}^{m}\lambda_{I,j}^{2}.
    \label{eq:Gamma-def}
\end{equation}
Lemma~\ref{lem:implemented-step-series} uses $\Gamma$ to bound the coefficients in the power series for the implemented step channel.

\subsection{Polynomial interpolation}
\label{sec:interp-variable}

We use polynomial interpolation to estimate the zero-step-size limit from finite collision circuits. At fixed evolution time $T$, let $s=\tau/T=1/\nu$ denote the dimensionless step size of a circuit with $\nu$ steps. Near $s=0$, the circuit expectation has a power series whose constant term is the target Lindblad expectation (Proposition~\ref{prop:observable-derivative-bound}). We interpolate circuit estimates at $d+1$ distinct positive values of $s$ and extrapolate the resulting polynomial to zero. Since $d+1$ exact values determine any polynomial of degree at most $d$, the interpolation bias comes only from higher powers of $s$.

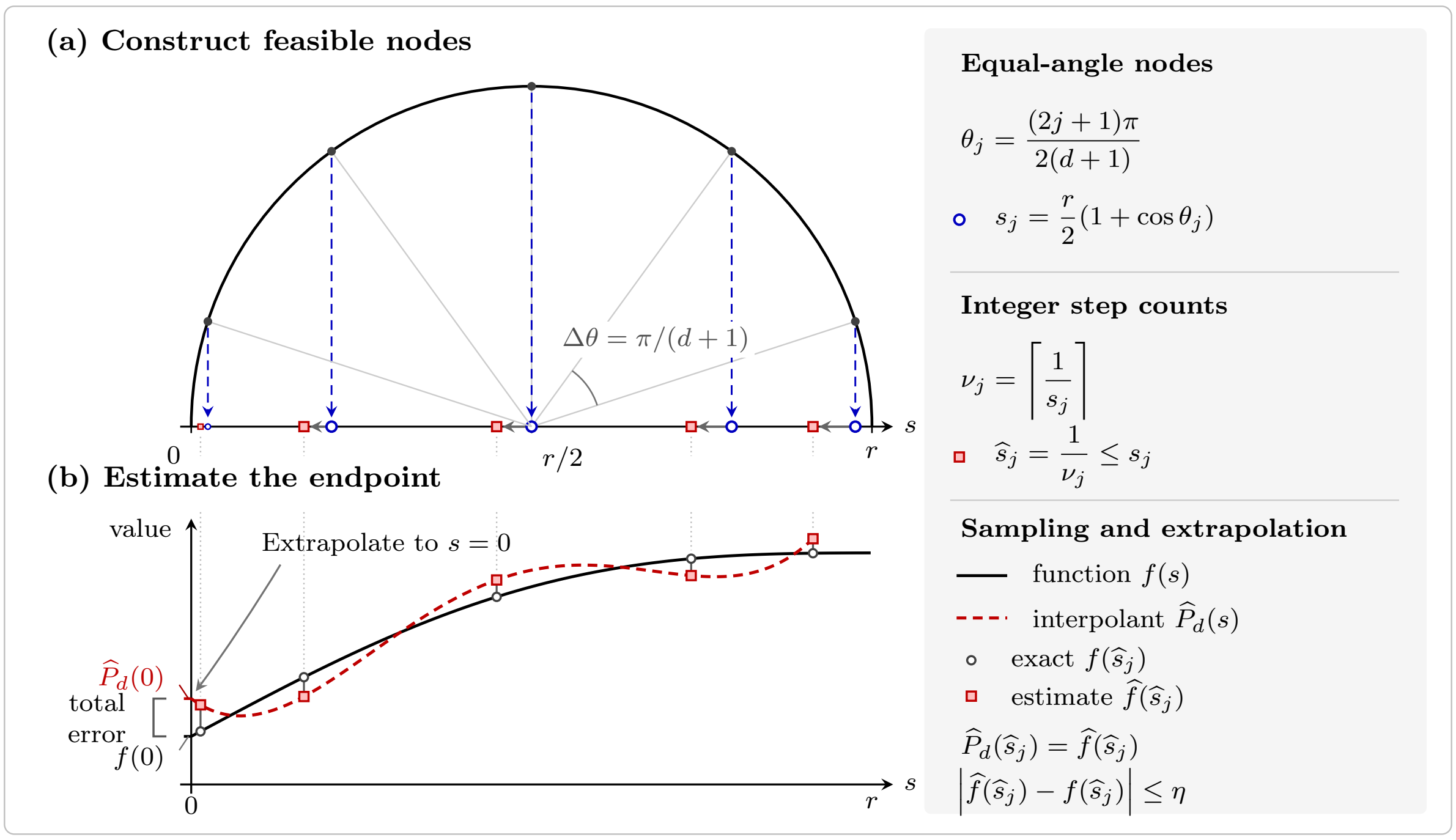
\begin{figure*}[t]
    \centering
    \begin{tikzpicture}[
        x={\dimexpr\textwidth/16\relax},
        y={\dimexpr\textwidth/16\relax},
        >=stealth,
        every node/.style={font=\footnotesize},
        feasible/.style={
            draw=red!75!black, fill=red!25, rectangle,
            minimum size=0.10cm, inner sep=0pt, line width=0.65pt
        },
        declare function={
            figf(\u)=1.15+0.38*\u+0.12*sin(180*\u);
            figp(\u)=1.228212369127+\u*(-1.061356002457
                +\u*(8.926450935764
                +\u*(-15.606052777304+8.254884273285*\u)));
        }
    ]
        \def\figleft{2.05}
        \def\figwidth{7.40}
        \def\figcx{5.75}
        \def\figcy{4.55}
        \def\figradius{3.70}
        \def\fignodes{5}
        \def\plotbase{0.92}
        \def\plotscale{5.25}
        \def\sampledata{%
            0/0.46/0.030,
            1/0.44/-0.035,
            2/0.38/0.035,
            3/0.30/-0.040,
            4/0.08/0.055%
        }

        \draw[black!25, rounded corners=3pt, line width=0.45pt]
            (0.02,0.12) rectangle (15.75,9.12);
        \fill[black!4, rounded corners=2pt]
            (10.02,0.34) rectangle (15.48,8.88);

        \node[anchor=west,font=\small\bfseries] at (0.35,8.72)
            {(a) Construct feasible nodes};
        \node[anchor=west,font=\small\bfseries] at (0.35,3.98)
            {(b) Estimate the endpoint};

        \draw[black,line width=0.85pt]
            (\figleft,\figcy)
            arc[start angle=180,end angle=0,radius=\figradius];

        \draw[->,black,line width=0.6pt]
            (1.93,\figcy) -- (9.68,\figcy) node[right] {$s$};

        \foreach \x in {2.05,5.75,9.45} {
            \draw[black,line width=0.5pt]
                (\x,4.48) -- (\x,4.62);
        }

        \node[below left] at (2.05,4.45) {$0$};
        \node[below right] at (5.75,4.45) {$r/2$};
        \node[below] at (9.45,4.45) {$r$};

        \draw[->,black,line width=0.6pt]
            (1.93,0.66) -- (9.68,0.66) node[right] {$s$};
        \draw[->,black,line width=0.6pt]
            (\figleft,0.56) -- (\figleft,3.55);

        \node[anchor=east] at (1.95,3.45) {value};
        \node[below] at (\figleft,0.64) {$0$};
        \node[below] at (9.45,0.64) {$r$};

        \draw[black,line width=0.9pt]
            plot[domain=0:1,samples=150,variable=\u]
            ({\figleft+\figwidth*\u},
             {\plotbase+\plotscale*(figf(\u)-1.10)});

        \draw[red!75!black,densely dashed,line width=0.95pt]
            plot[domain=0:0.913366095985,samples=150,variable=\u]
            ({\figleft+\figwidth*\u},
             {\plotbase+\plotscale*(figp(\u)-1.10)});

        \foreach \j/\snapshift/\sampleerr in \sampledata {
            \pgfmathsetmacro{\figangle}
                {(2*\j+1)*180/(2*\fignodes)}
            \pgfmathsetmacro{\figx}
                {\figcx+\figradius*cos(\figangle)}
            \pgfmathsetmacro{\figy}
                {\figcy+\figradius*sin(\figangle)}
            \pgfmathsetmacro{\snapx}{\figx-\snapshift}
            \pgfmathsetmacro{\figu}
                {(\snapx-\figleft)/\figwidth}
            \pgfmathsetmacro{\fy}
                {\plotbase+\plotscale*(figf(\figu)-1.10)}
            \pgfmathsetmacro{\sampley}
                {\fy+\plotscale*\sampleerr}
            \pgfmathsetmacro{\guidestop}
                {max(\fy,\sampley)+0.09}

            \draw[black!20,line width=0.45pt]
                (\figcx,\figcy) -- (\figx,\figy);
            \fill[black!75]
                (\figx,\figy) circle (0.047);

            \draw[blue!75!black,densely dashed,->,line width=0.55pt]
                (\figx,{\figy-0.07}) -- (\figx,4.65);

            \ifnum\j=4\relax
                \filldraw[blue!75!black,fill=white,line width=0.45pt]
                    (\figx,\figcy) circle (0.029);
                \node[
                    feasible,
                    minimum size=0.055cm,
                    line width=0.45pt
                ] at (\snapx,\figcy) {};
            \else
                \draw[->,black!60,line width=0.65pt]
                    ({\figx-0.065},\figcy)
                    -- ({\snapx+0.065},\figcy);
                \filldraw[blue!75!black,fill=white,line width=0.75pt]
                    (\figx,\figcy) circle (0.055);
                \node[feasible] at (\snapx,\figcy) {};
            \fi

            \draw[black!27,densely dotted,line width=0.45pt]
                (\snapx,4.44) -- (\snapx,4.23);
            \draw[black!27,densely dotted,line width=0.45pt]
                (\snapx,3.62) -- (\snapx,\guidestop);

            \draw[black!65,line width=0.6pt]
                (\snapx,\fy) -- (\snapx,\sampley);
            \filldraw[black!75,fill=white,line width=0.65pt]
                (\snapx,\fy) circle (0.045);
            \node[feasible] at (\snapx,\sampley) {};
        }

        \begin{scope}[shift={(\figcx,\figcy)}]
            \draw[black!55,line width=0.5pt]
                (18:0.75)
                arc[start angle=18,end angle=54,radius=0.75];
            \node[black!70,fill=white,inner sep=1.5pt]
                at (35:1.65)
                {$\Delta\theta=\pi/(d+1)$};
        \end{scope}

        \pgfmathsetmacro{\fzeroY}
            {\plotbase+\plotscale*(figf(0)-1.10)}
        \pgfmathsetmacro{\pzeroY}
            {\plotbase+\plotscale*(figp(0)-1.10)}

        \draw[black,line width=0.85pt]
            (1.97,\fzeroY) -- (\figleft,\fzeroY);
        \draw[red!75!black,line width=0.85pt]
            (1.97,\pzeroY) -- (\figleft,\pzeroY);

        \draw[black!65,line width=0.65pt]
            (1.78,\fzeroY) -- (1.64,\fzeroY)
            -- (1.64,\pzeroY) -- (1.78,\pzeroY);
        \node[anchor=east,align=center]
            at (1.46,{(\fzeroY+\pzeroY)/2})
            {total\\error};

        \node[anchor=east]
            at (1.88,{\fzeroY-0.24}) {$f(0)$};
        \draw[black!55,line width=0.45pt]
            (1.92,{\fzeroY-0.15}) -- (2.02,\fzeroY);

        \node[anchor=east,text=red!75!black]
            at (1.88,{\pzeroY+0.25}) {$\widehat P_d(0)$};
        \draw[red!65!black,line width=0.45pt]
            (1.92,{\pzeroY+0.15}) -- (2.02,\pzeroY);

        \node[anchor=west] at (2.70,3.27)
            {Extrapolate to $s=0$};
        \draw[->,black!55,line width=0.6pt]
            (3.02,3.05)
            .. controls (2.76,2.62) and (2.40,2.08)
            .. (2.10,{\pzeroY+0.08});

        \node[anchor=west,font=\footnotesize\bfseries]
            at (10.30,8.48) {Equal-angle nodes};
        \node[anchor=west] at (10.30,7.65)
            {$\displaystyle
                \theta_j=\frac{(2j+1)\pi}{2(d+1)}$};

        \filldraw[blue!75!black,fill=white,line width=0.75pt]
            (10.40,6.80) circle (0.055);
        \node[anchor=west] at (10.67,6.80)
            {$\displaystyle
                s_j=\frac r2(1+\cos\theta_j)$};

        \draw[black!20,line width=0.45pt]
            (10.30,6.23) -- (15.18,6.23);

        \node[anchor=west,font=\footnotesize\bfseries]
            at (10.30,5.85) {Integer step counts};
        \node[anchor=west] at (10.30,5.05)
            {$\displaystyle
                \nu_j=\left\lceil\frac1{s_j}\right\rceil$};

        \node[feasible] at (10.40,4.22) {};
        \node[anchor=west] at (10.67,4.22)
            {$\displaystyle
                \widehat s_j=\frac1{\nu_j}\le s_j$};

        \draw[black!20,line width=0.45pt]
            (10.30,3.75) -- (15.18,3.75);

        \node[anchor=west,font=\footnotesize\bfseries]
            at (10.30,3.42) {Sampling and extrapolation};

        \draw[black,line width=0.9pt]
            (10.37,2.93) -- (10.92,2.93);
        \node[anchor=west] at (11.08,2.93)
            {function $f(s)$};

        \draw[red!75!black,densely dashed,line width=0.95pt]
            (10.37,2.47) -- (10.92,2.47);
        \node[anchor=west] at (11.08,2.47)
            {interpolant $\widehat P_d(s)$};

        \filldraw[black!75,fill=white,line width=0.65pt]
            (10.53,2.01) circle (0.045);
        \node[anchor=west] at (10.85,2.01)
            {exact $f(\widehat s_j)$};

        \node[feasible] at (10.53,1.62) {};
        \node[anchor=west] at (10.85,1.62)
            {estimate $\widehat f(\widehat s_j)$};

        \node[anchor=west] at (10.30,1.09)
            {$\widehat P_d(\widehat s_j)
                =\widehat f(\widehat s_j)$};
        \node[anchor=west] at (10.30,0.58)
            {$\abs{\widehat f(\widehat s_j)
                -f(\widehat s_j)}\le\eta$};
    \end{tikzpicture}
    \caption{Construction of feasible interpolation nodes and endpoint estimation. (a) Equal-angle points on the semicircle project to ideal Chebyshev--Gauss nodes $s_j$ (blue circles). Rounding $1/s_j$ upward gives integer step counts $\nu_j=\lceil1/s_j\rceil$ and feasible nodes $\widehat s_j=1/\nu_j$ (red squares). (b) The aligned plot shows $f(s)$, estimates $\widehat f(\widehat s_j)$, and the polynomial $\widehat P_d(s)$ interpolating those estimates. Evaluating the polynomial at $s=0$ gives the endpoint estimate. The bracket marks its total error relative to $f(0)$. Curves, sampling errors, and node shifts are schematic.}
    \label{fig:interpolation-geometry}
\end{figure*}

The endpoint error comes from polynomial approximation and uncertainty in the estimated circuit values. To bound these contributions, let $f$ be a real-valued function on $[0,r]$, where $r>0$.
For an integer $d\ge1$, choose $d+1$ distinct nodes $s_0,\ldots,s_d\in(0,r)$. Let $P_d f$ be the unique polynomial of degree at most $d$ that agrees with $f$ at these nodes.
The Lagrange cardinal polynomials are
\[
    \ell_j(s):=
    \prod_{\substack{i=0\\i\ne j}}^{d}
    \frac{s-s_i}{s_j-s_i}.
\]
With exact node values, the interpolant at zero is
\[
    (P_d f)(0)=\sum_{j=0}^{d}\ell_j(0)f(s_j).
\]
Here $\ell_j(0)$ is the weight of node $s_j$ in the endpoint value. The interpolation bias is therefore $\abs{f(0)-(P_d f)(0)}$. For $f\in C^{d+1}([0,r])$, Lemma~\ref{lem:derivative-interp-remainder} bounds this quantity.

Now replace each $f(s_j)$ by an estimate $\widehat f(s_j)$ at the same node and denote the resulting interpolant by $\widehat P_d:=P_d\widehat f$. Since both interpolants use the same weights, their difference at zero is
\[
    \widehat P_d(0)-(P_d f)(0)
    =\sum_{j=0}^{d}\ell_j(0)\bigl(\widehat f(s_j)-f(s_j)\bigr).
\]
If each node estimate has absolute error at most $\eta$, this change has magnitude at most $\eta\sum_{j=0}^{d}\abs{\ell_j(0)}$ (Lemma~\ref{lem:endpoint-data-perturbation}).
Combining this estimate with the interpolation bias bound gives
\begin{equation}
    \begin{aligned}
        \abs{f(0)-\widehat P_d(0)}
        &\le
        \frac{\sup_{0\le s\le r}\abs{f^{(d+1)}(s)}}{(d+1)!}
        \prod_{j=0}^{d}s_j
        \\
        &\quad+
        \eta\sum_{j=0}^{d}\abs{\ell_j(0)}.
    \end{aligned}
    \label{eq:endpoint-total-error}
\end{equation}

The node product $\prod_{j=0}^{d}s_j$ enters the interpolation bias bound, while $\sum_{j=0}^{d}\abs{\ell_j(0)}$ bounds the amplification of errors in the node values. We choose Chebyshev--Gauss nodes to control both quantities.
These are the roots of the degree-$(d+1)$ Chebyshev polynomial of the first kind, shifted and scaled from $[-1,1]$ to $[0,r]$~\cite[Ex.~2.4]{trefethen2019approximation},
\begin{equation}
    \begin{aligned}
        s_j
        &=
        \frac r2
        \left(
            1+\cos\frac{(2j+1)\pi}{2(d+1)}
        \right),
        \\
        &\hspace{3em} j=0,\ldots,d.
    \end{aligned}
    \label{eq:cheb-gauss-nodes}
\end{equation}
These nodes lie in $(0,r)$ and cluster near its endpoints. \Cref{lem:cheb-endpoint-cardinal-weights,lem:cheb-node-geometry} give
\[
    \begin{aligned}
        \prod_{j=0}^{d}s_j
        &=
        2\left(\frac r4\right)^{d+1},
        \\
        \sum_{j=0}^{d}\abs{\ell_j(0)}
        &\le
        3\log(d+2).
    \end{aligned}
\]

Assume that $f\in C^\infty([0,r])$ satisfies the following derivative bound with constants $M,C>0$ independent of $k$ and $d$.
\begin{equation}
    \sup_{0\le s\le r}\abs{f^{(k)}(s)}
    \le
    M k!C^k,
    \qquad k=0,1,\ldots.
    \label{eq:interpolation-derivative-growth}
\end{equation}
Proposition~\ref{prop:observable-derivative-bound} establishes this condition for the circuit expectation near zero.
Substituting this bound with $k=d+1$ and the node properties above into Eq.~\eqref{eq:endpoint-total-error} gives
\begin{equation}
    \begin{aligned}
        \abs{f(0)-\widehat P_d(0)}
        &\le
        2M\left(\frac{Cr}{4}\right)^{d+1}
        \\
        &\quad+
        3\eta\log(d+2).
    \end{aligned}
    \label{eq:cheb-endpoint-error}
\end{equation}
For fixed $M,C,r$ with $Cr<4$, the bias bound decreases geometrically with $d$, while errors in the node values are amplified by at most $3\log(d+2)$.

An ideal node $s_j$ may correspond to a non-integer step count $1/s_j$. We round this count up and use its reciprocal as the circuit node,
\begin{equation}
    \nu_j
    :=
    \left\lceil\frac{1}{s_j}\right\rceil,
    \qquad
    \widehat s_j
    :=
    \frac{1}{\nu_j}
    \le s_j.
    \label{eq:snapped-cheb-nodes}
\end{equation}

We compute the interpolation weights at the adjusted nodes $\widehat s_j$ shown in Fig.~\ref{fig:interpolation-geometry}. Since $\widehat s_j\le s_j$, rounding cannot increase the node product. For distinct adjusted nodes, the first term in Eq.~\eqref{eq:cheb-endpoint-error} therefore still bounds the interpolation bias.

For $r\le\pi^2/[16(d+1)^2]$, Corollary~\ref{cor:snapped-cheb-grid} guarantees that the adjusted nodes are distinct and that the sum of their absolute endpoint weights is $\bigO(\log(d+2))$. These properties ensure that the interpolating polynomial is well defined and that node-estimation errors are amplified by at most a logarithmic factor.

Each adjusted node $\widehat s_j=1/\nu_j$ specifies a collision circuit with one reusable ancilla and $\nu_j C_{\mathrm{PF}}$ Pauli rotations. Combining the observable estimates from these circuits with the endpoint weights gives an estimate of the Lindblad expectation at time $T$. Section~\ref{sec:results} uses the first term of Eq.~\eqref{eq:endpoint-total-error} to choose circuit lengths that control the interpolation bias and the second to determine how many repetitions suffice at each node.

\section{Algorithm and main results}
\label{sec:results}

At fixed evolution time $T$, we run collision circuits at the step sizes specified by the adjusted Chebyshev--Gauss nodes in Eq.~\eqref{eq:snapped-cheb-nodes}. We use polynomial interpolation to extrapolate the measured expectation values to zero step size. We then establish accuracy guarantees and bound the maximum number of Pauli rotations per circuit and the total number of circuit executions.

\subsection{Interpolated collision-model estimator}
\label{sec:algorithm}

Fix an evolution time $T>0$ and a bounded Hermitian observable $O$.
We assume that the initial state $\rho_0$ can be prepared afresh for each circuit execution and that $O$ can be measured.
At dimensionless step size $s=1/\nu$, the circuit applies the step channel $\widetilde\Phi_{T/\nu}$ of Sec.~\ref{sec:product-formula} $\nu$ times, giving the exact expectation
\begin{equation}
    g(1/\nu)
    :=
    \Tr\!\left[
        O\,\widetilde\Phi_{T/\nu}^{\circ\nu}(\rho_0)
    \right],
    \qquad \nu\in\NN_{>0}.
    \label{eq:finite-step-observable}
\end{equation}
By Proposition~\ref{prop:observable-derivative-bound}, the target expectation is
\[
    g(0):=\lim_{\nu\to\infty}g(1/\nu)
    =
    \Tr\!\left[O\,e^{T\cL}(\rho_0)\right].
\]

For an integer $d\ge1$, choose a radius $0<r\le\pi^2/[16(d+1)^2]$ to ensure that the nodes remain distinct after snapping.
Use Eqs.~\eqref{eq:cheb-gauss-nodes} and~\eqref{eq:snapped-cheb-nodes} to construct the step counts $\nu_j$ and adjusted nodes $\widehat s_j$ for $j=0,\ldots,d$.

Let $N_{\mathrm{shot}}\ge1$ be an integer.
At node $\widehat s_j$, run the $\nu_j$-step circuit independently $N_{\mathrm{shot}}$ times, preparing $\rho_0$ and measuring $O$ on each run. Denote the outcome of run $k$ by $o_{j,k}$ and the sample mean at node $j$ by $\widehat g(\widehat s_j)$.
These outcomes satisfy
\[
    \mathbb{E}[o_{j,k}]=g(\widehat s_j),
    \qquad
    \abs{o_{j,k}}\le\norm{O}.
\]
Let $\widehat p_d$ be the polynomial of degree at most $d$ interpolating the sample means. With the endpoint weights $\widehat\ell_j(0)$ computed from the adjusted nodes, the algorithm returns
\begin{equation}
    \widehat p_d(0)
    =
    \sum_{j=0}^{d}
    \widehat g(\widehat s_j)\widehat\ell_j(0).
    \label{eq:interpolated-endpoint-estimate}
\end{equation}
The complete procedure is given in Algorithm~\ref{alg:linsic}.

\onecolumngrid
\bigskip
\noindent\begin{minipage}[b]{\textwidth}
\begin{breakablealgorithm}
    \caption{Interpolated collision-model estimator for $g(0)=\Tr[O\,e^{T\cL}(\rho_0)]$.}
    \label{alg:linsic}
    \raggedright
    \noindent\textbf{Circuit access:} Preparation of $\rho_0$, measurement of a bounded Hermitian observable $O$, and implementation of the step channel $\widetilde\Phi_\tau$ in Eq.~\eqref{eq:approx-step-map} using fixed product formulas of order $p\ge2$.\par
    \noindent\textbf{Parameters:} Evolution time $T>0$, integers $d,N_{\mathrm{shot}}\ge1$, and interpolation radius $0<r\le\pi^2/[16(d+1)^2]$.\par
    \begin{algorithmic}[1]
        \Ensure Estimate $\widehat p_d(0)$ of $g(0)$.

        \For{$j=0,1,\ldots,d$}
            \State Set the Chebyshev--Gauss node
            \begin{equation*}
                s_j
                \gets
                \frac{r}{2}
                \left(
                    1+\cos\frac{(2j+1)\pi}{2(d+1)}
                \right).
            \end{equation*}

            \State Set the integer step count and feasible node
            \begin{equation*}
                \nu_j
                \gets
                \left\lceil\frac{1}{s_j}\right\rceil,
                \qquad
                \widehat s_j
                \gets
                \frac{1}{\nu_j}.
            \end{equation*}
        \For{$k=1,\ldots,N_{\mathrm{shot}}$}
            \State Prepare $\rho_0$ and run the collision circuit implementing $\widetilde\Phi_{T\widehat s_j}^{\circ\nu_j}$.
            \State Measure $O$ and record the outcome $o_{j,k}$.
        \EndFor

            \State Form the sample mean
            \begin{equation*}
                \widehat g(\widehat s_j)
                \gets
                \frac{1}{N_{\mathrm{shot}}}
                \sum_{k=1}^{N_{\mathrm{shot}}}o_{j,k}.
            \end{equation*}
        \EndFor

        \State Return the endpoint estimate
        \begin{equation*}
            \widehat p_d(0)
            \gets
            \sum_{j=0}^{d}
            \widehat g(\widehat s_j)
            \prod_{\substack{i=0\\i\ne j}}^{d}
            \frac{-\widehat s_i}{\widehat s_j-\widehat s_i}.
        \end{equation*}
    \end{algorithmic}
\end{breakablealgorithm}
\end{minipage}\par\medskip
\newpage
\twocolumngrid

\subsection{Analysis and performance guarantees}
\label{sec:analysis-guarantees}
\label{sec:structural-results}
\label{sec:main-theorem}

We now establish the accuracy and resource guarantees of Algorithm~\ref{alg:linsic}.
We show how to choose the interpolation parameters and the number of shots per node to achieve an error of at most $\eps$ with probability at least $1-\delta$.
We bound the maximum number of Pauli rotations per circuit and the total number of circuit executions, and compare the circuit sizes required with and \mbox{without extrapolation}.

\onecolumngrid
\begingroup

\stepcounter{footnote}
\definecolor{theoremfill}{RGB}{244,247,249}
\definecolor{theoremborder}{RGB}{148,166,179}
\begin{tcolorbox}[
    width=\textwidth, colback=theoremfill, colframe=theoremborder, boxrule=0.5pt, arc=2pt,
    left=8pt, right=8pt, top=6pt, bottom=6pt
]
\begin{theorem}[Accuracy and resource bounds]
\label{thm:main}
\label{thm:interpolated-collision-guarantee}
\normalfont\leavevmode\par\nopagebreak\smallskip
For any $\eps,\delta\in(0,1)$ with $\eps<\norm{O}$, we can choose the interpolation degree, radius, and number of shots per node so that the estimate returned by Algorithm~\ref{alg:linsic} satisfies
\begin{equation}
    \label{eq:main-guarantee}
    \Pr\!\left[
        \abs{\widehat p_d(0)-\Tr\!\left[O\,e^{T\cL}(\rho_0)\right]}
        \le \eps
    \right] \ge 1-\delta .
\end{equation}
The integer degree $d\ge1$ and the radius $r>0$ can be chosen with the scalings\textsuperscript{\hyperlink{theorem-notation-note}{\thefootnote}}
\begin{equation}
    \label{eq:main-degree-scaling}
    d=\Theta\!\left(\log\frac{2\norm{O}}{\eps}\right),
    \qquad
    r=\Theta\!\left(\frac{1}{d^2+(\Gamma T)^2}\right).
\end{equation}
Let $N_{\mathrm{shot}}$ denote the chosen number of shots per node. The maximum Pauli-rotation count per circuit $C_{\max}$ and the total number of circuit executions $N_{\mathrm{exec}}$ satisfy
\begin{align}
        C_{\max}
        &=\begin{dcases}
            \bigO\!\left(C_{\mathrm{PF}}\log^4\!\frac{2\norm{O}}{\eps}\right),
                & \Gamma T\le\log\!\frac{2\norm{O}}{\eps},\\
            \bigO\!\left(C_{\mathrm{PF}}(\Gamma T)^2\log^2\!\frac{2\norm{O}}{\eps}\right),
                & \Gamma T>\log\!\frac{2\norm{O}}{\eps},
        \end{dcases}\label{eq:main-rotation-cost}\\[3pt]
        N_{\mathrm{exec}}
        &=(d+1)N_{\mathrm{shot}}
        =\tbigO{\frac{\norm{O}^2}{\eps^2}\log\frac{2}{\delta}} .
        \label{eq:main-execution-cost}
\end{align}
\end{theorem}
\end{tcolorbox}
\footnotetext[\value{footnote}]{\hypertarget{theorem-notation-note}{}We write $f=\Theta(h)$ when $c_1h\le f\le c_2h$ for constants $0<c_1\le c_2$. In this theorem, $\tbigO{\cdot}$ hides only polylogarithmic factors in $2\norm{O}/\eps$.}
\endgroup
\twocolumngrid

We estimate the observable by combining measurements from circuits run at several step sizes. Equation~\eqref{eq:main-rotation-cost} bounds the number of Pauli rotations in the longest of these circuits.
For a fixed model and evolution time, asking for a more precise estimate ultimately leads us to the first case. The rotation bound then grows only as the fourth power of $\log(2\norm{O}/\eps)$.
If we hold the accuracy fixed and evolve the same system for longer, we enter the second case once $\Gamma T$ exceeds that logarithm. The bound then grows quadratically with the evolution time.
Equation~\eqref{eq:main-execution-cost} gives the total number of runs sufficient to reach the requested accuracy and confidence.
Theorem~\ref{thm:explicit-parameter-guarantee} in Supplemental Material, Appendix~\ref{app:main-proof}, gives explicit parameter choices and constants.

For fixed problem parameters, the first-order bound in Eq.~\eqref{eq:collision-error} shows that $\bigO(1/\eps)$ collision steps at a single step size suffice for channel error at most $\eps$ when the collision unitaries are exact~\cite{pocrnic2023repeated}.
With extrapolation, $\bigO(\log^4(1/\eps))$ collision steps per circuit suffice to estimate the observable to accuracy $\eps$.
Since each step uses a fixed number $C_{\mathrm{PF}}$ of Pauli rotations, the maximum Pauli-rotation count per circuit, $C_{\max}\le C_{\mathrm{PF}}\nu_{\max}$, has the same precision dependence.
This gives an exponential improvement in the precision dependence of the per-circuit resource bound, while retaining an $\eps^{-2}$ sampling dependence up to logarithmic factors. The collision circuits use a single ancilla qubit, which is reset after each elementary interaction. Reset costs therefore scale with the number of elementary interactions, while state preparation and measurement are required once per circuit execution. Including these additional implementation costs preserves the stated precision scalings, provided the cost of each operation is independent of $\eps$.

To prove Theorem~\ref{thm:main}, we apply the endpoint error bound in Eq.~\eqref{eq:endpoint-total-error} with $f=g$ at the snapped nodes $\widehat s_j$. For a smooth extension of $g$ to $[0,r]$ and distinct snapped nodes, this gives
\begin{equation}
    \begin{aligned}
        \abs{\widehat p_d(0)-g(0)}
        &\le
        \frac{\sup_{0\le s\le r}\abs{g^{(d+1)}(s)}}{(d+1)!}
        \prod_{j=0}^{d}\widehat s_j
        \\
        &\quad+
        \eta\sum_{j=0}^{d}\abs{\widehat\ell_j(0)},
    \end{aligned}
    \label{eq:main-estimator-error}
\end{equation}
whenever $\max_{0\le j\le d}\abs{\widehat g(\widehat s_j)-g(\widehat s_j)}\le\eta$.

To bound the first term, we extend $g$ from the available circuit step sizes to the entire interval $[0,r]$. Each interaction factor contributes $\sqrt{\tau}$, and tracing out the ancilla removes terms with an odd number of these factors. The implemented step channel therefore has an expansion $\widetilde\Phi_\tau=\Id+\tau\cL+\bigO(\tau^2)$ for product formulas of order $p\ge2$ (Lemma~\ref{lem:implemented-step-series}).

\begin{samepage}
For small $\tau>0$, we define the effective generator as the logarithm of the step channel divided by its duration,
\[
    \cL_{\mathrm{eff}}(\tau):=\frac{1}{\tau}\log\widetilde\Phi_\tau.
\]
\par
\end{samepage}
When $\tau=T/\nu$, this generator lets us write all $\nu$ steps as a single evolution over time $T$,
\[
    \widetilde\Phi_\tau^{\circ\nu}
        =e^{\nu\tau\cL_{\mathrm{eff}}(\tau)}
        =e^{T\cL_{\mathrm{eff}}(\tau)}.
\]
The linear term in the step channel gives $\cL_{\mathrm{eff}}(0)=\cL$ by continuity.

At fixed time $T$, the perturbation $\cL_{\mathrm{eff}}(Ts)-\cL$ has a convergent series in positive powers of $s=\tau/T$ near zero. We iterate Duhamel's formula (Lemma~\ref{lem:duhamel-identity}) to expand the evolution about $e^{T\cL}$, with each perturbation inserted between intervals of Lindblad evolution. Collecting terms with the same power of $s$ and taking the expectation of $O$ gives
\[
    \begin{aligned}
        g(s)&=\Tr\!\left[O\,e^{T\cL_{\mathrm{eff}}(Ts)}(\rho_0)\right]\\
            &=g(0)+\sum_{k\ge1} c_k s^k .
    \end{aligned}
\]
This function agrees with the exact circuit expectations at feasible step sizes near zero, and $g(0)$ is the target Lindblad expectation. To bound the bias, we need to control $g^{(d+1)}$ from zero to the largest interpolation node. For $\Gamma>0$, Proposition~\ref{prop:observable-derivative-bound} uses the series coefficients to find such an interval $[0,r_\Gamma]$, whose width depends only on $\Gamma T$. For any $r\le r_\Gamma$, termwise differentiation bounds the derivative factor in Eq.~\eqref{eq:main-estimator-error} by $2\norm{O}/r_\Gamma^{d+1}$.

The other factor in the bias term of Eq.~\eqref{eq:main-estimator-error} is the product of the distances from the nodes to zero. For the ideal Chebyshev--Gauss nodes it equals $2(r/4)^{d+1}$. Since $\widehat s_j\leq s_j$, rounding cannot increase the node product. With $r\le r_\Gamma$, the two factors give a bias of at most $\norm{O}4^{-d}$. This geometric decay is why a degree logarithmic in $2\norm{O}/\eps$ suffices.

In the second term, an error at node $j$ changes the extrapolated value by that error times the weight $\widehat\ell_j(0)$. For the ideal nodes, the sum of the absolute weights is the value of the Lebesgue function at zero, $\Lambda_0=\sum_{j=0}^{d}\abs{\ell_j(0)}$. Lemma~\ref{lem:cheb-endpoint-cardinal-weights} gives $\Lambda_0\le 3\log(d+2)$. Under the rounding condition below, Corollary~\ref{cor:snapped-cheb-grid} bounds the corresponding sum $\widehat\Lambda_0$ for the snapped nodes by a constant multiple of $\Lambda_0$. Errors of at most $\eta$ at the nodes therefore contribute at most $\eta\widehat\Lambda_0$ at zero, so a per-node accuracy proportional to $\eps/\log(d+2)$ suffices. Hoeffding's inequality and a union bound give the sufficient shot count in Eq.~\eqref{eq:explicit-weight-shot-choice}. With this choice, all node estimates meet the required accuracy with probability at least $1-\delta$.

For $\Gamma>0$, we choose $r=\min\{r_\Gamma,1/[4(d+1)^2]\}$. The first restriction ensures that the derivative bound in Proposition~\ref{prop:observable-derivative-bound} applies. The second keeps the rounded nodes distinct and controls the growth of their interpolation weights. Since the longest circuit uses $\bigO(d^2/r)$ steps, the smaller of the two radii determines the scaling of the rotation count in Eq.~\eqref{eq:main-rotation-cost}.

\newenvironment{benchmarkfigure}
  {\par\medskip\noindent\begin{minipage}{\linewidth}
   \captionsetup{type=figure,justification=revtexjustified,singlelinecheck=false}%
   \centering}
  {\end{minipage}\par\medskip}

\section{Numerical accuracy and resource estimates}
\label{sec:numerics}

\begin{table*}[t]
\centering
\small
\hypersetup{hidelinks}
\setlength{\tabcolsep}{2pt}
\renewcommand{\arraystretch}{1.15}
\captionsetup{justification=revtexjustified,singlelinecheck=false}
\caption{Numerical benchmarks for \textsf{LINSIC}. Qubit counts show the system register plus one reusable ancilla. All circuits use the symmetric second-order product formula.}
\label{tab:benchmarks}

\begin{minipage}{\textwidth}
{\sffamily\bfseries Benchmark settings}\par\smallskip
\begin{tabular*}{\linewidth}{@{\extracolsep{\fill}}p{0.225\linewidth}c p{0.192\linewidth}p{0.205\linewidth}c c@{}}
\hline
\textbf{Model} & \textbf{Qubits} & \textbf{Jump operators} & \textbf{Observable} & \textbf{Time} & \textbf{Degree \(d\)} \\
\hline\noalign{\vskip 3pt}
\raggedright Dissipative TFIM\newline Sec.~\ref{sec:numerical-tfim}
  & \(6+1\) & \raggedright 6 local amplitude-damping jumps & \raggedright Mean magnetization \(\langle M_z\rangle\) & \(JT=5\) & 1--8 \\[3pt]
\raggedright Collective emitters\newline Sec.~\ref{sec:numerical-emitters}
  & \(9+1\) & \raggedright 9 collective decay modes & \raggedright Excitation fraction \(n_e\), variance \(\operatorname{Var}(N_e)/N\) & \(\gamma_0 T\le 4\) & 2--4 \\[3pt]
\raggedright Quantum diode\newline App.~\ref{app:diode}
  & \(4+1\) & \raggedright 4 boundary pump and loss operators & \raggedright Currents, rectification ratio \(R\) & \(JT=2\times10^4\) & 4 \\[3pt]
\raggedright Nonintegrable XXZ chain\newline App.~\ref{app:xxz}
  & \(10+1\) & \raggedright 4 boundary pump and loss operators & \raggedright Bond currents, magnetization & \(JT\le 80\) & 4 \\[3pt]
\raggedright FMO light harvesting\newline App.~\ref{app:light-harvesting}
  & \(3+1\) & \raggedright 7 dephasing operators and 1 sink & \raggedright Sink population & \(T=5\,\mathrm{ps}\) & 4 \\[3pt]
\raggedright LHCII light harvesting\newline App.~\ref{app:light-harvesting}
  & \(4+1\) & \raggedright 196 thermal operators (182 transition, 14 dephasing) & \raggedright Cluster population & \(T\le 20\,\mathrm{ps}\) & 4 \\
\noalign{\vskip 3pt}\hline
\end{tabular*}

\medskip
{\sffamily\bfseries Circuit costs and observable errors}\par\smallskip
\begin{tabular*}{\linewidth}{@{\extracolsep{\fill}}l p{0.39\linewidth}r r@{}}
\hline
\textbf{Model} & \textbf{Quantity compared} & \textbf{Direct collisions} & \textbf{\textsf{LINSIC}} \\
\hline\noalign{\vskip 3pt}
Dissipative TFIM & \raggedright \(C_{\max}\) (Pauli rotations) at \(\eps=10^{-7}\) & \(7{,}806{,}600\) & \(67{,}950\) \\[2pt]
Collective emitters & \raggedright Error in \(n_e\) at \(\gamma_0 T=4\) & \(9.80\times10^{-5}\) & \(1.54\times10^{-6}\) (\(d=2\)) \\[2pt]
Quantum diode & \raggedright Maximum relative error in \(R\) & \(8.22\times10^{-5}\) & \(5.52\times10^{-7}\) \\[2pt]
XXZ spin transport & \raggedright Maximum bond-current error at \(JT=80\) & \(3.41\times10^{-5}J\) & \(7.15\times10^{-8}J\) \\[2pt]
FMO & \raggedright Sink-population error & \(\ge 1.10\times10^{-5}\) & \(\le 1.91\times10^{-8}\) \\[2pt]
LHCII & \raggedright Cluster-population error at \(20\,\mathrm{ps}\), both initial pigments & \(\ge 2.39\times10^{-4}\) & \(\le 7.68\times10^{-12}\) \\
\noalign{\vskip 3pt}\hline
\end{tabular*}

\smallskip\footnotesize\raggedright
We obtain each reference value by independently solving the Lindblad equation with the same initial state and evolution time as the collision circuits. We report deterministic absolute errors, except for the rectification ratio \(R\), for which we report relative error.
\end{minipage}
\end{table*}

We study the numerical accuracy and resource requirements of \textsf{LINSIC} across several models of open quantum dynamics, summarized in Table~\ref{tab:benchmarks}. We begin with the dissipative transverse-field Ising model (TFIM) and examine how interpolation parameters affect accuracy and circuit size. We also examine whether the savings from shorter circuits outweigh the additional measurement repetitions needed for extrapolation. We then test the method on collective radiative decay, in which nonlocal jump operators combine emission amplitudes from different sites, and estimate how circuit requirements could scale with array size. Additional benchmarks in Appendix~\ref{app:additional-numerics} examine current rectification in a quantum diode, transport in a ten-site XXZ chain, and excitation dynamics in the Fenna--Matthews--Olson (FMO) complex and light-harvesting complex II (LHCII).

We compare \textsf{LINSIC} with direct collision simulation, which uses a single step size for each estimate. Both methods use the same fixed symmetric second-order product formula. Each factor is an ideal Pauli rotation $\exp(-\ii\theta P)=\cos\theta\,I-\ii\sin\theta\,P$ on the system--ancilla register. We evaluate the product formula directly or through an equivalent reduced channel, without decomposing the rotations into native gates. We compute observable expectation values deterministically and compare them with independently checked Lindblad references to assess the approximation error. For the TFIM resource study, we separately estimate the number of measurement shots sufficient to reach a specified total accuracy and success probability. These estimates account for both the deterministic approximation error and statistical fluctuations from independent ideal measurements.

\Needspace{10\baselineskip}
For the Ising benchmark, we use three \mbox{resource measures.}
\begin{align}
 C_{\max} &= C_{\mathrm{PF}}\max_j\nu_j, \notag\\
 N_{\mathrm{exec}} &= \sum_jN_j, \notag\\
 W &= C_{\mathrm{PF}}\sum_jN_j\nu_j.
 \label{eq:numerical-resources}
\end{align}
Here $C_{\max}$ counts Pauli rotations in the longest circuit, $N_{\mathrm{exec}}$ counts circuit executions, and $W$ counts Pauli rotations across all executions. Each full collision step uses $C_{\mathrm{PF}}$ rotations, and $N_j$ is the number of executions at node $j$. These counts exclude hardware overheads, state preparation, and measurement gates.

\subsection{Dissipative transverse-field Ising chain}
\label{sec:numerical-tfim}
\label{sec:resource_estimation}

\begin{tcolorbox}[
 colback=pink!12,
 colframe=pink!70!black,
 boxrule=0.8pt,
 arc=2pt,
 left=5pt,
 right=5pt,
 top=5pt,
 bottom=5pt,
 title={\textcolor{pink!25!black}{\sffamily Numerical takeaway}},
 fontupper=\small,
 fonttitle=\bfseries,
 coltitle=black
]
\begin{itemize}[leftmargin=*,nosep]
 \item \textbf{Test:} We vary the interpolation degree and radius to see how they affect the cost of estimating the mean magnetization of a six-site dissipative Ising chain at $JT=5$.
 \item \textbf{Result:} At $\eps=10^{-7}$, the best tested setting ($d=2$, $r=0.033$) reduced the number of Pauli rotations in the longest circuit by a factor of 115 compared with direct collisions. Across all runs budgeted for 95\% confidence, direct collisions would use 56.7 times as many Pauli rotations as \textsf{LINSIC}.
 \item \textbf{Interpretation:} At $\eps=10^{-7}$, \textsf{LINSIC} extrapolates from three shorter circuits and uses fewer Pauli rotations overall, even after accounting for roughly five times as many runs.
\end{itemize}
\end{tcolorbox}

\begin{benchmarkfigure}
 \includegraphics[width=\linewidth]{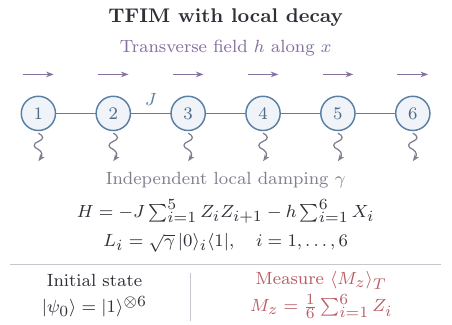}
 \caption{Dissipative transverse-field Ising chain. Six spins have nearest-neighbor coupling $J$, transverse field $h=J$, and independent amplitude damping at rate $\gamma=0.1J$. Wavy arrows denote decay from $|1\rangle$ to $|0\rangle$. Straight arrows indicate the field's $x$ direction in spin space. We follow the mean Pauli magnetization from the initial state $|1\rangle^{\otimes6}$ to $JT=5$.}
 \label{fig:tfim-setup}
\end{benchmarkfigure}

We consider a transverse-field Ising chain with local amplitude damping~\cite{liu2022solving}. For the six-site chain with open boundaries shown in Fig.~\ref{fig:tfim-setup}, the Hamiltonian and jump operators are
\begin{align}
 H&=-J\sum_{i=1}^{5}Z_iZ_{i+1}-h\sum_{i=1}^{6}X_i,\notag\\
 L_i&=\sqrt{\gamma}\,|0\rangle_i\langle1|,\qquad i=1,\ldots,6.
 \label{eq:numerical-tfim-model}
\end{align}
We set $h=J$, so the transverse field on each site and the Ising interaction on each bond have the same strength. We choose $\gamma/J=0.1$ and evolve to $JT=5$, corresponding to half the decay time of an isolated, undriven spin ($\gamma T=0.5$). We start from $|1\rangle^{\otimes 6}$ so that every site can decay from the outset. At time $T$, we estimate the mean magnetization $\langle M_z\rangle$, where $M_z=\frac{1}{6}\sum_{i=1}^{6} Z_i$ and $\|M_z\|=1$.

\Needspace{5\baselineskip}
\emph{Accuracy at fixed radius.} At each radius shared by the three interpolation degrees in Fig.~\ref{fig:tfim-cheb}(a), increasing the degree from two to four reduces the bias in the magnetization. It also moves the smallest interpolation node closer to zero. Since smaller nodes require more collision steps, the gain in accuracy comes at the cost of a longer circuit.

\onecolumngrid
\begin{benchmarkfigure}
 \includegraphics[width=\linewidth]{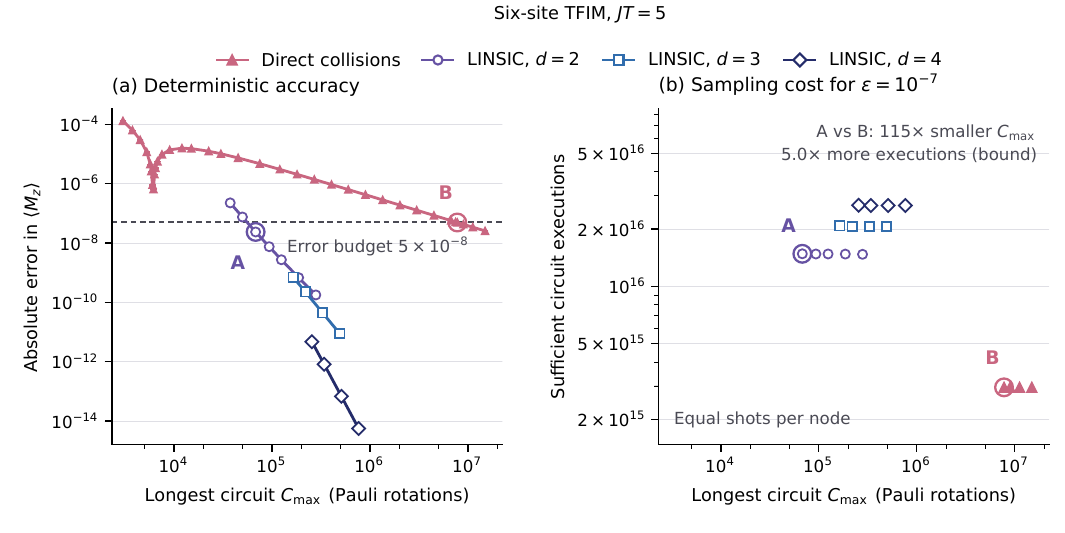}
 \caption{Accuracy and measurement cost for the six-site TFIM at $JT=5$. Pink triangles denote direct collisions. Circles, squares and diamonds denote \textsf{LINSIC} at $d=2$, $3$ and $4$. Each interpolation curve varies $r$ at fixed $d$, with smaller radii to the right. For each parameter choice, $C_{\max}$ counts Pauli rotations in the longest circuit used to estimate the observable. (a) Absolute deterministic error in $\langle M_z\rangle$. The dashed line marks the deterministic error budget $5\times10^{-8}$. Direct-collision error bars estimate numerical uncertainty from finite-precision calculations. The isolated dip occurs because the magnetization errors at $\nu=40$ and $41$ have opposite signs. Lines connect evaluated parameter choices. (b) Sufficient total circuit executions for target error $\eps=10^{-7}$ and statistical failure probability $\delta=0.05$, using equal shots per node. Only parameter choices satisfying the deterministic error limit in (a), including numerical uncertainty, are shown. A and B identify the smallest tested $C_{\max}$ satisfying this limit for \textsf{LINSIC} and direct collisions, respectively.}
 \label{fig:tfim-cheb}
\end{benchmarkfigure}
\newpage
\twocolumngrid

\emph{Cost at fixed accuracy.} We allow half the target error for bias and half for sampling, and budget equal shots per node for $95\%$ confidence. At $\eps=10^{-7}$, we retain the tested settings that satisfy both the bias budget and the node-rounding restriction. Among these, $d=2$ and $r=0.033$ minimize both the maximum circuit size and the total Pauli-rotation count (Fig.~\ref{fig:tfim-resource-selection}). Its three circuits are short enough to save rotations overall, even with the additional executions compared with direct collisions [Fig.~\ref{fig:tfim-cheb}(b) and Table~\ref{tab:tfim-resource-details}]. At the looser targets $10^{-3}$ and $10^{-5}$, direct collisions cost less on both measures.

\emph{Comparison with the theoretical bound.} At the same target accuracy of $10^{-7}$, the explicit parameter choices in Theorem~\ref{thm:explicit-parameter-guarantee} give a sufficient degree of 13 and a maximum circuit size of $1.07\times10^{10}$ Pauli rotations. In our six-site benchmark, the degree-two estimate of the mean magnetization at $JT=5$ meets the same target with $67{,}950$ rotations in the longest circuit. The general guarantee is therefore conservative in this setting. Supplemental Material, Appendix~\ref{app:tfim-resource-details}, gives the parameter choices and numerical checks.

\onecolumngrid
\begin{benchmarkfigure}
 \includegraphics[width=\linewidth]{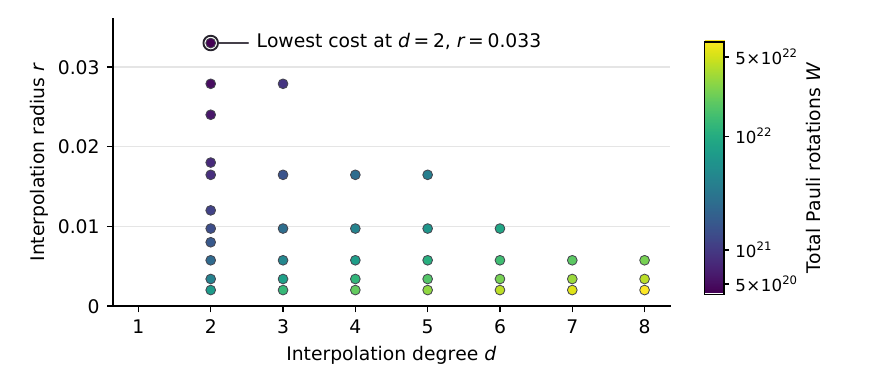}
 \caption{Cost of estimating the magnetization of the six-site Ising chain at $JT=5$ with \textsf{LINSIC}. Each dot marks a tested degree and radius that satisfy the radius restriction in Algorithm~\ref{alg:linsic} and meet the deterministic error budget of $5\times10^{-8}$ after accounting for numerical uncertainty. Color shows the total number of Pauli rotations $W$ across all circuit executions for $\eps=10^{-7}$ and $\delta=0.05$, with equal shots per node. The circled point has the lowest $W$ among the settings shown.}
 \label{fig:tfim-resource-selection}
\end{benchmarkfigure}
\medskip
\twocolumngrid

\subsection{Collective radiative decay}
\label{sec:numerical-emitters}
\label{sec:emitter-resource-projections}

\begin{tcolorbox}[
 colback=pink!12,
 colframe=pink!70!black,
 boxrule=0.8pt,
 arc=2pt,
 left=5pt,
 right=5pt,
 top=5pt,
 bottom=5pt,
 title={\textcolor{pink!25!black}{\sffamily Numerical takeaway}},
 fonttitle=\bfseries,
 coltitle=black
]
\begin{itemize}[leftmargin=*,nosep]
 \item \textbf{Test:} A nine-emitter array tests spatially extended jump operators, collective excitation decay and excitation-number fluctuations.
 \item \textbf{Result:} At $\gamma_0T=4$, degree-two \textsf{LINSIC} reduces the excitation-fraction error from $9.80\times10^{-5}$ to $1.54\times10^{-6}$ and the error in the excitation-number variance per emitter from $7.88\times10^{-5}$ to $1.04\times10^{-7}$. Its longest circuit uses $934$ collision steps, compared with $2{,}554$ for direct collisions.
 \item \textbf{Interpretation:} Fits to arrays of at most ten emitters suggest billion-rotation circuits for a $10\times10$ array, but these are conditional projections rather than demonstrated large-array costs.
\end{itemize}
\end{tcolorbox}

We next apply \textsf{LINSIC} to collective radiative decay in an ordered emitter array. Here, the emitters couple to a shared radiation field, giving rise to jump operators that extend across the array. Interference between emission paths can enhance or suppress decay, producing superradiant and subradiant modes. Photon-storage protocols can exploit this interference to reduce emission into unwanted modes while retaining efficient coupling to a chosen optical channel~\cite{asenjogarcia2017storage}. The same photon-mediated interactions also affect optical-lattice clocks, altering the decay of the clock signal and shifting the measured atomic frequency~\cite{henriet2019clock}. To examine how well \textsf{LINSIC} captures the underlying collective dynamics, we calculate the remaining excitation and its fluctuations. We then estimate the circuit resources required for larger arrays.

\clearpage
\begin{benchmarkfigure}
 \includegraphics[width=\linewidth]{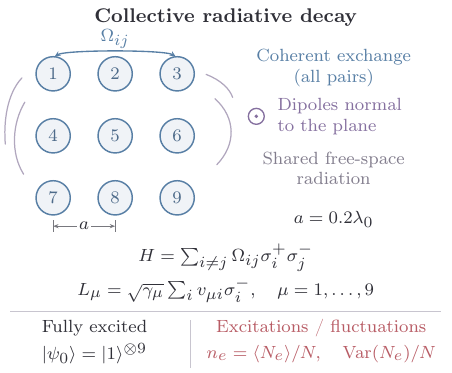}
 \caption{\textbf{Collective radiative decay.} Nine two-level emitters form an open square array with spacing $a=0.2\lambda_0$ and perpendicular dipoles. Their shared free-space radiation field produces coherent exchange and collective decay. The curved link indicates an exchange coupling, and gray arcs represent the common environment.}
 \label{fig:collective-decay-setup}
\end{benchmarkfigure}

\emph{Dynamics of the nine-emitter array.} We consider an open $3\times3$ square array with spacing $a=0.2\lambda_0$ and dipoles perpendicular to its plane, as shown in Fig.~\ref{fig:collective-decay-setup}. Here $\lambda_0$ is the transition wavelength and $\gamma_0$ is the isolated-emitter decay rate. All emitters are initially excited. In a frame rotating at the atomic transition frequency, the free-space Markovian dynamics are described by the Hamiltonian and collective jump operators~\cite{lehmberg1970radiation,asenjogarcia2017storage}
\begin{equation}
 H=\sum_{i\ne j}\Omega_{ij}\sigma_i^+\sigma_j^- ,
 \qquad L_\mu=\sqrt{\gamma_\mu}\sum_i v_{\mu i}\sigma_i^- .
 \label{eq:numerical-emitter-model}
\end{equation}

The couplings $\Omega_{ij}$ exchange excitations between emitters. Diagonalizing the decay matrix gives the rates $\gamma_\mu$ and the mode profiles $v_{\mu i}$, so each jump can involve emitters across the array.

Figure~\ref{fig:collective-emitters} shows the excitation fraction $n_e=\langle N_e\rangle/N$ and the variance of the excitation number $N_e$ per emitter. We obtain the variance by separately extrapolating the excitation fraction and the pair expectation. At $\gamma_0T=4$, about $6.0\%$ of the initial excitation remains in the array, compared with $1.8\%$ for independently decaying emitters. At this time, degree-two \textsf{LINSIC} estimates both the excitation fraction and the excitation-number variance per emitter more accurately than direct collisions. At each sampled time, the direct comparison uses as many steps as the longest degree-four circuit. Across the sampled times, the degree-four errors for both observables are within the numerical uncertainty of the comparison.

\onecolumngrid
\begin{benchmarkfigure}
 \includegraphics[width=\linewidth]{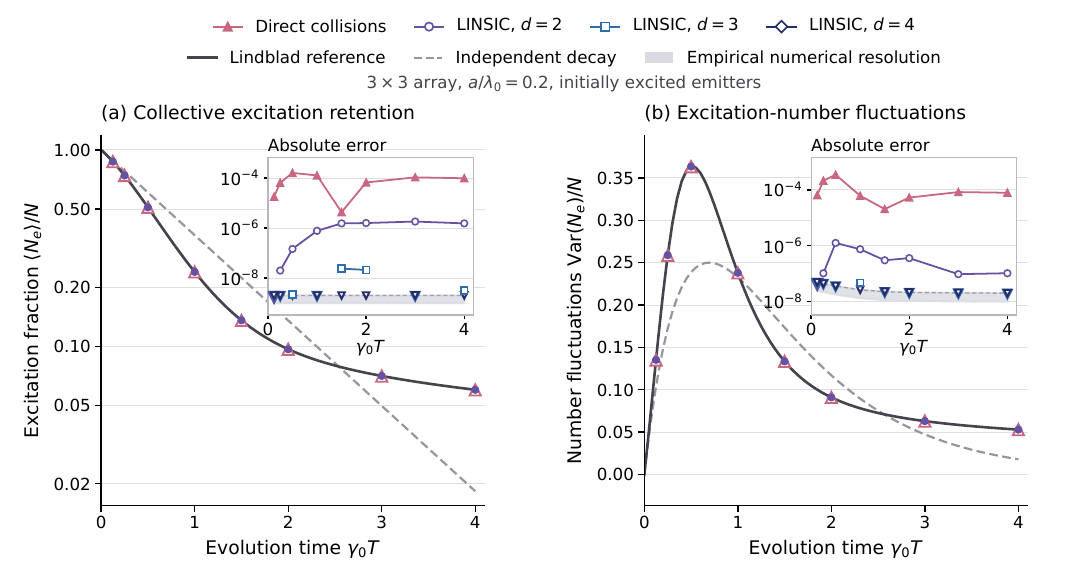}
 \caption{Collective decay from the fully excited state in the nine-emitter array. (a) Excitation fraction. (b) Excitation-number variance per emitter. Dark curves show the Lindblad reference, and gray dashed curves show independent decay. Main-panel markers compare degree-two \textsf{LINSIC} with direct collisions. Insets show absolute errors for $d=2,3,4$. At each time, direct collisions match the longest degree-four circuit. Gray bands span the empirical numerical uncertainties across methods. Open downward triangles mark unresolved errors and are plotted at the corresponding uncertainty estimates.}
 \label{fig:collective-emitters}
\end{benchmarkfigure}
\newpage
\twocolumngrid

\emph{Projected circuit sizes for larger arrays.} Larger arrays can enter the subradiant regime while several excitations remain, making correlations between emitters important for their subsequent decay. Classical cumulant approximations truncate these correlations and can lose accuracy in this regime. Neural-state methods have extended simulations to $6\times6$ arrays, with quantum-trajectory benchmarks at $4\times4$~\cite{lagnese2026subradiance}. We therefore fit error models to simulations of arrays with at most ten emitters and use these models to project circuit sizes for larger arrays.

For the projection to a $10\times10$ square, we evaluate the excitation fraction at $\gamma_0T=4$ on five arrays with four to ten emitters. For an array of $N$ emitters, let $E_{d,N}(r)$ denote the signed error in the excitation fraction, defined as the extrapolated value minus the Lindblad reference. The node product in the interpolation remainder of Eq.~\eqref{eq:endpoint-total-error} motivates the leading small-radius dependence
\begin{equation}
 E_{d,N}(r)\simeq a_{d+1}(N)\prod_{j=0}^{d}\hat s_j,
 \qquad d=2,4.
 \label{eq:emitter-leading-bias}
\end{equation}

Algorithm~\ref{alg:linsic} specifies the snapped nodes $\hat s_j$. We use the small-array errors to estimate the coefficient $a_{d+1}(N)$, then fit its magnitude in two ways. One fit uses the total coupling strength at the most strongly coupled emitter and thus depends on the array geometry. The other uses only the emitter count. For a given target bias, each fit predicts the maximum radius we can use under the algorithm's node-rounding restriction. The smallest resulting node determines the length of the longest circuit.

\onecolumngrid
\begin{benchmarkfigure}
 \includegraphics[width=\linewidth]{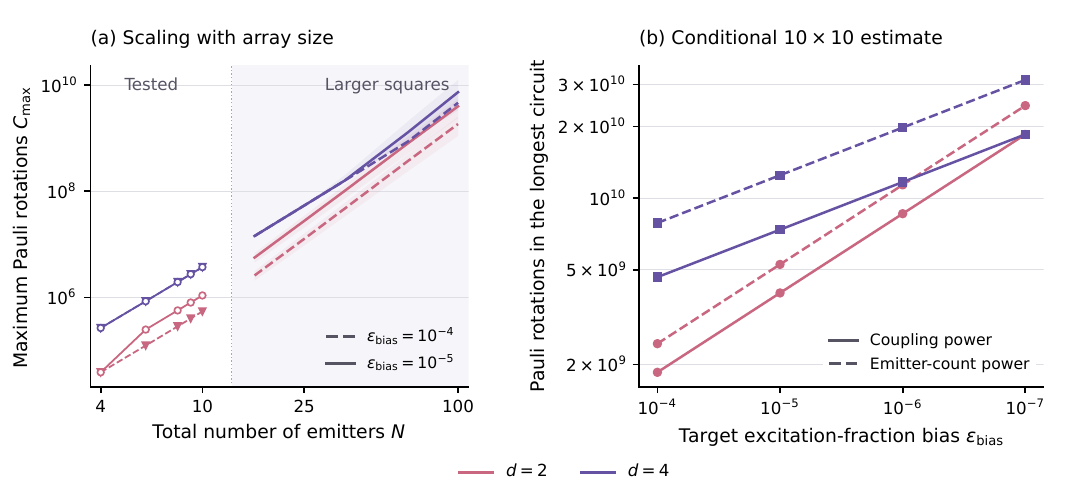}
 \caption{Circuit-resource estimates for \textsf{LINSIC} in collective-emitter arrays at $\gamma_0T=4$. Pink and purple denote degrees two and four. The target $\eps_{\mathrm{bias}}$ is the deterministic error in the excitation fraction. (a) Shortest tested circuits for small arrays and coupling-power projections for larger squares. Dashed and solid curves correspond to targets $10^{-4}$ and $10^{-5}$. The degree-four curves overlap for the tested arrays because the same circuits meet both targets. Colored bands show model sensitivity, not confidence intervals. (b) Projected circuit sizes for a $10\times10$ array. Solid and dashed lines show fits based on coupling strength and emitter count, respectively. The fits use data for arrays with at most ten emitters. Counts refer to Pauli rotations in the longest circuit and exclude sampling and hardware overheads.}
 \label{fig:emitter-resource-projections}
\end{benchmarkfigure}
\twocolumngrid

At a target bias of $10^{-5}$ in the excitation fraction, both fits predict a shorter circuit for degree two than for degree four (Fig.~\ref{fig:emitter-resource-projections}). At $10^{-7}$, the coupling-based fit predicts nearly equal lengths, while the emitter-count fit still favors degree two. For a $10\times10$ array, the projected circuit sizes range from approximately 4 to 31 billion Pauli rotations across the two target biases, interpolation degrees, and fitting models considered. Each projection counts rotations in the longest circuit and assumes that the fitted scaling continues to hold at 100 emitters. Estimating the total execution cost would additionally require a measurement budget. Supplemental Material, Appendix~\ref{app:emitter-resource-details}, gives the fits and the projected counts in Table~\ref{tab:emitter-resource-projections}.

\onecolumngrid
\clearpage
\twocolumngrid
\section{Conclusion and discussion}
\label{sec:discussion}

We have presented \textsf{LINSIC}, which combines classical interpolation with Pauli-rotation collision circuits and a single reusable ancilla. Our analysis gives guarantees for the implemented circuits, with a maximum Pauli-rotation count that is polylogarithmic in inverse error for fixed problem parameters.

In the six-site Ising benchmark, the reduction in circuit size at the tightest accuracy tested more than offsets the additional measurement repetitions required for extrapolation. The collective-emitter study further demonstrates \textsf{LINSIC}'s applicability to spatially extended dissipation and provides conditional estimates of the circuit sizes required for larger arrays.

There is room to further reduce these requirements, particularly for long-term dynamics. For a fixed generator and accuracy, the sufficient circuit-size bound grows at most quadratically with evolution time. Higher-order channel approximations could improve this dependence~\cite{ding2024simulating}. Tighter bounds that exploit commutation relations could help identify when the structure of a physical model permits larger collision steps~\cite{wang2026lindbladiansimulationcommutatorbounds}. Extending the analysis to time-dependent generators would allow us to study driven light-harvesting systems within a Markovian description.

\textsf{LINSIC} may also help estimate thermal observables. For a rapidly mixing Lindbladian with a Gibbs stationary state, exponential convergence gives a sufficient evolution time that grows logarithmically with inverse error~\cite{ding2025gibbs}. Substituting this time into our bound preserves the polylogarithmic maximum circuit size for a fixed thermalizing generator. A practical implementation would require a suitable Pauli decomposition, with mixing and implementation costs assessed at the temperature and system size of interest.

Assessing practical quantum advantage requires comparisons with other quantum simulation algorithms and with classical methods at matched accuracy. Such comparisons should account for the computational cost and convergence of each method in the physical regime of interest.

The Pauli-rotation structure of \textsf{LINSIC} makes it a natural candidate for implementation on the partially fault-tolerant STAR architecture~\cite{star_fujitsu}, which combines error-corrected Clifford operations with analog rotations. The conditional estimates of the maximum Pauli-rotation count in Fig.~\ref{fig:emitter-resource-projections} provide a starting point for a hardware study of a $10\times10$ emitter array. Translating them into physical-qubit and runtime estimates requires sampling, ancilla resets, routing, and error correction, as well as control of rotation errors. The degree, radius, and shot allocation could then be chosen to minimize runtime within the available qubit and accuracy budgets. Combining these hardware estimates with the quantum and classical comparisons would test whether \textsf{LINSIC} can offer practical quantum advantage for simulation of open quantum systems.

\Needspace{12\baselineskip}
\begin{acknowledgments}
We thank Soumik Adhikari for insightful discussions and for proofreading the theorem statements. Generative AI tools were used in preparing this manuscript, primarily to improve the presentation, generate TikZ figures, and assist with writing code for the numerical simulations. The algorithm and its underlying ideas are original contributions of the authors.
\end{acknowledgments}

\onecolumngrid
\clearpage
\twocolumngrid
\bibliographystyle{apsrev4-2}
\renewcommand{\bibsection}{\section*{\refname}}
\AddToHookNext{env/thebibliography/begin}{\linespread{0.98}\selectfont}
\bibliography{\linsicbib}

\clearpage
\onecolumngrid
\addtocontents{toc}{\protect\setcounter{tocdepth}{-1}}
\makeatletter
\let\mainaddcontentsline\addcontentsline
\renewcommand{\addcontentsline}[3]{}
\makeatother

\section*{Supplemental Material}
\begin{center}
\begin{minipage}{0.9\textwidth}
\begin{tabular*}{\textwidth}{@{}l@{\extracolsep{\fill}}r@{}}
\textbf{\hyperref[supp:theory]{Part I: Theory appendix}} & \pageref{supp:theory} \\
\quad\hyperref[app:aux-lemmas]{Auxiliary lemmas} & \pageref{app:aux-lemmas} \\
\quad\hyperref[app:power-series]{Power series of the implemented step channel} & \pageref{app:power-series} \\
\quad\hyperref[app:observable-derivative-bound]{From the step-channel expansion to observable derivative bounds} & \pageref{app:observable-derivative-bound} \\
\quad\hyperref[app:snapping]{Interpolation bounds and reciprocal-grid snapping} & \pageref{app:snapping} \\
\quad\hyperref[app:main-proof]{Explicit parameters and proof of the guarantee} & \pageref{app:main-proof} \\
& \\[0.4em]
\textbf{\hyperref[supp:numerics]{Part II: Numerical appendix}} & \pageref{supp:numerics} \\
\quad\hyperref[app:additional-numerics]{Additional numerical benchmarks} & \pageref{app:additional-numerics} \\
\quad\hyperref[app:tfim-resource-details]{Parameters and resource counts for the Ising benchmark} & \pageref{app:tfim-resource-details} \\
\quad\hyperref[app:emitter-resource-details]{Collective-emitter model and resource estimates} & \pageref{app:emitter-resource-details} \\
\quad\hyperref[app:diode]{Quantum diode} & \pageref{app:diode} \\
\quad\hyperref[app:xxz]{Ten-site XXZ chain} & \pageref{app:xxz} \\
\quad\hyperref[app:light-harvesting]{FMO and LHCII} & \pageref{app:light-harvesting}
\end{tabular*}
\end{minipage}
\end{center}

\phantomsection
\label{supp:theory}
\section*{Part I: Theory appendix}
\appendix
\renewcommand{\theHequation}{appendix.\thesection.\arabic{equation}}
\section{Auxiliary lemmas}
\label{app:aux-lemmas}

We collect several elementary lemmas used in the subsequent analysis.

\begin{lemma}[Cauchy coefficient bound]
    \label{lem:cauchy-coefficient-bound}
    For $R>0$, suppose that $F(z)=\sum_{k\ge0}z^k A_k$ is an analytic family of superoperators on a fixed finite-dimensional operator space, defined on a neighborhood of the closed disk $\abs{z}\le R$. Set $M:=\sup_{\abs{z}=R}\norm{F(z)}_{1\to1}$. Then
    \begin{equation*}
        \norm{A_k}_{1\to1}
        \le
        \frac{M}{R^k},
        \qquad k\ge0.
    \end{equation*}
\end{lemma}

\begin{proof}
    For each $k\ge0$, Cauchy's coefficient formula gives
    \begin{equation*}
        A_k
        =
        \frac{1}{2\pi\ii}
        \int_{\abs{z}=R}
        \frac{F(z)}{z^{k+1}}\,\dd z .
    \end{equation*}
    Parametrizing the contour by $z=Re^{\ii\theta}$ yields
    \begin{equation*}
        A_k
        =
        \frac{1}{2\pi R^k}
        \int_0^{2\pi}
        F(Re^{\ii\theta})e^{-\ii k\theta}\,\dd\theta .
    \end{equation*}
    Taking the induced trace norm and applying the triangle inequality under the integral gives
    \begin{equation*}
    \begin{aligned}
        \norm{A_k}_{1\to1}
        &\le
        \frac{1}{2\pi R^k}
        \int_0^{2\pi}
        \norm{F(Re^{\ii\theta})}_{1\to1}\,\dd\theta
        \\
        &\le
        \frac{M}{R^k}.
    \end{aligned}
    \end{equation*}
\end{proof}

\begin{lemma}[Duhamel identity]
    \label{lem:duhamel-identity}
    For bounded superoperators $\cA$ and $\cB$ on the same finite-dimensional operator space and $T\ge0$,
    \begin{equation*}
        e^{T(\cA+\cB)}
        =
        e^{T\cA}
        +
        \int_0^T
            e^{(T-t)\cA}
            \cB
            e^{t(\cA+\cB)}
        \,\dd t .
    \end{equation*}
\end{lemma}

\begin{proof}
    Define $F(t):=e^{(T-t)\cA}e^{t(\cA+\cB)}$. Its endpoint values are $F(0)=e^{T\cA}$ and $F(T)=e^{T(\cA+\cB)}$. Since $\cA$ commutes with $e^{(T-t)\cA}$, the product rule gives
    \begin{equation*}
    \begin{aligned}
        F'(t)
        &=
        -e^{(T-t)\cA}\cA e^{t(\cA+\cB)}
        +
        e^{(T-t)\cA}(\cA+\cB)e^{t(\cA+\cB)}
        \\
        &=
        e^{(T-t)\cA}\cB e^{t(\cA+\cB)}.
    \end{aligned}
    \end{equation*}
    Integrating $F'(t)$ from $0$ to $T$ and substituting the endpoint values proves the identity.
\end{proof}

\begin{lemma}[CPTP contraction]
    \label{lem:cptp-contraction}
    Every completely positive and trace-preserving channel $\cM$ satisfies
    \begin{equation*}
        \norm{\cM}_{1\to1}\le1.
    \end{equation*}
\end{lemma}

\begin{proof}
    Since $\cM$ is CPTP, its adjoint $\cM^\dagger$ is unital and completely positive. The Kadison-Schwarz inequality then gives, for every operator $A$,
    \begin{equation*}
        (\cM^\dagger(A))^\dagger\cM^\dagger(A)
        \le
        \cM^\dagger(A^\dagger A)
        \le
        \norm{A}^2 I.
    \end{equation*}
    The second inequality follows from $A^\dagger A\le\norm{A}^2 I$ and positivity of $\cM^\dagger$. Hence $\norm{\cM^\dagger(A)}\le\norm{A}$. For an arbitrary operator $X$, trace-norm duality and H\"older's inequality give
    \begin{equation*}
    \begin{aligned}
        \norm{\cM(X)}_1
        &=
        \sup_{\norm{A}\le1}
        \abs{\Tr\!\left[A^\dagger \cM(X)\right]}
        \\
        &=
        \sup_{\norm{A}\le1}
        \abs{\Tr\!\left[(\cM^\dagger(A))^\dagger X\right]}
        \\
        &\le
        \sup_{\norm{A}\le1}
        \norm{\cM^\dagger(A)}\,\norm{X}_1
        \le
        \norm{X}_1 .
    \end{aligned}
    \end{equation*}
    Taking the supremum over $\norm{X}_1\le1$ proves the claim.
\end{proof}

\section{Power series of the implemented step channel}
\label{app:power-series}

\begin{lemma}[Integer-power series of the implemented step channel]
\label{lem:implemented-step-series}
Let $\widetilde\Phi_\tau$ be the implemented step channel in Eq.~\eqref{eq:approx-step-map}, constructed using fixed product formulas of order $p\ge2$.
For $\tau>0$, it admits the expansion
\[
    \widetilde\Phi_\tau
    =\sum_{k=0}^{\infty}\tau^k G_k,
    \qquad
    G_0=\Id,
    \quad
    G_1=\cL.
\]
The coefficients $G_k$ are superoperators independent of $\tau$ and satisfy
\[
    \norm{G_k}_{1\to1}
    \le\frac{\Gamma^k}{k!},
    \qquad k\ge1,
\]
where $\Gamma$ is defined in Eq.~\eqref{eq:Gamma-def}.
The series converges absolutely for every complex $\tau$, defining an extension of $\widetilde\Phi_\tau$ that is analytic throughout the complex plane.
\end{lemma}

\begin{proof}

We first analyze one implemented collision channel and then compose the $m$ collision channels.

Fix $j$ and assume $\tau>0$. The implemented collision channel is
\begin{equation*}
    \widetilde\Phi_{j,\tau}(\rho)
    =
    \Tr_E\!\left[
        \widetilde U_{j,\tau}
        \left(\rho\otimes\ket{0}\!\bra{0}\right)
        \widetilde U_{j,\tau}^{\dagger}
    \right].
\end{equation*}
If $C_{\mathrm{PF},j}=0$, the product formula is the identity and its channel has only the constant coefficient. Consistency of the product formula also makes its contribution to the limiting generator zero. We may therefore omit such collisions and assume $C_{\mathrm{PF},j}>0$ below.

To represent the product formula as a time-ordered evolution, divide $[0,\tau]$ into $C_{\mathrm{PF},j}$ equal intervals. On the interval $[(l-1)\tau/C_{\mathrm{PF},j},l\tau/C_{\mathrm{PF},j})$, set
\[
    \widetilde H_j(t)
    =
    C_{\mathrm{PF},j}a_{j,l}H_{j,u_{j,l}}(\tau).
\]
The first interval implements the factor with $l=1$, so this ordering reproduces Eq.~\eqref{eq:tilde-Uj-explicit}. Then
\[
    \widetilde U_{j,\tau}
    =
    \cT\exp\!\left(
        -\ii\int_0^\tau \widetilde H_j(t)\,\dd t
    \right).
\]

The Dyson expansion of the reduced channel is
\[
    \widetilde\Phi_{j,\tau}(\rho)
    =
    \sum_{q\ge0}
    (-\ii)^q
    \int_{\Delta_q(\tau)}
    \Tr_E
    \left[
        \ad_{\widetilde H_j(t_q)}
        \cdots
        \ad_{\widetilde H_j(t_1)}
        \left(\rho\otimes\ket{0}\!\bra{0}\right)
    \right]
    \dd\vec t.
\]
Here $\ad_A(B)=[A,B]$, $\Delta_q(\tau)=\{0<t_1<\cdots<t_q<\tau\}$, and $\dd\vec t:=\dd t_1\cdots\dd t_q$. The $q=0$ term is the identity channel.

Let $X_E,Y_E,Z_E$ denote the Pauli operators on the ancilla. The ancilla operator space separates into the diagonal sector $\operatorname{span}\{I_E,Z_E\}$ and the off-diagonal sector $\operatorname{span}\{X_E,Y_E\}$. A system insertion has ancilla factor $I_E$ and preserves these sectors, whereas an interaction insertion has ancilla factor $X_E$ or $Y_E$ and interchanges them. Since $\ket{0}\!\bra{0}=(I_E+Z_E)/2$ lies in the diagonal sector, every summand containing an odd number of interaction insertions is off-diagonal on the ancilla and vanishes after the partial trace.

Thus only terms with an even number of interaction insertions survive. If such a term has $k_S$ system insertions and $k_I=2b$ interaction insertions, then the ordered time integral contributes $\tau^{k_S+2b}$, while the interaction coefficients contribute $\tau^{-b}$. Their combined dependence on $\tau$ is
\[
    \tau^{k_S+2b}\tau^{-b}
    =
    \tau^{k_S+b}.
\]
Setting $k=k_S+b$, the numbers of system, interaction, and total Dyson insertions satisfy
\[
    k_S=k-b,
    \qquad
    k_I=2b,
    \qquad
    q:=k_S+k_I=k+b,
\]
where $b=0,\ldots,k$ because $k_S\ge0$. After rescaling each integration variable as $t_a=\tau u_a$, the factor intervals and the remaining integrands are independent of $\tau$. Grouping the surviving terms by their powers of $\tau$ therefore gives coefficients independent of $\tau$:
\[
    \widetilde\Phi_{j,\tau}
    =
    \sum_{k=0}^{\infty}\tau^kF_{j,k},
    \qquad
    F_{j,0}=\Id.
\]

We next bound the coefficients. Since $F_{j,0}=\Id$, it suffices to consider $k\ge1$. The definition of $\chi_{\mathrm{PF}}$ gives
\[
    \sum_{\substack{1\le l\le C_{\mathrm{PF},j}\\
                     u_{j,l}\text{ is a system term}}}
    \abs{a_{j,l}}\norm{H_{j,u_{j,l}}(\tau)}
    \le
    \frac{\chi_{\mathrm{PF}}\lambda_S}{m}.
\]
For the interaction terms, multiplication by $\sqrt{\tau}$ removes their common $\tau^{-1/2}$ dependence and gives
\[
    \sum_{\substack{1\le l\le C_{\mathrm{PF},j}\\
                     u_{j,l}\text{ is an interaction term}}}
    \abs{a_{j,l}}\sqrt{\tau}\,\norm{H_{j,u_{j,l}}(\tau)}
    \le
    \chi_{\mathrm{PF}}\lambda_{I,j}.
\]
For an arbitrary system operator $X$, the embedding $X\mapsto X\otimes\ket{0}\!\bra{0}$ preserves the trace norm, while the partial trace is contractive by Lemma~\ref{lem:cptp-contraction}. Hölder's inequality for Schatten norms gives $\norm{\ad_A}_{1\to1}\le2\norm{A}$. Integrating the commutator norm bounds over the corresponding subintervals gives an upper bound of $2\chi_{\mathrm{PF}}\lambda_S\tau/m$ for the system terms and $2\chi_{\mathrm{PF}}\lambda_{I,j}\sqrt{\tau}$ for the interaction terms.

Fix $b\in\{0,\ldots,k\}$. Terms contributing to $F_{j,k}$ with $2b$ interaction insertions contain $k-b$ system insertions and $k+b$ insertions in total. After bounding each nested commutator by the product of its scalar norm weights, the sum over the $\binom{k+b}{2b}$ possible positions is symmetric in the $k+b$ time variables. The ordered simplex therefore supplies a factor $1/(k+b)!$, and their total contribution to the channel is bounded by
\[
    \begin{aligned}
    &\frac{1}{(k+b)!}
    \binom{k+b}{2b}
    \left(
        \frac{2\chi_{\mathrm{PF}}\lambda_S}{m}\tau
    \right)^{k-b}
    \left(
        2\chi_{\mathrm{PF}}\lambda_{I,j}\sqrt{\tau}
    \right)^{2b}
    \\
    &\qquad=
    \tau^k
    \frac{
        \left(2\chi_{\mathrm{PF}}\lambda_S/m\right)^{k-b}
        \left(2\chi_{\mathrm{PF}}\lambda_{I,j}\right)^{2b}
    }{(k-b)!\,(2b)!}.
    \end{aligned}
\]
Dividing out the common factor $\tau^k$ and summing over $b=0,\ldots,k$ gives
\[
    \norm{F_{j,k}}_{1\to1}
    \le
    \sum_{b=0}^{k}
    \frac{
        \left(2\chi_{\mathrm{PF}}\lambda_S/m\right)^{k-b}
        \left(2\chi_{\mathrm{PF}}\lambda_{I,j}\right)^{2b}
    }{(k-b)!\,(2b)!}.
\]
Using $(2b)!\ge2^b b!$, we bound this expression by a binomial sum. Define the resulting local coefficient scale by
\[
    \Gamma_j
    :=
    \frac{2\chi_{\mathrm{PF}}\lambda_S}{m}
    +
    2\chi_{\mathrm{PF}}^2\lambda_{I,j}^{2}.
\]
The binomial theorem then gives
\[
    \begin{aligned}
        \norm{F_{j,k}}_{1\to1}
        &\le
        \frac{1}{k!}
        \sum_{b=0}^{k}
        \binom{k}{b}
        \left(
            \frac{2\chi_{\mathrm{PF}}\lambda_S}{m}
        \right)^{k-b}
        \left(
            2\chi_{\mathrm{PF}}^2\lambda_{I,j}^{2}
        \right)^b
        \\
        &=
        \frac{\Gamma_j^k}{k!}.
    \end{aligned}
\]
For each real $\tau>0$, the ungrouped Dyson series is absolutely convergent. The same norm estimates bound the sum of the norms within each coefficient by $\Gamma_j^k/k!$. Thus regrouping preserves the channel, and
\[
    \sum_{k\ge0}\abs{\tau}^k\norm{F_{j,k}}_{1\to1}
    \le e^{\Gamma_j\abs{\tau}}.
\]
The series therefore converges absolutely and locally uniformly for every complex $\tau$.

Having established convergence, we identify $F_{j,1}$. Set
\[
    \xi=\sqrt{\tau},
    \qquad
    A_j=(H_S/m)\otimes I_E,
    \qquad
    B_j=L_j\otimes\sigma^+ + L_j^\dagger\otimes\sigma^-.
\]
Then $\tau H_j(\tau)=\xi B_j+\xi^2A_j$. The order conditions for $p\ge2$ match all terms containing at most two factor exponents. Since every exponent is $\bigO(\xi)$, the implemented product formula agrees with $\exp[-\ii(\xi B_j+\xi^2A_j)]$ through order $\xi^2$.
\[
    \widetilde U_{j,\tau}
    =
    I
    -\ii\xi B_j
    +
    \xi^2
    \left(
        -\ii A_j-\frac12B_j^2
    \right)
    +
    \bigO(\xi^3).
\]
Set $\rho_{SE}:=\rho\otimes\ket{0}\!\bra{0}$. The term linear in $\xi$ contains one interaction insertion and vanishes upon tracing out the ancilla. At order $\xi^2=\tau$, the $A_j$ contribution gives the coherent term
\[
    -\ii\Tr_E[A_j,\rho_{SE}]
    =
    -\frac{\ii}{m}[H_S,\rho].
\]
The contribution from two $B_j$ insertions is
\[
    -\frac12[B_j,[B_j,\rho_{SE}]]
    =
    B_j\rho_{SE}B_j-\frac12B_j^2\rho_{SE}-\frac12\rho_{SE}B_j^2.
\]
Using $\sigma^+=\ket{1}\!\bra{0}$ and $\sigma^-=\ket{0}\!\bra{1}$, we have
\[
    \begin{aligned}
        \Tr_E(B_j\rho_{SE}B_j)
        &=
        L_j\rho L_j^\dagger,
        \\
        \Tr_E(B_j^2\rho_{SE})
        &=
        L_j^\dagger L_j\rho,
        \\
        \Tr_E(\rho_{SE}B_j^2)
        &=
        \rho L_j^\dagger L_j.
    \end{aligned}
\]
Therefore
\[
    F_{j,1}(\rho)
    =
    -\frac{\ii}{m}[H_S,\rho]
    +
    L_j\rho L_j^\dagger
    -
    \frac12
    \{L_j^\dagger L_j,\rho\}.
\]

Absolute convergence allows us to compose the series using the Cauchy product. For two such series $A(\tau)$ and $B(\tau)$, the coefficient of $\tau^k$ in $A(\tau)\circ B(\tau)$ is
\[
    \sum_{q=0}^{k} A_q\circ B_{k-q}.
\]
If the norms of $A_k$ and $B_k$ are bounded by $a^k/k!$ and $b^k/k!$, respectively, then submultiplicativity of the induced norm bounds the coefficient of $\tau^k$ in their composition by
\[
    \sum_{q=0}^{k}
    \frac{a^q}{q!}
    \frac{b^{k-q}}{(k-q)!}
    =
    \frac{(a+b)^k}{k!}.
\]
Combining the definition of $\Gamma_j$ with~\eqref{eq:Gamma-def} gives $\sum_{j=1}^{m}\Gamma_j=\Gamma$. Applying the preceding estimate repeatedly to $\widetilde\Phi_\tau =\widetilde\Phi_{m,\tau}\circ\cdots\circ\widetilde\Phi_{1,\tau}$ gives
\[
    \widetilde\Phi_\tau
    =
    \sum_{k=0}^{\infty}\tau^kG_k,
    \qquad
    \norm{G_k}_{1\to1}
    \le
    \frac{\Gamma^k}{k!}\quad(k\ge1).
\]
Since $F_{j,0}=\Id$ for every collision, $G_0=\Id$ and the linear terms add. In particular,
\[
    G_1(\rho)
    =
    \sum_{j=1}^{m}F_{j,1}(\rho)
    =
    -\ii[H_S,\rho]
    +
    \sum_{j=1}^{m}
    \left(
        L_j\rho L_j^\dagger
        -
        \frac12
        \{L_j^\dagger L_j,\rho\}
    \right)
    =
    \cL(\rho).
\]
The bound $\sum_{k\ge0}\abs{\tau}^k\norm{G_k}_{1\to1} \le e^{\Gamma\abs{\tau}}$ shows that the series has infinite radius of convergence and therefore defines an entire superoperator-valued function. This function agrees with the physical step channel for real $\tau>0$ and equals $\Id$ at $\tau=0$. For nonreal $\tau$, the notation $\widetilde\Phi_\tau$ refers only to this power-series continuation, which need not be CPTP.
\end{proof}

\section{From the step-channel expansion to observable derivative bounds}
\label{app:observable-derivative-bound}

The step-channel series in~\cref{lem:implemented-step-series} allows us to define an analytic effective generator near $\tau=0$. We then use Duhamel's identity to bound the derivatives of the resulting expectation-value function.

\begin{proposition}[Smooth extension and derivative bounds]
\label{prop:observable-derivative-bound}
Let $\widetilde\Phi_\tau$ be the implemented step channel in Eq.~\eqref{eq:approx-step-map}, constructed using fixed product formulas of order $p\ge2$.
Fix $T>0$, an initial state $\rho_0$ and a bounded Hermitian observable $O$.
Assume $\Gamma>0$ and define
\begin{equation}
    r_\Gamma
    :=\frac{(\log2)^2}
    {4\Gamma T(\log2+2\Gamma T)}.
    \label{eq:observable-radius}
\end{equation}
The circuit expectation values at $s=1/\nu$ in $[0,r_\Gamma]$ admit a real-valued smooth extension $g$ to this interval, with $g(0)=\Tr[O\,e^{T\cL}(\rho_0)]$.
For every integer $k\ge0$,
\begin{equation}
    \sup_{0\le s\le r_\Gamma}
    \abs{g^{(k)}(s)}
    \le 2\norm{O}\,k!\,r_\Gamma^{-k}.
    \label{eq:observable-derivative-bound}
\end{equation}
\end{proposition}

\begin{proof}
By~\cref{lem:implemented-step-series}, the step channel satisfies
\[
    \widetilde\Phi_\tau
    =
    \sum_{k=0}^{\infty}\tau^kG_k.
\]
Here $G_0=\Id$, $G_1=\cL$, and $\norm{G_k}_{1\to1}\le\Gamma^k/k!$ for all $k\ge1$. Hence
\begin{equation}
    \norm{\widetilde\Phi_\tau-\Id}_{1\to1}
    \le
    \sum_{k\ge1}\frac{(\Gamma\abs{\tau})^k}{k!}
    =
    e^{\Gamma\abs{\tau}}-1 .
\end{equation}

Choose $R=(\log2)/(2\Gamma)$. The bound is at most $\sqrt2-1<1$ for $\abs{\tau}\le R$, so the Mercator series
\[
    \log\widetilde\Phi_\tau
    =
    \sum_{q\ge1}
    \frac{(-1)^{q+1}}{q}
    \bigl(\widetilde\Phi_\tau-\Id\bigr)^{q}
\]
converges on $\abs{\tau}\le R$. Since $e^{\Gamma R}-1<1$, the series also converges uniformly on a slightly larger disk. Thus $\log\widetilde\Phi_\tau$ is analytic on a neighborhood of $\abs{\tau}\le R$. On the circle $\abs{\tau}=R$,
\[
    \norm{\log\widetilde\Phi_\tau}_{1\to1}
    \le
    \sum_{q\ge1}\frac{(\sqrt2-1)^q}{q}
    =
    -\log(2-\sqrt2)
    <1.
\]
The linear coefficient of $\log\widetilde\Phi_\tau$ is $\cL$ because $\widetilde\Phi_\tau=\Id+\tau\cL+\bigO(\tau^2)$. Applying~\cref{lem:cauchy-coefficient-bound} gives
\begin{equation}
    \log\widetilde\Phi_\tau
    =
    \tau\cL
    +
    \sum_{k\ge1}\tau^{k+1}\cE_k,
    \qquad
    \norm{\cE_k}_{1\to1}\le R^{-(k+1)}.
\end{equation}

For $0<\abs{\tau}\le R$, define
\[
    \cL_{\mathrm{eff}}(\tau)
    :=
    \tau^{-1}\log\widetilde\Phi_\tau.
\]
The preceding expansion shows that $\cL_{\mathrm{eff}}$ extends analytically to $\tau=0$, with $\cL_{\mathrm{eff}}(0)=\cL$, and
\begin{equation}
    \cL_{\mathrm{eff}}(\tau)
    =
    \cL
    +
    \sum_{k\ge1}\tau^k\cE_k.
\end{equation}

The radius $r_\Gamma$ in Eq.~\eqref{eq:observable-radius} ensures that $Ts<R$ throughout the stated interval. Indeed,
\[
    Ts
    \le
    Tr_\Gamma
    =
    \frac{T}{2(T/R)(1+T/R)}
    =
    \frac{R}{2(1+T/R)}
    <
    R.
\]
Hence $\cL_{\mathrm{eff}}(Ts)$ is defined throughout the interpolation interval. For $s\in[0,r_\Gamma]$, define
\begin{equation}
    g(s)
    :=
    \Tr\!\left[
        O
        \exp\!\left(T\cL_{\mathrm{eff}}(Ts)\right)(\rho_0)
    \right].
    \label{eq:observable-g-extension}
\end{equation}
For $s>0$ in this interval, $\widetilde\Phi_{Ts}$ is a channel, so $\widetilde\Phi_{Ts}-\Id$ preserves Hermiticity. Each term of the Mercator series for $\log\widetilde\Phi_{Ts}$ is a real multiple of a power of this difference. The logarithm therefore preserves Hermiticity, as do $\cL_{\mathrm{eff}}(Ts)$ and its exponential. At $s=0$, the same property follows from $\cL_{\mathrm{eff}}(0)=\cL$. Since $\rho_0$ and $O$ are Hermitian, Eq.~\eqref{eq:observable-g-extension} defines a real-valued smooth function on $[0,r_\Gamma]$. Setting $s=0$ and using $\cL_{\mathrm{eff}}(0)=\cL$ gives $g(0)=\Tr[O\,e^{T\cL}(\rho_0)]$. For every feasible step size $s=1/\nu\le r_\Gamma$, we have
\begin{equation}
    \exp\!\left(
        T\cL_{\mathrm{eff}}(T/\nu)
    \right)
    =
    \exp\!\left(
        \nu\log\widetilde\Phi_{T/\nu}
    \right)
    =
    \widetilde\Phi_{T/\nu}^{\circ\nu},
\end{equation}
so the extension agrees with the finite-step expectation value in~\eqref{eq:finite-step-observable}.

It remains to bound the derivatives. Write
\[
    \cL_{\mathrm{eff}}(Ts)-\cL
    =
    \sum_{k\ge1}(Ts)^k\cE_k .
\]
Applying~\cref{lem:duhamel-identity} with $\cA=\cL$ and $\cB=\cL_{\mathrm{eff}}(Ts)-\cL$ gives
\[
    e^{T\cL_{\mathrm{eff}}(Ts)}
    =
    e^{T\cL}
    +
    \int_0^T
        e^{(T-t)\cL}
        \bigl(\cL_{\mathrm{eff}}(Ts)-\cL\bigr)
        e^{t\cL_{\mathrm{eff}}(Ts)}
    \,\dd t .
\]
For any integer $K\ge2$, iterating this identity gives the terms with fewer than $K$ perturbation insertions and a remainder,
\begin{multline}
    e^{T\cL_{\mathrm{eff}}(Ts)}
    =
    e^{T\cL}
    +
    \sum_{q=1}^{K-1}
    \int_{\Delta_q(T)}
        e^{(T-t_q)\cL}
        \bigl(\cL_{\mathrm{eff}}(Ts)-\cL\bigr)
        e^{(t_q-t_{q-1})\cL}
        \cdots
        \bigl(\cL_{\mathrm{eff}}(Ts)-\cL\bigr)
        e^{t_1\cL}
    \,\dd\vec t
    \\
    +
    \cF_K(T,s),
    \label{eq:app-observable-finite-duhamel}
\end{multline}
where $\Delta_q(T):=\{0<t_1<\cdots<t_q<T\}$. For $q=1$, the integrand in Eq.~\eqref{eq:app-observable-finite-duhamel} contains a single perturbation insertion and reads
\[
    e^{(T-t_1)\cL}\cB\,e^{t_1\cL}.
\]
The remainder is
\[
    \cF_K(T,s)
    :=
    \int_{\Delta_K(T)}
        e^{(T-t_K)\cL}
        \bigl(\cL_{\mathrm{eff}}(Ts)-\cL\bigr)
        e^{(t_K-t_{K-1})\cL}
        \cdots
        \bigl(\cL_{\mathrm{eff}}(Ts)-\cL\bigr)
        e^{t_1\cL_{\mathrm{eff}}(Ts)}
    \,\dd\vec t .
\]
Since $e^{u\cL}$ is CPTP for $u\ge0$, \cref{lem:cptp-contraction} gives $\norm{e^{u\cL}}_{1\to1}\le1$. Combining this estimate with the simplex volume $\operatorname{vol}(\Delta_K(T))=T^K/K!$ gives
\[
    \norm{\cF_K(T,s)}_{1\to1}
    \le
    \frac{
        \left(
            T\norm{\cL_{\mathrm{eff}}(Ts)-\cL}_{1\to1}
        \right)^K
    }{K!}
    \sup_{0\le u\le T}
    \norm{e^{u\cL_{\mathrm{eff}}(Ts)}}_{1\to1}.
\]
Since $Ts\le Tr_\Gamma<R$ on $[0,r_\Gamma]$, both $\norm{\cL_{\mathrm{eff}}(Ts)-\cL}_{1\to1}$ and $\sup_{0\le u\le T}\norm{e^{u\cL_{\mathrm{eff}}(Ts)}}_{1\to1}$ are bounded uniformly in $s$. The factor $1/K!$ then forces the remainder to zero uniformly on $[0,r_\Gamma]$ as $K\to\infty$.

The perturbation series converges absolutely for $\abs{Ts}<R$. After substituting it into the Duhamel expansion, the sum of the norms of all terms is at most
\[
    \sum_{q\ge0}\frac{1}{q!}
    \left(T\sum_{k\ge1}\abs{Ts}^k\norm{\cE_k}_{1\to1}\right)^q
    <\infty.
\]
This bound is uniform on compact subsets of $\abs{Ts}<R$, so we may integrate and regroup the series term by term. Collecting powers of $s$ gives
\begin{equation}
    e^{T\cL_{\mathrm{eff}}(Ts)}
    =
    e^{T\cL}
    +
    \sum_{j\ge1}s^j\cC_j(T).
    \label{eq:app-observable-full-time-series}
\end{equation}
For $j\ge1$, the coefficients are
\begin{equation}
\label{eq:app-observable-series-coefficient}
\begin{aligned}
    \cC_j(T)
    &=
    T^j
    \sum_{q=1}^{j}
    \sum_{\substack{k_1,\ldots,k_q\ge1\\
                    k_1+\cdots+k_q=j}}
    \int_{\Delta_q(T)}
        e^{(T-t_q)\cL}
        \cE_{k_q}
        e^{(t_q-t_{q-1})\cL}
        \cdots
        \cE_{k_1}
        e^{t_1\cL}
    \,\dd\vec t .
\end{aligned}
\end{equation}
For $q=1$, the integrand in Eq.~\eqref{eq:app-observable-series-coefficient} similarly reduces to $e^{(T-t_1)\cL}\cE_j\,e^{t_1\cL}$. The coefficient of $s^j$ receives contributions exactly from choices with $k_1+\cdots+k_q=j$, so $q\le j$.

Fix $q$ and a positive composition $k_1+\cdots+k_q=j$. Contractivity of the Lindblad evolution, the simplex volume $T^q/q!$ and the bound $\prod_a\norm{\cE_{k_a}}_{1\to1}\le R^{-(j+q)}$ imply that the induced trace norm of the corresponding summand in Eq.~\eqref{eq:app-observable-series-coefficient}, including the prefactor $T^j$, is at most
\[
    T^j\frac{T^q}{q!}R^{-(j+q)}
    =
    \frac{1}{q!}
    \left(\frac{T}{R}\right)^{j+q}.
\]
There are $\binom{j-1}{q-1}$ positive compositions of $j$ into $q$ parts. With $x=T/R$, using $1/q!\le1$ and $x/(1+x)\le1$ gives
\begin{equation}
\begin{aligned}
    \norm{\cC_j(T)}_{1\to1}
    &\le
    \sum_{q=1}^{j}
    \binom{j-1}{q-1}
    \frac{1}{q!}
    x^{j+q}
    \\
    &\le
    x^j
    \sum_{q=1}^{j}
    \binom{j-1}{q-1}
    x^q
    =
    x^{j+1}(1+x)^{j-1}
    \\
    &\le
    \left[
        x(1+x)
    \right]^j .
\end{aligned}
\end{equation}

Apply Eq.~\eqref{eq:app-observable-full-time-series} to $\rho_0$ and take the trace against $O$. Define
\[
    c_0:=g(0),
    \qquad
    c_j:=\Tr[O\,\cC_j(T)(\rho_0)]
    \quad(j\ge1).
\]
Then
\begin{equation}
    g(s)
    =
    \sum_{j\ge0}c_js^j,
    \qquad
    \abs{c_j}
    \le
    \norm{O}\,[x(1+x)]^j
    \quad(j\ge0).
\end{equation}
For $j=0$, this uses $\abs{g(0)}\le\norm{O}$. Since $x(1+x)r_\Gamma=1/2$, the interval $[0,r_\Gamma]$ lies strictly inside the disk of convergence. The series and each of its termwise derivatives therefore converge absolutely and uniformly on this interval. For any derivative order $k\ge0$, differentiating term by term and using $\sum_{h\ge0}\binom{k+h}{k}y^h=(1-y)^{-k-1}$ gives
\begin{equation}
\begin{aligned}
    \abs{g^{(k)}(s)}
    &\le
    \norm{O}\,k!\,[x(1+x)]^k
    \sum_{h\ge0}
    \binom{k+h}{k}
    [x(1+x)s]^h
    \\
    &=
    \norm{O}\,k!
    [x(1+x)]^k
    [1-x(1+x)s]^{-k-1}
    \\
    &\le
    2\norm{O}\,k!\,[2x(1+x)]^k
    =
    2\norm{O}\,k!\,r_\Gamma^{-k}.
\end{aligned}
\end{equation}
This proves~\eqref{eq:observable-derivative-bound}.
\end{proof}

\section{Interpolation bounds and reciprocal-grid snapping}
\label{app:snapping}

The interpolation bias depends on the node product, while the sampling error depends on the endpoint weights. We first give general bounds for these two errors. We then show that snapping Chebyshev--Gauss nodes to $s=1/\nu$ preserves the required bounds and controls the largest circuit step count.

\begin{lemma}[Endpoint interpolation remainder]
    \label{lem:derivative-interp-remainder}
    For $r>0$ and an integer $d\ge0$, consider a real-valued function $f\in C^{d+1}([0,r])$. Let $P_df$ be the polynomial of degree at most $d$ that interpolates $f$ at distinct nodes $s_0,\ldots,s_d\in(0,r]$. Then
    \begin{equation}
        \abs{f(0)-(P_df)(0)}
        \le
        \frac{
            \sup_{0\le t\le r}\abs{f^{(d+1)}(t)}
        }{(d+1)!}
        \prod_{j=0}^{d}s_j.
        \label{eq:endpoint-derivative-remainder}
    \end{equation}
\end{lemma}

\begin{proof}
Define
\[
    \omega(t):=\prod_{j=0}^{d}(t-s_j),
    \qquad
    c:=\frac{f(0)-(P_df)(0)}{\omega(0)}.
\]
The function $h(t):=f(t)-(P_df)(t)-c\omega(t)$ vanishes at the $d+2$ distinct points $0,s_0,\ldots,s_d$. Repeated application of Rolle's theorem gives a point $\xi\in(0,r)$ such that
\[
    0=h^{(d+1)}(\xi)
    =f^{(d+1)}(\xi)-c(d+1)!.
\]
Substituting $c$ and using $\abs{\omega(0)}=\prod_{j=0}^{d}s_j$ gives the stated bound.
\end{proof}

\begin{lemma}[Endpoint error from perturbed values]
    \label{lem:endpoint-data-perturbation}
    For an integer $d\ge0$, let $s_0,\ldots,s_d$ be distinct real nodes with Lagrange basis polynomials $\ell_j$. Let $P_df$ and $\widehat P_d$ be the polynomials of degree at most $d$ interpolating the values $f(s_j)$ and $\widehat f(s_j)$, respectively, at these nodes. If $\eta\ge0$ and $\max_{0\le j\le d}\abs{\widehat f(s_j)-f(s_j)}\le\eta$, then
    \[
        \abs{\widehat P_d(0)-(P_df)(0)}
        \le
        \eta\sum_{j=0}^{d}\abs{\ell_j(0)}.
    \]
\end{lemma}

\begin{proof}
Subtracting the interpolation formulas gives
\[
    \widehat P_d(0)-(P_df)(0)
    =
    \sum_{j=0}^{d}
    \bigl(\widehat f(s_j)-f(s_j)\bigr)\ell_j(0).
\]
The triangle inequality and the error tolerance $\eta$ give the claim.
\end{proof}

The preceding error bound depends on the endpoint interpolation weights. The next lemma controls how these weights change when positive nodes are rounded to the feasible grid $s=1/\nu$.

\begin{lemma}[Endpoint weights under reciprocal snapping]
    \label{lem:reciprocal-snapping-cardinal-values}
    For $r>0$ and an integer $d\ge1$, let $s_0,\ldots,s_d\in(0,r]$ be distinct nodes. Set $x_j:=1/s_j$, $\nu_j:=\lceil x_j\rceil$, and $\widehat s_j:=1/\nu_j$. Assume that
    \[
        \sum_{i\ne j}\frac1{\abs{x_i-x_j}}
        \le \frac12,
        \qquad j=0,\ldots,d.
    \]
    Then the snapped nodes are distinct and satisfy $0<\widehat s_j\le s_j\le r$. Let $\ell_j$ and $\widehat\ell_j$ be the Lagrange basis polynomials for the original and snapped nodes, respectively. For every $j$,
    \begin{equation}
        \abs{\widehat\ell_j(0)}
        \le
        \exp\!\left(
            dr+2\sum_{i\ne j}\frac1{\abs{x_i-x_j}}
        \right)
        \abs{\ell_j(0)}.
        \label{eq:app-snapped-cardinal-comparison}
    \end{equation}
\end{lemma}

\begin{proof}
The rounding rule gives $0<\widehat s_j\le s_j\le r$ and $0\le\nu_j-x_j<1$. The hypothesis implies $\abs{x_i-x_j}\ge2$ for $i\ne j$, so
\[
    \abs{\nu_i-\nu_j}
    >
    \abs{x_i-x_j}-1
    \ge 1.
\]
Thus the snapped nodes are distinct.

Substituting $s_j=1/x_j$ and $\widehat s_j=1/\nu_j$ into the endpoint weights gives
\[
    \begin{aligned}
        \abs{\ell_j(0)}
        &=
        \frac{x_j^d}
        {\prod_{i\ne j}\abs{x_i-x_j}},
        \\
        \abs{\widehat\ell_j(0)}
        &=
        \frac{\nu_j^d}
        {\prod_{i\ne j}\abs{\nu_i-\nu_j}}.
    \end{aligned}
\]
Using $\nu_j/x_j\le1+s_j\le e^r$, the gap estimate above, and $(1-u)^{-1}\le e^{2u}$ for $0\le u\le1/2$, we obtain
\begin{align*}
        \frac{\abs{\widehat\ell_j(0)}}{\abs{\ell_j(0)}}
        &=
        \left(\frac{\nu_j}{x_j}\right)^d
        \prod_{i\ne j}
        \frac{\abs{x_i-x_j}}{\abs{\nu_i-\nu_j}}
        \\
        &\le
        e^{dr}
        \prod_{i\ne j}
        \left(
            1-\frac1{\abs{x_i-x_j}}
        \right)^{-1}
        \\
        &\le
        \exp\!\left(
            dr+2\sum_{i\ne j}\frac1{\abs{x_i-x_j}}
        \right).\qedhere
\end{align*}
\end{proof}

\begin{lemma}[Chebyshev--Gauss reciprocal gaps]
    \label{lem:cheb-reciprocal-gaps}
    Fix $r>0$ and an integer $d\ge1$. For the Chebyshev--Gauss nodes
    \[
        s_j
        :=
        \frac r2
        \left(
            1+\cos\frac{(2j+1)\pi}{2(d+1)}
        \right),
        \qquad j=0,\ldots,d,
    \]
    set $x_j:=1/s_j$. Then, for every $j$,
    \begin{equation}
        \sum_{i\ne j}\frac1{\abs{x_i-x_j}}
        \le
        \frac{8r(d+1)^2}{\pi^2}.
        \label{eq:app-cheb-reciprocal-gap-bound}
    \end{equation}
\end{lemma}

\begin{proof}
Set $\alpha_j:=(2j+1)\pi/[4(d+1)]$. Then $0<\alpha_j<\pi/2$ and $x_j=r^{-1}(1+\tan^2\alpha_j)$. Since $\tan u\ge u$ and $(\tan u)'\ge1$ on $[0,\pi/2)$, for $i\ne j$ we have
\[
    \begin{aligned}
        \abs{x_i-x_j}
        &=
        \frac{
            \abs{\tan\alpha_i-\tan\alpha_j}
            (\tan\alpha_i+\tan\alpha_j)
        }{r}
        \\
        &\ge
        \frac{
            \abs{\alpha_i-\alpha_j}
            (\alpha_i+\alpha_j)
        }{r}
        \\
        &=
        \frac{\pi^2}{4r(d+1)^2}
        \abs{i-j}(i+j+1).
    \end{aligned}
\]
For fixed $j$, we have $i+j+1\ge\abs{i-j}+1$, and at most two indices $i$ satisfy $\abs{i-j}=k$ for each integer $k\ge1$. Therefore
\[
    \begin{aligned}
        \sum_{i\ne j}\frac1{\abs{x_i-x_j}}
        &\le
        \frac{4r(d+1)^2}{\pi^2}
        \sum_{i\ne j}
        \frac1{\abs{i-j}(\abs{i-j}+1)}
        \\
        &\le
        \frac{8r(d+1)^2}{\pi^2}
        \sum_{k=1}^{\infty}\frac1{k(k+1)}
        \\
        &=
        \frac{8r(d+1)^2}{\pi^2}.
    \end{aligned}
\]
The final equality follows by telescoping, using $1/[k(k+1)]=1/k-1/(k+1)$.
\end{proof}

\begin{lemma}[Chebyshev--Gauss endpoint weights]
    \label{lem:cheb-endpoint-cardinal-weights}
    For $r>0$ and an integer $d\ge1$, let $s_0,\ldots,s_d$ be the Chebyshev--Gauss nodes on $[0,r]$, with Lagrange basis polynomials $\ell_j$. Then
    \begin{equation}
        \Lambda_0
        :=
        \sum_{j=0}^{d}\abs{\ell_j(0)}
        \le
        3\log(d+2).
        \label{eq:app-cheb-endpoint-lebesgue}
    \end{equation}
\end{lemma}

\begin{proof}
Set $\alpha_j:=(2j+1)\pi/[4(d+1)]$. Under the change of variable $y=2s/r-1$, the nodes become $y_j=\cos(2\alpha_j)$, the roots of the Chebyshev polynomial $T_{d+1}$. The polynomial $T_{d+1}(y)/(y-y_j)$ vanishes at every other node and has value $T_{d+1}'(y_j)$ at $y_j$. Normalizing and evaluating at $y=-1$ therefore gives
\[
    \ell_j(0)
    =
    \frac{T_{d+1}(-1)}
    {(-1-y_j)T_{d+1}'(y_j)}.
\]
The identity $T_{d+1}(\cos\theta)=\cos((d+1)\theta)$ gives $\abs{T_{d+1}(-1)}=1$ and $\abs{T_{d+1}'(y_j)}=(d+1)/\sin(2\alpha_j)$. Hence
\[
    \abs{\ell_j(0)}
    =
    \frac{\sin(2\alpha_j)}
    {(d+1)(1+\cos(2\alpha_j))}
    =
    \frac{\tan\alpha_j}{d+1}.
\]

Since $\alpha_{d-j}=\pi/2-\alpha_j$ and $\cot u\le1/u$ for $0<u<\pi/2$,
\[
    \begin{aligned}
        \Lambda_0
        &=
        \frac1{d+1}\sum_{j=0}^{d}\cot\alpha_j
        \\
        &\le
        \frac4\pi\sum_{j=0}^{d}\frac1{2j+1}
        \le
        \frac4\pi\sum_{k=1}^{d+1}\frac1k
        \\
        &\le
        \frac4\pi\bigl(1+\log(d+1)\bigr)
        \le
        3\log(d+2).
    \end{aligned}
\]
The penultimate step uses the standard harmonic-sum bound. The final step follows from $1+\log(d+1)\le2\log(d+2)$ and $8/\pi<3$.
\end{proof}

\begin{lemma}[Chebyshev--Gauss node geometry]
    \label{lem:cheb-node-geometry}
    For $r>0$ and an integer $d\ge1$, let $s_0,\ldots,s_d$ be the Chebyshev--Gauss nodes on $[0,r]$. Their product is
    \[
        \prod_{j=0}^{d}s_j
        =
        2\left(\frac r4\right)^{d+1}.
    \]
    Their smallest node, $s_{\min}:=\min_j s_j$, satisfies
    \[
        s_{\min}
        =
        r\sin^2\!\left(\frac{\pi}{4(d+1)}\right)
        \ge
        \frac{r}{4(d+1)^2}.
    \]
\end{lemma}

\begin{proof}
The Chebyshev polynomial $T_{d+1}$ has leading coefficient $2^d$, and the shifted polynomial $T_{d+1}(2s/r-1)$ has roots $s_0,\ldots,s_d$. Hence
\[
    T_{d+1}\!\left(\frac{2s}{r}-1\right)
    =
    2^d\left(\frac2r\right)^{d+1}
    \prod_{j=0}^{d}(s-s_j).
\]
Evaluating at $s=0$ and using $\abs{T_{d+1}(-1)}=1$ gives the product identity.

From the node formula,
\[
    \begin{aligned}
        s_{\min}
        &=
        \frac r2
        \left(
            1-\cos\frac{\pi}{2(d+1)}
        \right)
        \\
        &=
        r\sin^2\!\left(\frac{\pi}{4(d+1)}\right)
        \ge
        \frac{r}{4(d+1)^2},
    \end{aligned}
\]
where the inequality follows from $\sin u\ge2u/\pi$ for $0\le u\le\pi/2$.
\end{proof}

\begin{corollary}[Feasible snapped Chebyshev grid]
    \label{cor:snapped-cheb-grid}
    Fix an integer $d\ge1$ and choose $0<\kappa\le\pi^2/16$ and $0<r\le\kappa/(d+1)^2$. Let $s_0,\ldots,s_d$ be the Chebyshev--Gauss nodes on $[0,r]$, and define $\nu_j:=\lceil1/s_j\rceil$ and $\widehat s_j:=1/\nu_j$. The snapped nodes are distinct and satisfy $0<\widehat s_j\le s_j\le r$ for every $j$.

    Let $\widehat\ell_j$ be the Lagrange basis polynomials for the snapped nodes. Their endpoint weights satisfy
    \begin{equation}
        \widehat\Lambda_0
        :=
        \sum_{j=0}^{d}\abs{\widehat\ell_j(0)}
        \le
        3\exp\!\left(
            \frac{\kappa}{4}
            +\frac{16\kappa}{\pi^2}
        \right)
        \log(d+2).
        \label{eq:app-snapped-endpoint-lebesgue}
    \end{equation}
    The snapped node product satisfies
    \begin{equation}
        \prod_{j=0}^{d}\widehat s_j
        \le
        2\left(\frac r4\right)^{d+1},
        \label{eq:app-snapped-node-product}
    \end{equation}
    and the maximum step count satisfies
    \[
        \nu_{\max}
        :=
        \max_{0\le j\le d}\nu_j
        \le
        \frac{5(d+1)^2}{r}.
    \]
\end{corollary}

\begin{proof}
Set $x_j:=1/s_j$. By \cref{lem:cheb-reciprocal-gaps},
\[
    \sum_{i\ne j}\frac1{\abs{x_i-x_j}}
    \le
    \frac{8r(d+1)^2}{\pi^2}
    \le
    \frac{8\kappa}{\pi^2}
    \le
    \frac12.
\]
Thus \cref{lem:reciprocal-snapping-cardinal-values} applies, giving distinct snapped nodes with $0<\widehat s_j\le s_j\le r$.

Let $\ell_j$ be the Lagrange basis polynomials for the original nodes. Since $dr\le\kappa d/(d+1)^2\le\kappa/4$, the weight comparison in \cref{lem:reciprocal-snapping-cardinal-values} and the bound in \cref{lem:cheb-endpoint-cardinal-weights} give
\[
    \begin{aligned}
        \widehat\Lambda_0
        &\le
        \exp\!\left(
            \frac{\kappa}{4}
            +\frac{16\kappa}{\pi^2}
        \right)
        \sum_{j=0}^{d}\abs{\ell_j(0)}
        \\
        &\le
        3\exp\!\left(
            \frac{\kappa}{4}
            +\frac{16\kappa}{\pi^2}
        \right)
        \log(d+2).
    \end{aligned}
\]
Also, $\widehat s_j\le s_j$ and \cref{lem:cheb-node-geometry} imply
\[
    \prod_{j=0}^{d}\widehat s_j
    \le
    \prod_{j=0}^{d}s_j
    =
    2\left(\frac r4\right)^{d+1}.
\]

Set $s_{\min}:=\min_j s_j$. Lemma~\ref{lem:cheb-node-geometry} gives
\[
    \nu_{\max}
    =
    \left\lceil\frac1{s_{\min}}\right\rceil
    \le
    1+\frac{4(d+1)^2}{r}
    \le
    \frac{5(d+1)^2}{r}.
\]
The last inequality uses $r\le\kappa/(d+1)^2<1$, which implies $1\le(d+1)^2/r$.
\end{proof}

\section{Explicit parameters and proof of the guarantee}
\label{app:main-proof}

We give explicit parameter choices for Algorithm~\ref{alg:linsic} and prove its accuracy and resource guarantees. We then specialize these choices to obtain the asymptotic bounds in Theorem~\ref{thm:main}.

\begin{theorem}[Accuracy and resource bounds with explicit parameters]
    \label{thm:explicit-parameter-guarantee}
    Consider Algorithm~\ref{alg:linsic} with $\Gamma>0$ and $\norm{O}>0$. For $\eps,\delta\in(0,1)$, choose an integer $d\ge1$ satisfying
    \begin{equation}
        d\ge\frac{\log(2\norm{O}/\eps)}{\log4}.
        \label{eq:main-degree-choice}
    \end{equation}
    Choose $0<\kappa\le\pi^2/16$ and set
    \begin{equation}
        r:=\min\left\{r_\Gamma,\frac{\kappa}{(d+1)^2}\right\},
        \label{eq:main-radius-choice}
    \end{equation}
    where $r_\Gamma$ is defined in Eq.~\eqref{eq:observable-radius}. The snapped nodes in Algorithm~\ref{alg:linsic} are distinct. Let $\widehat\Lambda_0:=\sum_{j=0}^{d}\abs{\widehat\ell_j(0)}$ be their endpoint-weight sum. It suffices to choose a positive integer $N_{\mathrm{shot}}$ such that
    \begin{equation}
        N_{\mathrm{shot}}
        \ge
        8\widehat\Lambda_0^2
        \frac{\norm{O}^2}{\eps^2}
        \log\frac{2(d+1)}{\delta}.
        \label{eq:explicit-weight-shot-choice}
    \end{equation}
    A sufficient bound that does not require evaluating these weights is
    \begin{equation}
    \begin{aligned}
        N_{\mathrm{shot}}
        &\ge
        72\exp\!\left(\frac{\kappa}{2}+\frac{32\kappa}{\pi^2}\right)
        \frac{\norm{O}^2}{\eps^2}
        \\
        &\quad\times
        \log^2(d+2)\log\frac{2(d+1)}{\delta}.
    \end{aligned}
        \label{eq:main-Nshot}
    \end{equation}
    With either sufficient choice, Algorithm~\ref{alg:linsic} satisfies
    \begin{equation}
        \Pr\!\left[\abs{\widehat p_d(0)-g(0)}\le\eps\right]
        \ge1-\delta.
        \label{eq:explicit-guarantee}
    \end{equation}
    It uses $N_{\mathrm{exec}}=(d+1)N_{\mathrm{shot}}$ circuit executions. The maximum step count, $\nu_{\max}:=\max_{0\le j\le d}\nu_j$, satisfies
    \begin{equation}
        \nu_{\max}
        \le5(d+1)^2
        \max\left\{r_\Gamma^{-1},\frac{(d+1)^2}{\kappa}\right\}.
        \label{eq:main-numax}
    \end{equation}
    The maximum Pauli-rotation count per circuit satisfies $C_{\max}\le C_{\mathrm{PF}}\nu_{\max}$.
\end{theorem}

\begin{proof}
Since $r\le r_\Gamma$, Proposition~\ref{prop:observable-derivative-bound} supplies a smooth extension of the circuit expectation values to $[0,r]$ with the derivative bound in Eq.~\eqref{eq:observable-derivative-bound}. The condition $r\le\kappa/(d+1)^2$ ensures distinct snapped nodes in $(0,r]$ by Corollary~\ref{cor:snapped-cheb-grid}. Applying the endpoint error bound in Eq.~\eqref{eq:endpoint-total-error} with $f=g$ at these nodes gives Eq.~\eqref{eq:main-estimator-error}, provided each node estimate has error at most $\eta$. We bound its two terms separately.

Combining the derivative bound in Proposition~\ref{prop:observable-derivative-bound} with the node-product bound in Corollary~\ref{cor:snapped-cheb-grid} gives
\begin{equation}
\begin{aligned}
    &\frac{\sup_{0\le s\le r}\abs{g^{(d+1)}(s)}}{(d+1)!}
    \prod_{j=0}^{d}\widehat s_j
    \\
    &\quad\le
    4\norm{O}\,r_\Gamma^{-(d+1)}
    \left(\frac r4\right)^{d+1}
    \\
    &\quad=\norm{O}\,4^{-d}
    \left(\frac r{r_\Gamma}\right)^{d+1}
    \\
    &\quad\le\norm{O}\,4^{-d}\le\frac\eps2.
\end{aligned}
    \label{eq:app-main-bias-bound}
\end{equation}
The last line uses $r\le r_\Gamma$ and the degree condition~\eqref{eq:main-degree-choice}.

We next bound the second term in Eq.~\eqref{eq:main-estimator-error}. Fix $\eta>0$. At node $\widehat s_j$, the outcomes are independent, have mean $g(\widehat s_j)$, and lie in $[-\norm{O},\norm{O}]$. Hoeffding's inequality gives
\[
    \Pr\!\left[
        \abs{\widehat g(\widehat s_j)-g(\widehat s_j)}>\eta
    \right]
    \le
    2\exp\!\left(-\frac{N_{\mathrm{shot}}\eta^2}{2\norm{O}^2}\right).
\]
A union bound over the $d+1$ nodes shows that the condition
\begin{equation}
    N_{\mathrm{shot}}
    \ge\frac{2\norm{O}^2}{\eta^2}
    \log\frac{2(d+1)}{\delta}
    \label{eq:app-main-shot-sufficient}
\end{equation}
ensures
\[
    \max_{0\le j\le d}\abs{\widehat g(\widehat s_j)-g(\widehat s_j)}\le\eta
\]
with probability at least $1-\delta$. When this bound holds, the second term in Eq.~\eqref{eq:main-estimator-error} is at most $\eta\widehat\Lambda_0$. The interpolation weights sum to one, so $\widehat\Lambda_0\ge1$. Set $\eta=\eps/(2\widehat\Lambda_0)$. Substituting this value into Eq.~\eqref{eq:app-main-shot-sufficient} gives Eq.~\eqref{eq:explicit-weight-shot-choice} and makes the second term at most $\eps/2$.

Substituting the bound in Eq.~\eqref{eq:app-snapped-endpoint-lebesgue} into Eq.~\eqref{eq:explicit-weight-shot-choice} gives the sufficient shot count in Eq.~\eqref{eq:main-Nshot}. Either shot condition therefore makes the second term in Eq.~\eqref{eq:main-estimator-error} at most $\eps/2$ with probability at least $1-\delta$. The first term is at most $\eps/2$ by Eq.~\eqref{eq:app-main-bias-bound}, which proves Eq.~\eqref{eq:explicit-guarantee}.

Finally, each of the $d+1$ nodes uses $N_{\mathrm{shot}}$ circuit executions, giving $N_{\mathrm{exec}}=(d+1)N_{\mathrm{shot}}$. By Corollary~\ref{cor:snapped-cheb-grid},
\[
    \nu_{\max}\le\frac{5(d+1)^2}{r}.
\]
Substituting Eq.~\eqref{eq:main-radius-choice} gives Eq.~\eqref{eq:main-numax}. Each step uses $C_{\mathrm{PF}}$ Pauli rotations, so $C_{\max}\le C_{\mathrm{PF}}\nu_{\max}$.
\end{proof}

\begin{proof}[Derivation of \cref{thm:main}]
Assume $\eps<\norm{O}$. We first consider $\Gamma>0$. In \cref{thm:explicit-parameter-guarantee}, fix $\kappa=1/4$ and choose
\[
    d=\left\lceil\frac{\log(2\norm{O}/\eps)}{\log4}\right\rceil,
    \qquad
    r=\min\left\{r_\Gamma,\frac1{4(d+1)^2}\right\}.
\]
Since $2\norm{O}/\eps>2$, we have $d\ge1$ and $d=\Theta(\log(2\norm{O}/\eps))$. These choices satisfy Eqs.~\eqref{eq:main-degree-choice} and~\eqref{eq:main-radius-choice}. Choose $N_{\mathrm{shot}}$ by rounding up the right-hand side of Eq.~\eqref{eq:explicit-weight-shot-choice}. The explicit theorem gives the accuracy guarantee.

To obtain the radius scaling, substitute Eq.~\eqref{eq:observable-radius}:
\[
\begin{aligned}
    r^{-1}
    &=\max\left\{
        \frac{4\Gamma T}{\log2}+\frac{8(\Gamma T)^2}{(\log2)^2},
        4(d+1)^2
    \right\}
    \\
    &=\Theta\!\left(d^2+(\Gamma T)^2\right).
\end{aligned}
\]
For the upper bound, use $(d+1)^2\le4d^2$ and $\Gamma T\le d^2+(\Gamma T)^2$. For the lower bound, retain the terms $4(d+1)^2$ and $8(\Gamma T)^2/(\log2)^2$ in the maximum. This proves both scalings in Eq.~\eqref{eq:main-degree-scaling}.

The circuit cost consequently satisfies
\[
    C_{\max}
    \le C_{\mathrm{PF}}\nu_{\max}
    =\bigO\!\left(C_{\mathrm{PF}}d^2[d^2+(\Gamma T)^2]\right).
\]
Substituting the degree scaling gives Eq.~\eqref{eq:main-rotation-cost}.

For the shot count, Eq.~\eqref{eq:app-snapped-endpoint-lebesgue} gives $\widehat\Lambda_0=\bigO(\log(d+2))$. Also, $\widehat\Lambda_0\ge1$ and $\norm{O}/\eps>1$, so rounding up changes the count by at most a constant factor. Hence
\[
    N_{\mathrm{shot}}
    =\bigO\!\left(
        \frac{\norm{O}^2}{\eps^2}
        \log^2(d+2)
        \log\frac{2(d+1)}\delta
    \right).
\]
Summing over the $d+1$ nodes gives
\[
    N_{\mathrm{exec}}
    =\bigO\!\left(
        \frac{\norm{O}^2}{\eps^2}
        (d+1)\log^2(d+2)
        \log\frac{2(d+1)}\delta
    \right).
\]
Since $\log(2(d+1)/\delta)=\log(d+1)+\log(2/\delta)$ and $\log(2/\delta)\ge\log 2$, we can retain the confidence factor $\log(2/\delta)$ explicitly. The remaining factors are polylogarithmic in $2\norm{O}/\eps$, giving Eq.~\eqref{eq:main-execution-cost}.

If $\Gamma=0$, \cref{lem:implemented-step-series} gives $\widetilde\Phi_\tau=\Id$ and $\cL=0$, so $g(s)=\Tr[O\rho_0]$ is constant. Use the same degree and shot count as above, and set $r=1/[4(d+1)^2]$. The interpolation bias vanishes, and \cref{cor:snapped-cheb-grid} supplies the same node and weight bounds. The sampling argument therefore gives the accuracy guarantee. Moreover, $r=\Theta(d^{-2})$ and $\nu_{\max}=\bigO(d^4)$, which give the stated resource bounds with $\Gamma T=0$.
\end{proof}

\phantomsection
\label{supp:numerics}
\section*{Part II: Numerical appendix}
\section{Additional numerical benchmarks}
\label{app:additional-numerics}
\setlength{\textfloatsep}{10pt plus 2pt minus 2pt}

We first provide details of the Ising-chain and collective-emitter benchmarks in Secs.~\ref{sec:numerical-tfim} and~\ref{sec:numerical-emitters}. We then examine four additional models covering current rectification, spin transport and excitation transfer. For these models, we compare degree-four \textsf{LINSIC} with direct collisions at the same maximum circuit size. The direct circuit uses the largest step count $\nu_{\max}$ among the five interpolation nodes. We compare deterministic errors without including measurement costs.

Each elementary interaction uses a symmetric second-order product formula, followed by an ancilla reset. Hamiltonian factors precede interaction factors in the forward half. We construct the interpolation nodes using the rounding procedure in Algorithm~\ref{alg:linsic} and choose the radii empirically.

\subsection{Parameters and resource counts for the Ising benchmark}
\label{app:tfim-resource-details}

We use the six-site chain of Eq.~\eqref{eq:numerical-tfim-model} to study how the choice of interpolation degree and radius affects the cost of estimating the mean magnetization. We start from $|1\rangle^{\otimes 6}$ and evolve to $JT=5$ with $h=J$ and $\gamma/J=0.1$. We process the collisions in increasing site order. In the forward half of the product formula, we apply the $ZZ$ terms in bond order, followed by the $X$ terms in site order, and the $XX$ and $YY$ interaction terms that couple the selected site to the ancilla.

For each pair $(d,r)$, Algorithm~\ref{alg:linsic} gives $d+1$ integer step counts $\nu_j$. We compute the magnetization at each dimensionless step size $1/\nu_j$ and extrapolate to zero using the interpolation weights at those nodes. We measure deterministic error by comparing the result with an independent numerical solution of the Lindblad equation at the same time. For direct collisions, we make the same comparison using a single step count.

\emph{Accuracy at fixed radius.} To isolate the effect of degree in Fig.~\ref{fig:tfim-cheb}(a), we compare $d=2,3,4$ at the same four radii, $r=0.024$, $0.018$, $0.012$ and $0.008$. The degree-two curve also includes $r=0.060$, $0.045$, and $0.033$. Table~\ref{tab:tfim-fixed-radius} shows how increasing the degree at the smallest common radius reduces the magnetization error and increases the length of the longest circuit. We repeated the 80-digit interval calculations at $r=0.008$ with 110 digits. For each degree, the error intervals at the two precisions overlap.

\begin{table}[!htb]
 \centering
 \small
 \setlength{\tabcolsep}{4pt}
 \renewcommand{\arraystretch}{1.15}
 \captionsetup{justification=revtexjustified,singlelinecheck=false}
 \caption{Effect of interpolation degree on the six-site Ising benchmark at $r=0.008$ and $JT=5$.}
 \label{tab:tfim-fixed-radius}
 \begin{tabular*}{0.86\linewidth}{@{\extracolsep{\fill}}crr@{}}
 \hline
 \textbf{Degree $d$} & \textbf{Absolute error in $\langle M_z\rangle$} & \textbf{Pauli rotations in the longest circuit} \\
 \hline
 $2$ & $1.78\times10^{-10}$ & $280{,}050$ \\
 $3$ & $8.77\times10^{-12}$ & $492{,}750$ \\
 $4$ & $5.62\times10^{-15}$ & $766{,}200$ \\
 \hline
 \end{tabular*}
\end{table}

\emph{Selecting circuits at fixed accuracy.} For Fig.~\ref{fig:tfim-resource-selection} we fix the target error at $\eps=10^{-7}$, allowing half for deterministic bias and half for sampling. We test eight geometrically spaced radii from $0.002$ to $0.08$ at each degree from one to eight, together with the seven additional settings on the degree-two curve of Fig.~\ref{fig:tfim-cheb}(a). Of the 71 settings, 48 satisfy the node-rounding condition $r\leq\pi^2/[16(d+1)^2]$. Of these, 37 meet the bias budget of $5\times10^{-8}$ after accounting for numerical uncertainty. We use interval bounds where available and numerical uncertainty estimates for the other settings.

For each qualifying setting, we budget the same number of independent measurements at every node. Let $w_j$ be the weight of node $j$ in the estimate at zero. Equation~\eqref{eq:explicit-weight-shot-choice} controls the error at each node separately. Here we apply Hoeffding's inequality directly to the weighted sum of independent measurement outcomes across all nodes. Since $\norm{M_z}=1$, the sampling error is at most $\eps/2$ with probability at least $1-\delta$ if the number of shots per node satisfies
\[
 N_{\mathrm{shot}}\geq\frac{2\log(2/\delta)}{(\eps/2)^2}\sum_j w_j^2,\qquad \delta=0.05.
\]
For direct collisions, the single weight is one. Each full step costs 150 Pauli rotations, so an execution at node $j$ costs $150\nu_j$ rotations. Summing over the budgeted executions gives $W$ in Table~\ref{tab:tfim-resource-details}. Among the 37 qualifying settings, $d=2$ and $r=0.033$ minimize both $W$ and the longest circuit size. The deterministic error for this setting is $2.36\times10^{-8}$. Degree four at $r\simeq0.01646$ reduces that error to $4.64\times10^{-13}$ but requires about six times as many total rotations.

\begin{table}[!htb]
 \centering
 \small
 \setlength{\tabcolsep}{4pt}
 \renewcommand{\arraystretch}{1.15}
 \captionsetup{justification=revtexjustified,singlelinecheck=false}
 \caption[Resource counts for the six-site Ising benchmark]{Resource counts for estimating the six-site magnetization at $\eps=10^{-7}$ and 95\% confidence. We compare the shortest tested direct circuit that meets the bias budget with the selected \textsf{LINSIC} setting ($d=2$, $r=0.033$). The execution budget $N_{\mathrm{exec}}$ and the total Pauli rotations across those executions, $W$, are rounded to three significant digits.}
 \label{tab:tfim-resource-details}
 \begin{tabular*}{\linewidth}{@{\extracolsep{\fill}}lrrrr@{}}
 \hline
 \textbf{Method} & \shortstack[r]{\textbf{Collision steps}\\\textbf{per circuit}}
 & \shortstack[r]{\textbf{Longest circuit}\\\textbf{(rotations)}}
 & \shortstack[r]{\textbf{Sufficient executions}\\$N_{\mathrm{exec}}$}
 & \shortstack[r]{\textbf{Total rotations}\\$W$} \\
 \hline
 Direct collisions & $52{,}044$ & $7{,}806{,}600$ & $2.95\times10^{15}$ & $2.30\times10^{22}$ \\
 \textsf{LINSIC} & $(33,61,453)$ & $67{,}950$ & $1.48\times10^{16}$ & $4.06\times10^{20}$ \\
 \hline
 \end{tabular*}
\end{table}

\emph{Comparison with the theoretical bound.} We can also choose the degree and radius from the sufficient bound before computing the magnetization. In units with $J=1$, the model gives $\lambda_S=11$, $\sum_j\lambda_{I,j}^2=0.6$ and $\chi_{\mathrm{PF}}=1$, so $\Gamma=23.2$. At the same $\eps=10^{-7}$, Eqs.~\eqref{eq:main-degree-choice} and~\eqref{eq:main-radius-choice} of Theorem~\ref{thm:explicit-parameter-guarantee} with $\kappa=1/4$ give $d=13$ and $r=r_\Gamma\simeq4.45\times10^{-6}$. The smallest snapped node then requires about $7.15\times10^7$ steps, or $1.07\times10^{10}$ rotations. Checking the error against the Lindblad solution at $JT=5$ allows us to use the much larger radius $r=0.033$ for the degree-two circuits in Table~\ref{tab:tfim-resource-details}.

\Needspace{10\baselineskip}
\subsection{Collective-emitter model and resource estimates}
\label{app:emitter-resource-details}

\emph{Model and observables.} The simulations start with all emitters excited on an open planar array with spacing $0.2\lambda_0$ and transition dipoles perpendicular to the plane. For emitters at positions $\mathbf r_i$ and $\mathbf r_j$, write $x_{ij}=2\pi|\mathbf r_i-\mathbf r_j|/\lambda_0$. The decay and exchange coefficients entering Eq.~\eqref{eq:numerical-emitter-model} are $D_{ii}=\gamma_0$, $\Omega_{ii}=0$ and, for $i\ne j$,
\begin{equation}
 \begin{aligned}
 D_{ij}&=\frac{3\gamma_0}{2}\left(\frac{\sin x_{ij}}{x_{ij}}+\frac{\cos x_{ij}}{x_{ij}^2}-\frac{\sin x_{ij}}{x_{ij}^3}\right),\\
 \Omega_{ij}&=\frac{3\gamma_0}{4}\left(-\frac{\cos x_{ij}}{x_{ij}}+\frac{\sin x_{ij}}{x_{ij}^2}+\frac{\cos x_{ij}}{x_{ij}^3}\right).
 \end{aligned}
 \label{eq:numerical-emitter-couplings}
\end{equation}
Diagonalizing $D$ gives the decay rate $\gamma_\mu$ and spatial profile $v_{\mu i}$ of each collective jump. We number the emitters row by row and process the collective jumps in decreasing order of their decay rates. The numerical data include the jump coefficients used in the simulations, fixing the choice of basis within degenerate eigenspaces. In the forward half of the product formula, we process emitter pairs in lexicographic order, applying $XX$ before $YY$. The system--ancilla interaction terms follow in site order.

To obtain the fluctuations in Fig.~\ref{fig:collective-emitters}, we separately extrapolate the excitation fraction $n_e=\langle N_e\rangle/N$ and the pair expectation $F_2=\langle N_e(N_e-1)\rangle/[N(N-1)]$, where $N_e=\sum_i\sigma_i^+\sigma_i^-$. Combining them gives the variance per emitter,
\begin{equation}
 \frac{\operatorname{Var}(N_e)}{N}=n_e+(N-1)F_2-Nn_e^2.
 \label{eq:numerical-emitter-variance}
\end{equation}

\emph{Nine-emitter comparison.} We use the common radius $r(T)=\min\{0.024,0.064/(\gamma_0T)\}$ for degrees two through four. These radii satisfy the node-rounding condition in Algorithm~\ref{alg:linsic} and exceed the sufficient radius in Eq.~\eqref{eq:main-radius-choice} of Theorem~\ref{thm:explicit-parameter-guarantee}. At $\gamma_0T=4$, their longest circuits use $934$, $1{,}643$ and $2{,}554$ full steps, respectively. Direct collisions use $2{,}554$ steps to match the longest degree-four circuit. The direct errors in $n_e$ and $\operatorname{Var}(N_e)/N$ are $9.80\times10^{-5}$ and $7.88\times10^{-5}$. Degree two reduces these errors to $1.54\times10^{-6}$ and $1.04\times10^{-7}$. The degree-three error in $n_e$ is $3.21\times10^{-9}$, close to its numerical uncertainty of $1.85\times10^{-9}$. All degree-four errors and most degree-three variance errors lie within their estimated numerical uncertainties across the sampled times.

\emph{Fitting the error as the array grows.} To project circuit sizes in Fig.~\ref{fig:emitter-resource-projections}, we evaluate $n_e$ at $\gamma_0T=4$ on $2\times2$, $2\times3$, $2\times4$, $3\times3$ and $2\times5$ arrays. For degree two, we divide the signed interpolation error by the product of the snapped nodes and average the resulting coefficients at $r=0.020$ and $0.040$. At both radii, the absolute error exceeds twenty times its estimated numerical uncertainty. We reserve $r=0.030$ to check the predicted error.

Resolving the smaller degree-four errors requires higher-precision channel construction. We also propagate the four- and six-emitter states, as well as selected larger-array circuits, with higher precision. For degree four, we include the first correction to the leading error model in Eq.~\eqref{eq:emitter-leading-bias},
\[
 \frac{E_{4,N}(r)}{\prod_{j=0}^{4}\widehat s_j}
 \simeq a_5(N)+a_6(N)\sum_{j=0}^{4}\widehat s_j.
\]
We determine the two coefficients using $r=0.024$ and $0.016$, and use $r=0.012$ to assess sensitivity to the next correction. Before simulating $r=0.020$ at degree four, we predicted the corresponding errors. The predictions agree with the computed errors to within $1.3\%$ on all five arrays.

For each degree $d$, we fit the coefficient magnitude to two power laws, $A_d K_N^{\alpha_d}$ and $B_d N^{\beta_d}$. We determine the parameters of both power laws by least-squares fitting in logarithmic variables. The coupling model uses the largest total coupling magnitude seen by any emitter, in units of $\gamma_0$,
\begin{equation}
 K_N=\frac{1}{\gamma_0}\max_i\left(\sum_{j\ne i}|\Omega_{ij}|+\sum_j|D_{ij}|\right).
 \label{eq:emitter-coupling-descriptor}
\end{equation}
This quantity depends on array geometry. The emitter-count model uses only $N$ and fits the five degree-four coefficients slightly better. We carry both fits forward to see how the predicted costs depend on the assumed size dependence.

To assess the sensitivity of the projections in Fig.~\ref{fig:emitter-resource-projections}(a), we repeat the fits while omitting individual arrays and account for discrepancies observed in the prediction checks. For degree four, we also vary the fitted coefficients within their estimated uncertainty ranges.

\emph{From bias to rotations.} For each target bias, we choose a radius using the fitted coefficient and the degree-dependent node restriction in Algorithm~\ref{alg:linsic}. Snapping the nodes gives the largest step count $\nu_{\max}$. For the resource projections, we count all Pauli terms before omitting any zero coefficients. Each collective mode contributes $N(N-1)$ system-Pauli terms and $2N$ system-ancilla terms. The symmetric second-order formula passes through these terms twice and combines the two central rotations. Summing over the $N$ modes gives $C_{\mathrm{PF}}=N\{2[N(N-1)+2N]-1\}=2N^3+2N^2-N$ rotations per full step. Table~\ref{tab:emitter-resource-projections} reports $C_{\max}=C_{\mathrm{PF}}\nu_{\max}$. At fixed $N$ and $d$, Eq.~\eqref{eq:emitter-leading-bias} predicts $C_{\max}\propto\eps_{\mathrm{bias}}^{-1/(d+1)}$ while the leading term dominates and the radius restriction is inactive. Before rounding, the smallest Chebyshev node at degree four requires approximately $2.74$ times as many steps as at degree two for the same radius. The cost comparison therefore also depends on how large a radius each degree permits.

\begin{table}[!htb]
 \centering
 \small
 \renewcommand{\arraystretch}{1.15}
 \captionsetup{justification=revtexjustified,singlelinecheck=false}
 \caption[Projected circuit sizes for a 100-emitter array]{Projected Pauli rotations in the longest circuit for a $10\times10$ array at $\gamma_0T=4$. The target $\eps_{\mathrm{bias}}$ is the deterministic error in $n_e$. Entries are the central predictions of fits to arrays of four to ten emitters, rounded to three significant digits.}
 \label{tab:emitter-resource-projections}
 \begin{tabular}{@{}clrr@{}}
 \hline
 \textbf{Target bias} & \textbf{Size model} & \textbf{Degree two} & \textbf{Degree four}\\
 \hline
 $10^{-5}$ & Coupling power law & $3.99\times10^9$ & $7.37\times10^9$\\
           & Emitter-count power law & $5.26\times10^9$ & $1.25\times10^{10}$\\
 $10^{-7}$ & Coupling power law & $1.85\times10^{10}$ & $1.85\times10^{10}$\\
           & Emitter-count power law & $2.45\times10^{10}$ & $3.14\times10^{10}$\\
 \hline
 \end{tabular}
\end{table}

\Needspace{10\baselineskip}
\subsection{Quantum diode}
\label{app:diode}

\begin{tcolorbox}[
 colback=pink!12,
 colframe=pink!70!black,
 boxrule=0.8pt,
 arc=2pt,
 left=5pt,
 right=5pt,
 top=5pt,
 bottom=5pt,
 title={\textcolor{pink!25!black}{\sffamily Numerical takeaway}},
 fonttitle=\bfseries,
 coltitle=black
]
\begin{itemize}[leftmargin=*,nosep]
 \item \textbf{Test:} The four-site diode tests current rectification when the reverse current is small and ratio errors are sensitive to denominator uncertainty.
 \item \textbf{Result:} The reference rectification reaches $826.919$, while \textsf{LINSIC} lowers the maximum relative error from $8.22\times10^{-5}$ for direct collisions to $5.52\times10^{-7}$ at matched maximum circuit size.
 \item \textbf{Interpretation:} At zero tilt, interpolation reduces $\abs{R-1}$ from $2.83\times10^{-6}$ to $2.66\times10^{-9}$, suppressing the symmetry-breaking error introduced by finite collision steps.
\end{itemize}
\end{tcolorbox}

The quantum diode tests whether \textsf{LINSIC} resolves rectification when the reverse current is small. We use a tilted chain with $N=4$ and open boundaries. We index the sites from zero and identify $\ket{1}$ with an occupied site, so that $n_j=(I-Z_j)/2$. Following Ref.~\hyperlink{suppref:giant_rectification}{[1]}, we center the tilt by choosing $\mu=-E(N+1)/4$. The spin Hamiltonian is
\begin{equation}
 H=\frac{J}{4}\sum_{j=0}^{N-2}(X_jX_{j+1}+Y_jY_{j+1})
 +\frac{\Delta}{4}\sum_{j=0}^{N-2}Z_jZ_{j+1}
 +\frac{E}{8}\sum_{j=0}^{N-1}(N-1-2j)Z_j .
 \label{eq:diode-spin}
\end{equation}
Here $X,Y,Z$ are Pauli matrices. We denote the boundary coupling rate by $\zeta$ and set $J=\zeta=1$, $\Delta=5$ and $\hbar=1$. With $a=|0\rangle\langle1|$, the ordered boundary jumps are
\begin{equation}
 (L_0,L_1,L_2,L_3)=\sqrt{\zeta/8}
 \left(\sqrt{1+f}\,a_0^\dagger,\sqrt{1-f}\,a_0,
 \sqrt{1-f}\,a_{N-1}^\dagger,\sqrt{1+f}\,a_{N-1}\right).
 \label{eq:diode-jumps}
\end{equation}
Forward and reverse bias correspond to $f=+1$ and $f=-1$, respectively. Starting from $I/16$, the density operator commutes with total fermion parity throughout the Lindblad evolution. The Jordan--Wigner string at the right boundary therefore cancels in the dissipator. We measure the occupations $n_j$ and the central-bond particle current $I_1$. The rightward current operator is $I_j=J(Y_jX_{j+1}-X_jY_{j+1})/4$.

The four jump interactions each carry $H/4$, including those with zero jump rate. Within the forward half, bonds are ordered in ascending order, with factors $XX, YY, ZZ$ on each bond. Onsite factors follow in ascending site order, before the jump's $X$ and $Y$ interaction factors.

We evaluate currents at $JT=20000$ using $r=5\times10^{-6}$. For both biases at all 81 sampled fields, the reference state lies within $3.16\times10^{-13}$ in trace distance of an independently solved stationary state.

We interpolate the signed forward and reverse currents separately before forming $R=|I_{\mathrm F}|/|I_{\mathrm R}|$. A small denominator amplifies current errors, so we propagate bounds from interval arithmetic into the ratio. Let $A$ and $B$ denote the computed forward and reverse current magnitudes, with absolute numerical error bounds $\eta_A$ and $\eta_B$. The corresponding exact ratio $R$ then satisfies
\begin{equation}
 \frac{\max(0,A-\eta_A)}{B+\eta_B}
 \leq R\leq
 \frac{A+\eta_A}{B-\eta_B},\qquad B>\eta_B .
 \label{eq:diode-ratio-enclosure}
\end{equation}
Relative errors use the Lindblad reference and include its arithmetic uncertainty.

\begin{figure}[tbh]
 \centering
 \captionsetup{justification=revtexjustified,singlelinecheck=false}
 \makebox[\linewidth][c]{\includegraphics[width=7.1in]{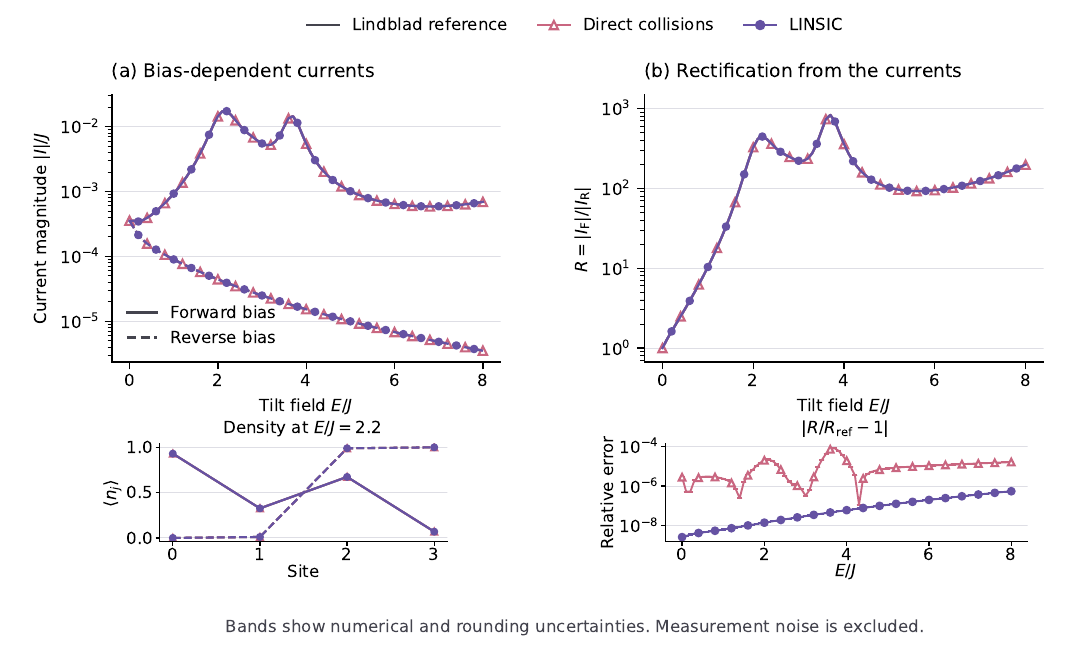}}
 \caption{Current rectification in the four-site diode at $JT=20000$. (a) Central-bond current magnitudes for $E/J=0,0.1,\ldots,8$. Solid and dashed curves denote forward and reverse bias. The inset shows occupations at $E/J=2.2$, where the sampled forward reference current is largest. (b) The ratio of forward and reverse current magnitudes, with its relative error in the inset. Gray curves show Lindblad references, pink triangles direct collisions, and purple circles \textsf{LINSIC}. Both methods have maximum full-step count $\nu_{\max}=8172692$. Numerical bounds propagated from interval arithmetic are smaller than the markers.}
 \label{fig:diode}
\end{figure}

The reference ratio in Fig.~\ref{fig:diode} reaches a sampled maximum of $R=826.919$ at $E/J=3.7$. \textsf{LINSIC} reduces the relative error at every sampled field, with a maximum error of $5.52\times10^{-7}$ compared with $8.22\times10^{-5}$ for direct collisions. Reverse bias gives stronger local polarization in the occupation inset, while forward bias carries the larger current.

At zero tilt, reflection symmetry gives $R=1$ for the target dynamics, but the fixed reset order breaks this symmetry at finite step size.

\subsection{Ten-site XXZ chain}
\label{app:xxz}

\begin{tcolorbox}[
 colback=pink!12,
 colframe=pink!70!black,
 boxrule=0.8pt,
 arc=2pt,
 left=5pt,
 right=5pt,
 top=5pt,
 bottom=5pt,
 title={\textcolor{pink!25!black}{\sffamily Numerical takeaway}},
 fonttitle=\bfseries,
 coltitle=black
]
\begin{itemize}[leftmargin=*,nosep]
 \item \textbf{Test:} The ten-site nonintegrable XXZ chain tests transient spin transport, current uniformity and reflection symmetry during relaxation toward stationarity.
 \item \textbf{Result:} At $JT=80$, \textsf{LINSIC} lowers the largest bond-current error from $3.41\times10^{-5}J$ to $7.15\times10^{-8}J$. Reflection combined with spin reversal forces the mean magnetization to vanish. Direct collisions give $1.80\times10^{-3}$, while \textsf{LINSIC} gives $-5.54\times10^{-8}$.
 \item \textbf{Interpretation:} The currents are nearly uniform at $JT=80$, but they continue to change between $JT=80$ and $120$. Near uniformity alone therefore does not establish stationarity.
\end{itemize}
\end{tcolorbox}

The ten-site XXZ benchmark follows the formation of spin currents and their approach to stationarity. Its Hamiltonian includes next-nearest-neighbor interactions~\hyperlink{suppref:boundaryxxz_fasterstaeadystates}{[2]},
\begin{equation}
 H=\frac{J}{4}\sum_{j=0}^{N-2}
 (X_jX_{j+1}+Y_jY_{j+1}+\Delta Z_jZ_{j+1})
 +\frac{J\Delta'}{4}\sum_{j=0}^{N-3}Z_jZ_{j+2}.
 \label{eq:nonintegrable-xxz}
\end{equation}
We use $N=10$, $J=1$, $\Delta=1.5$, $\Delta'=0.5$ and $\rho(0)=I/1024$. In the order $(a_0^\dagger,a_0,a_{N-1}^\dagger,a_{N-1})$, the squared jump amplitudes are $\gamma(1-b),\gamma(1+b),\gamma(1+b),\gamma(1-b)$, with $\gamma=1$ and $b=0.1$. For isolated boundary spins, these reservoirs target $\langle S^z\rangle=+b/2$ on the left and $-b/2$ on the right, where $S^z=Z/2$.

We measure the rightward spin current $I_j=J(X_jY_{j+1}-Y_jX_{j+1})/4$. The additional $ZZ$ interactions commute with every local $Z$, so they do not add any term to the current operator.

The four jump interactions use $H/4$ and the diode's nearest-neighbor factor order, followed by next-nearest-neighbor $ZZ$ factors in ascending bond order. We use $r=0.5/(JT)$ at $JT=2,5,10,20,40,80$. The first four radii exceed the sufficient node-rounding restriction $r\leq\pi^2/400$, but the snapped nodes remain distinct, and the resulting estimates are checked numerically. Independent time integrations at two tolerances check the Lindblad reference.

\begin{figure}[tbh]
 \centering
 \captionsetup{justification=revtexjustified,singlelinecheck=false}
 \makebox[\linewidth][c]{\includegraphics[width=7.1in]{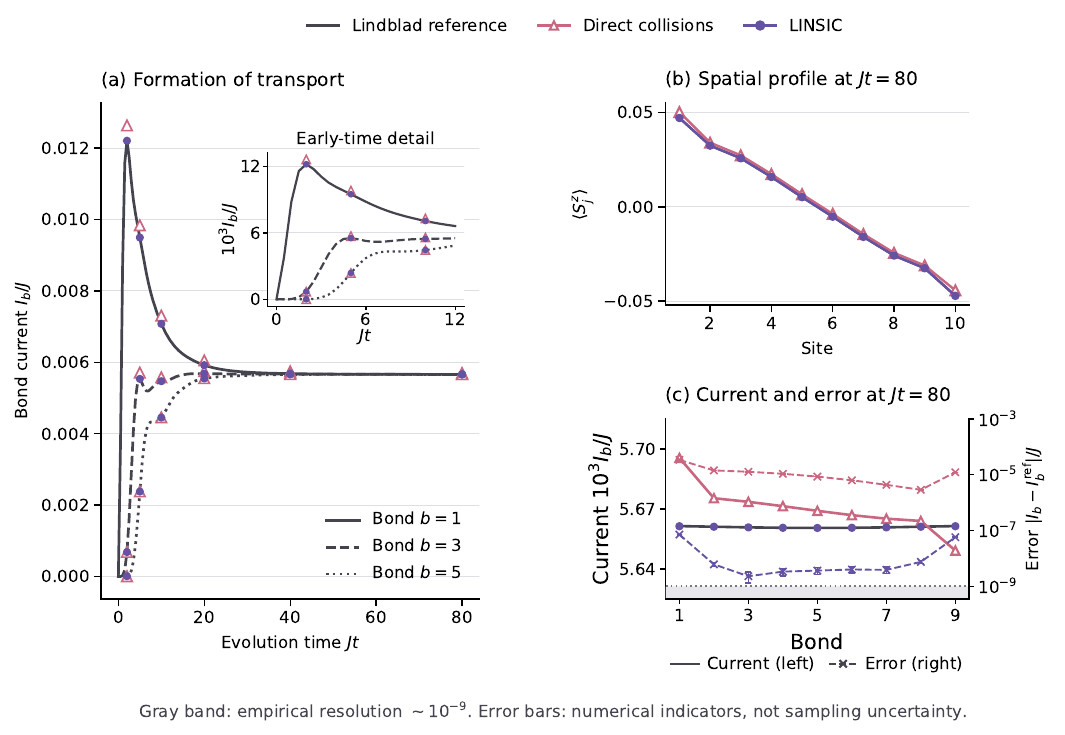}}
 \caption{Currents and magnetization in the ten-site XXZ chain. (a) Rightward currents at bonds 1, 3 and 5, numbered from one, with the early transient enlarged in the inset. (b) Magnetization at $JT=80$. (c) Currents across all nine bonds at the same time. Solid curves and markers use the left linear axis, displayed as $10^3 I_j/J$. Dashed curves with crosses show absolute errors divided by $J$ on the right logarithmic axis. Gray, pink, and purple denote the reference, direct collisions, and \textsf{LINSIC}. The gray band and error bars estimate numerical uncertainty, with the band extending to $9.97\times10^{-10}$. These estimates are empirical rather than certified bounds or statistical intervals.}
 \label{fig:boundarydrivenXXZ}
\end{figure}

Figure~\ref{fig:boundarydrivenXXZ}(a) shows the current developing later near the center. In the Lindblad reference, the spread across bond currents decreases from $3.73\times10^{-4}J$ at $JT=20$ to $9.28\times10^{-7}J$ at $JT=80$. However, extending the evolution to $JT=120$ changes a bond current by up to $1.85\times10^{-6}J$. The final profiles therefore describe a state approaching stationarity.

At $JT=80$, the largest error over the nine currents is $7.15\times10^{-8}J$ for \textsf{LINSIC} and $3.41\times10^{-5}J$ for direct collisions. The reference magnetization is antisymmetric under reflection and has zero spatial average. Direct collisions give an average of $1.80\times10^{-3}$, compared with $-5.54\times10^{-8}$ for \textsf{LINSIC}. The smallest interpolation errors approach the estimated numerical resolution in Fig.~\ref{fig:boundarydrivenXXZ}(c).

\subsection{FMO and LHCII}
\label{app:light-harvesting}

\begin{tcolorbox}[
 colback=pink!12,
 colframe=pink!70!black,
 boxrule=0.8pt,
 arc=2pt,
 left=5pt,
 right=5pt,
 top=5pt,
 bottom=5pt,
 title={\textcolor{pink!25!black}{\sffamily Numerical takeaway}},
 fonttitle=\bfseries,
 coltitle=black
]
\begin{itemize}[leftmargin=*,nosep]
 \item \textbf{Test:} FMO tests dephasing-assisted trapping, while LHCII tests population redistribution under an illustrative thermal bath with 196 jump operators.
 \item \textbf{Result:} In FMO, the reference sink population rises from $0.5663$ to $0.8888$ before strong dephasing suppresses transport, and \textsf{LINSIC} maintains errors between $4.17\times10^{-12}$ and $1.91\times10^{-8}$.
 \item \textbf{Interpretation:} In LHCII, distinct initial pigments approach similar target-cluster populations by $20~{\rm ps}$, with \textsf{LINSIC} errors below $8\times10^{-12}$ for both preparations in the specified bath model.
\end{itemize}
\end{tcolorbox}

\begin{figure}[tbh]
 \centering
 \captionsetup{justification=revtexjustified,singlelinecheck=false}
 \makebox[\linewidth][c]{\includegraphics[width=7.1in]{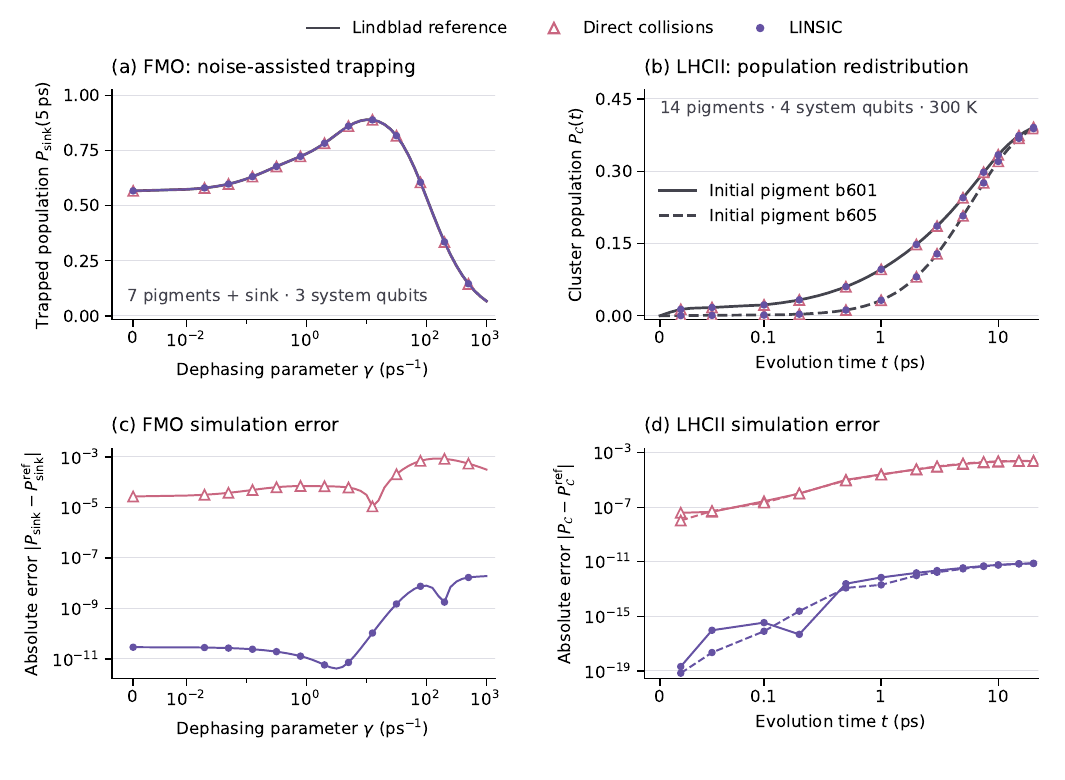}}
 \caption{Single-excitation transport in FMO and LHCII. (a) FMO sink population at $5~{\rm ps}$ versus dephasing, starting on pigment 1. The sink remains present at zero dephasing. (b) Population of the LHCII a610/a611/a612 cluster. (c,d) Absolute errors for FMO and LHCII against the corresponding Lindblad references. In both LHCII panels, solid and dashed curves denote initial excitation of b601 and b605, respectively. Gray curves show references, pink triangles direct collisions and purple circles \textsf{LINSIC}. Circuit lengths vary across the sweeps. The dephasing axis is linear through $0.01~{\rm ps}^{-1}$ and logarithmic above it. The time axis is linear through $0.1~{\rm ps}$ and logarithmic above it. Bounds from interval arithmetic are smaller than the markers.}
 \label{fig:fmo}
\end{figure}

The light-harvesting benchmarks compare trapping in FMO with population redistribution in LHCII. For both models, multiplying Hamiltonian entries in ${\rm cm}^{-1}$ by $\kappa=2\pi c$ gives angular frequencies in ${\rm ps}^{-1}$, where $c=0.0299792458~{\rm cm/ps}$.

The seven-pigment FMO Hamiltonian is
\begin{equation}
 H_{\mathrm{FMO}}=\kappa\left[
 \sum_{j=1}^{7}\epsilon_j|j\rangle\langle j|
 +\sum_{j\ne k}V_{jk}|j\rangle\langle k|\right].
 \label{eq:FMO_Hamiltonian}
\end{equation}
For this benchmark, we combine the \textit{P.~aestuarii} couplings in Table~2, column~(3), of Adolphs and Renger~\hyperlink{suppref:adolphs2006fmo}{[3]} with the trimer site energies in Table~4. The authors fitted these energies using the couplings in column~(4). Subtracting $12{,}230~{\rm cm}^{-1}$ gives $\boldsymbol\epsilon=(215,220,0,125,450,330,280)$ in $\mathrm{cm}^{-1}$.

We assign pigments $1,\ldots,7$ to the first seven three-qubit computational basis states in binary order, starting with $\ket{000}$. Pigment 3 therefore corresponds to $\ket{010}$. The eighth state, $\ket{s}=\ket{111}$, is an absorbing sink with zero energy.

Local dephasing and transfer to the sink enter Eq.~\eqref{eq:lindblad} through
\begin{equation}
 L_j=\sqrt{2\gamma}|j\rangle\langle j|,\qquad
 L_s=\sqrt{2\Gamma_s}|s\rangle\langle3|.
 \label{eq:fmo_lindblad}
\end{equation}
The sink removes pigment-3 population at rate $2\Gamma_s$, with $\Gamma_s=6.283~{\rm ps}^{-1}$. We omit recombination and start from pigment 1. We measure the sink projector $\ket{s}\!\bra{s}$ and estimate the trapped population $P_s=\langle s|\rho(5~{\rm ps})|s\rangle$. We evaluate $P_s$ at $\gamma=0$ and 51 logarithmically spaced dephasing rates from $0.01$ to $1000~{\rm ps}^{-1}$.

The seven dephasing interactions precede the sink interaction, each with $H/8$, and all eight remain at zero dephasing. System Pauli strings follow lexicographic order $I,X,Y,Z$, before each jump's real/$X$ and imaginary/$Y$ interaction factors. We use $r=\min\{0.02,[T(97~{\rm ps}^{-1}+2\gamma+2\Gamma_s)]^{-1}\}$.

In Fig.~\ref{fig:fmo}(a), the reference sink population rises from $0.5663$ at zero dephasing to a sampled maximum of $0.8888$ at $\gamma=10~{\rm ps}^{-1}$. It then falls to $0.06678$ at $\gamma=1000~{\rm ps}^{-1}$. \textsf{LINSIC} gives absolute errors from $4.17\times10^{-12}$ to $1.91\times10^{-8}$, compared with $1.10\times10^{-5}$ to $8.63\times10^{-4}$ for direct collisions.

For LHCII, we use the full 14-pigment intramonomer Hamiltonian in Table~3 of Ref.~\hyperlink{suppref:zhu2025lhcii}{[4]} and omit intermonomer couplings. Let $U$ diagonalize its wavenumber matrix with ascending eigenvalues $E_a$. We choose each eigenvector's component of greatest magnitude to be positive and encode the eigenstates in the first 14 computational basis states in binary order. The encoded Hamiltonian is $H_{aa}=\kappa(E_a-\overline E)$, where $\overline E=\sum_aE_a/14$. The two unused levels have zero Hamiltonian and remain uncoupled.

We compare initial excitation of b601 and b605 using the cluster-population observable $O=\sum_{k\in\{a610,a611,a612\}}|k\rangle\langle k|$. Both initial pigment projectors and $O$ are transformed into the encoded basis by $U^\dagger(\cdot)U$. This model has no sink.

We use an illustrative bath at $T_B=300~{\rm K}$, with parameters chosen independently of measured LHCII kinetics. We set $\lambda=\kappa(35~{\rm cm}^{-1})$ and $\Omega=(0.05~{\rm ps})^{-1}$. The inverse-temperature parameter $\beta=\hbar/(k_BT_B)$ is expressed in ps. The rate function is
\begin{equation}
 G(\omega)=\frac{4\lambda\Omega\omega}{(\omega^2+\Omega^2)(1-e^{-\beta\omega})}\quad(\omega>0),
 \qquad G(-\omega)=e^{-\beta\omega}G(\omega),
 \qquad G(0)=\frac{4\lambda}{\beta\Omega}.
 \label{eq:lhcii-bath}
\end{equation}
With $p_{ka}=|U_{ka}|^2$, the 182 transition jumps and 14 separate diagonal jumps are
\begin{equation}
 L_{a\leftarrow b}=\sqrt{G\bigl(\kappa(E_b-E_a)\bigr)\sum_kp_{ka}p_{kb}}\,|a\rangle\langle b|
 \quad(a\ne b),
 \qquad D_k=\sqrt{G(0)}\sum_ap_{ka}|a\rangle\langle a|.
 \label{eq:lhcii-jumps}
\end{equation}
These jumps use the normalization of Eq.~\eqref{eq:lindblad}, with the Lamb shift omitted. The collision step processes transition jumps by ascending source index and then target index, followed by the $D_k$ jumps in the published pigment order. Each interaction carries $H/196$ and uses the same Pauli ordering as FMO. We choose $r=\min\{0.02,(100~{\rm ps}^{-1}T)^{-1}\}$ at 13 times from $0.02$ to $20~{\rm ps}$.

The two preparations give different early trajectories but similar cluster populations by $20~{\rm ps}$, as shown in Fig.~\ref{fig:fmo}(b). At this time, the reference populations are $0.3907$ for b601 and $0.3883$ for b605. The corresponding \textsf{LINSIC} errors are $7.48\times10^{-12}$ and $7.68\times10^{-12}$, compared with $2.40\times10^{-4}$ and $2.44\times10^{-4}$ for direct collisions.

Both studies use 60-digit interval arithmetic with selected 80-digit checks. Independent Lindblad calculations and explicit system--ancilla circuits check the accelerated calculations. The encodings use three and four system qubits, respectively, plus the reusable ancilla. These classically tractable models test \textsf{LINSIC}'s accuracy for the specified dynamics.

\clearpage
\renewcommand{\refname}{Supplemental References}
\begin{immediatethebibliography}{4}
\bibitem{supp-local-1}\hypertarget{suppref:giant_rectification}{}J. J. Mendoza-Arenas and S. R. Clark, ``Giant Rectification in Strongly Interacting Driven Tilted Systems,'' PRX Quantum \textbf{5}, 010341 (2024).
\bibitem{supp-local-2}\hypertarget{suppref:boundaryxxz_fasterstaeadystates}{}M. Kempa, M. Kraft, S. Nandy, J. Herbrych, J. Wang, J. Gemmer, and R. Steinigeweg, ``Boundary-driven magnetization transport in the spin-$\frac{1}{2}$ XXZ chain: Role of the system-bath coupling strength and timescales,'' Phys. Rev. B \textbf{113}, 064431 (2026).
\bibitem{supp-local-3}\hypertarget{suppref:adolphs2006fmo}{}J. Adolphs and T. Renger, ``How Proteins Trigger Excitation Energy Transfer in the FMO Complex of Green Sulfur Bacteria,'' Biophys. J. \textbf{91}, 2778-2797 (2006).
\bibitem{supp-local-4}\hypertarget{suppref:zhu2025lhcii}{}Z. Zhu, M. Higashi, and S. Saito, ``Development of Molecular Dynamics Parameters and Theoretical Analysis of Excitonic and Optical Properties in the Light-Harvesting Complex II,'' J. Chem. Theory Comput. \textbf{21}, 413-427 (2025).
\end{immediatethebibliography}

\makeatletter
\let\addcontentsline\mainaddcontentsline
\makeatother

\end{document}